\documentclass[11pt]{article}
\usepackage[T1]{fontenc}
\usepackage{newtxtext,newtxmath}
\usepackage[a4paper,margin=25mm]{geometry}
\usepackage{amsmath,bm}
\usepackage{graphicx}
\usepackage{booktabs,tabularx,array,multirow}
\usepackage{xcolor}
\usepackage[authoryear,round]{natbib}
\usepackage[colorlinks=true,linkcolor=blue!50!black,citecolor=blue!50!black,urlcolor=blue!50!black]{hyperref}
\usepackage[section]{placeins}
\usepackage{caption}
\newcolumntype{L}{>{\raggedright\arraybackslash}X}
\newcommand{\BkAmpLitSix}{1.6}
\newcommand{\BkAmpLitThree}{2.7}

\newcommand{\BkAmpRecSix}{10}
\newcommand{\BkAmpRecThree}{5}

\newcommand{\BkAsDistHi}{1099}
\newcommand{\BkAsDistLo}{810}

\newcommand{\BkAsRatMainMid}{5.6}
\newcommand{\BkAsRatMainSp}{2.9}
\newcommand{\BkAsRatMidHi}{7.4}
\newcommand{\BkAsRatMidLo}{4.9}
\newcommand{\BkAsRatSpHi}{4.5}
\newcommand{\BkAsRatSpLo}{3.7}

\newcommand{\BkDeclipPga}{5}
\newcommand{\BkDeclipPgv}{4}
\newcommand{\BkDeclipPsa}{4}
\newcommand{\BkDepBkka}{540}
\newcommand{\BkDepBksi}{802}
\newcommand{\BkDepKmua}{522}
\newcommand{\BkDepPtna}{597}
\newcommand{\BkDepPwsa}{806}

\newcommand{\BkLitBkkaDur}{86}

\newcommand{\BkLitBkkaPga}{6}
\newcommand{\BkLitBkkaPgv}{2.1}

\newcommand{\BkLitBksiDur}{107}

\newcommand{\BkLitBksiPga}{5}
\newcommand{\BkLitBksiPgv}{2.2}

\newcommand{\BkLitDurShort}{47}
\newcommand{\BkLitKmuaDur}{86}

\newcommand{\BkLitKmuaPga}{6}
\newcommand{\BkLitKmuaPgv}{2.1}

\newcommand{\BkLitPtnaDur}{87}

\newcommand{\BkLitPtnaPga}{6}
\newcommand{\BkLitPtnaPgv}{2.1}

\newcommand{\BkLitPwsaDur}{89}

\newcommand{\BkLitPwsaPga}{8}
\newcommand{\BkLitPwsaPgv}{2.4}

\newcommand{\BkLitRatLong}{5.2}
\newcommand{\BkLitRatMid}{4.4}
\newcommand{\BkLitRatPga}{3.10}
\newcommand{\BkLitRatPgaHi}{3.64}
\newcommand{\BkLitRatPgaLo}{2.68}
\newcommand{\BkLitRatPgv}{4.33}
\newcommand{\BkLitRatPgvHi}{5.27}
\newcommand{\BkLitRatPgvLo}{2.81}
\newcommand{\BkLitRatShort}{3.1}

\newcommand{\BkMaxAmpSixAtSix}{4.2}

\newcommand{\BkMaxAmpSixNeedS}{2.30}

\newcommand{\BkMcWideAmpSixHi}{3.2}
\newcommand{\BkMcWideAmpSixLo}{1.9}

\newcommand{\BkMcWideAmpThreeHi}{3.7}
\newcommand{\BkMcWideAmpThreeLo}{2.4}

\newcommand{\BkMcWideN}{2000}

\newcommand{\BkMeshCells}{5,175}
\newcommand{\BkMeshCols}{75 $\times$ 69}
\newcommand{\BkMeshLayers}{21}
\newcommand{\BkMeshMaxTets}{652,050}

\newcommand{\BkNayoBazDiff}{6}
\newcommand{\BkNayoPga}{2.1}
\newcommand{\BkNayoPgv}{1.1}
\newcommand{\BkNayoRjb}{686}
\newcommand{\BkNayoSaA}{3.7}

\newcommand{\BkNayoSaF}{3.7}

\newcommand{\BkOtN}{4,480}
\newcommand{\BkOtPgaDeepHi}{1.03}
\newcommand{\BkOtPgaDeepLo}{0.99}

\newcommand{\BkOtPgvDeepHi}{1.02}
\newcommand{\BkOtPgvDeepLo}{0.99}

\newcommand{\BkOtPsaLpHi}{1.03}
\newcommand{\BkOtPsaLpLo}{0.98}

\newcommand{\BkOtSlopeMax}{2.2}

\newcommand{\BkPanoRjb}{895}

\newcommand{\BkPerLambdaCal}{3.3}

\newcommand{\BkRecBkkaDur}{156}
\newcommand{\BkRecBkkaPga}{18}
\newcommand{\BkRecBkkaPgv}{8.5}
\newcommand{\BkRecBksiDur}{138}
\newcommand{\BkRecBksiPga}{17}
\newcommand{\BkRecBksiPgv}{11.4}
\newcommand{\BkRecKmuaDur}{138}
\newcommand{\BkRecKmuaPga}{22}
\newcommand{\BkRecKmuaPgv}{10.2}
\newcommand{\BkRecPtnaDur}{113}
\newcommand{\BkRecPtnaPga}{17}
\newcommand{\BkRecPtnaPgv}{6.0}
\newcommand{\BkRecPwsaDur}{144}
\newcommand{\BkRecPwsaPga}{21}
\newcommand{\BkRecPwsaPgv}{12.4}

\newcommand{\BkRobAmpRecSix}{9.5}
\newcommand{\BkRobAmpRecThree}{5.0}

\newcommand{\BkSideDist}{39}

\newcommand{\BkThreeElem}{617,020}
\newcommand{\BkThreeHours}{3.3}
\newcommand{\BkThreeNodes}{853,401}

\newcommand{\BkTwoXkm}{150}
\newcommand{\BkTwoYkm}{138}
\newcommand{\BkUncRms}{1.39}
\newcommand{\BkUncRmsFac}{4.0}
\newcommand{\BkVsA}{127}
\newcommand{\BkVsB}{232}
\newcommand{\BkVsC}{381}
\newcommand{\BkVsD}{485}
\newcommand{\LvAmpHHi}{5.8}
\newcommand{\LvAmpHLo}{6.7}
\newcommand{\LvAmpHMax}{9.1}
\newcommand{\LvAmpHMaxF}{0.15}
\newcommand{\LvAmpHMid}{7.4}

\newcommand{\LvAmpZLo}{1.2}
\newcommand{\LvAmpZMid}{3.6}

\newcommand{\LvBasinCorrMax}{0.41}
\newcommand{\LvBasinCorrMin}{0.30}

\newcommand{\LvBkkaEpi}{1049}
\newcommand{\LvBkkaLoETR}{0.3}

\newcommand{\LvBkkaLoPgvR}{9.15}
\newcommand{\LvBkkaLoPgvT}{3.93}
\newcommand{\LvBkkaLoPgvZ}{0.60}

\newcommand{\LvBkkaMidETR}{1.1}

\newcommand{\LvBkkaPgaR}{18.3}
\newcommand{\LvBkkaPgaT}{17.1}
\newcommand{\LvBkkaPgaZ}{5.7}
\newcommand{\LvCalDeepRms}{0.66}

\newcommand{\LvCalDeepZb}{1,778}

\newcommand{\LvCalMainScale}{2.69}

\newcommand{\LvCalOneRms}{0.66}

\newcommand{\LvCmbFirstEdgeBaseAll}{1.69}

\newcommand{\LvCmbFirstNayoBaseAll}{3.66}

\newcommand{\LvCmbFirstNayoBaseLong}{4.71}

\newcommand{\LvCmbRecEdgeLoveAll}{1.35}

\newcommand{\LvCmbRecEdgeLoveLong}{2.04}
\newcommand{\LvCmbRecEdgeLoveMid}{2.00}

\newcommand{\LvCmbRecEdgeLoveShort}{0.62}

\newcommand{\LvDispPwsaCE}{1,423}

\newcommand{\LvDispPwsaND}{2.9}
\newcommand{\LvDispPwsaNE}{4.7}

\newcommand{\LvEllBkkaFp}{0.16}

\newcommand{\LvEllBkkaPeak}{16.6}

\newcommand{\LvEllBkkaZb}{2,532}

\newcommand{\LvEllJointFp}{0.20}

\newcommand{\LvEllJointMax}{5.9}

\newcommand{\LvEllKmuaFp}{0.14}

\newcommand{\LvEllKmuaPeak}{16.7}

\newcommand{\LvEllKmuaZb}{2,881}

\newcommand{\LvEllModelMax}{2.9}

\newcommand{\LvEllPtnaFp}{0.19}

\newcommand{\LvEllPtnaPeak}{7.7}

\newcommand{\LvEllPtnaZb}{2,181}
\newcommand{\LvEllPwsaFp}{0.14}

\newcommand{\LvEllPwsaPeak}{9.6}

\newcommand{\LvExpCsix}{1.56}
\newcommand{\LvExpPhiKm}{0.53}
\newcommand{\LvExpUsix}{0.86}
\newcommand{\LvGrpBasinCen}{0.93}

\newcommand{\LvGrpBasinHi}{1.09}
\newcommand{\LvGrpBasinLo}{0.84}
\newcommand{\LvGrpBasinOn}{1.09}

\newcommand{\LvGrpBasinPeak}{0.84}

\newcommand{\LvGrpEdgeOn}{3.2}

\newcommand{\LvGrpKcbaOn}{269}

\newcommand{\LvGrpModelHiE}{0.94}
\newcommand{\LvGrpModelHiF}{1.25}
\newcommand{\LvGrpModelHiG}{1.48}
\newcommand{\LvGrpModelLoE}{0.69}
\newcommand{\LvGrpModelLoF}{1.01}
\newcommand{\LvGrpModelLoG}{1.31}

\newcommand{\LvGrpNgpaOn}{248}

\newcommand{\LvJointLoveLag}{4.0}
\newcommand{\LvJointLoveScale}{1.29}

\newcommand{\LvKcbaEpi}{964}
\newcommand{\LvKcbaLoETR}{1.1}

\newcommand{\LvKcbaLoPgvR}{0.79}
\newcommand{\LvKcbaLoPgvT}{0.77}
\newcommand{\LvKcbaLoPgvZ}{0.85}

\newcommand{\LvKcbaMidETR}{2.9}

\newcommand{\LvKcbaMidU}{3.5}
\newcommand{\LvKcbaPgaR}{4.6}
\newcommand{\LvKcbaPgaT}{6.7}
\newcommand{\LvKcbaPgaZ}{3.0}

\newcommand{\LvKmuaEpi}{1044}
\newcommand{\LvKmuaLoETR}{0.9}

\newcommand{\LvKmuaLoPgvR}{6.29}
\newcommand{\LvKmuaLoPgvT}{6.45}
\newcommand{\LvKmuaLoPgvZ}{0.64}

\newcommand{\LvKmuaMidETR}{0.7}

\newcommand{\LvKmuaPgaR}{23.4}
\newcommand{\LvKmuaPgaT}{23.6}
\newcommand{\LvKmuaPgaZ}{8.3}

\newcommand{\LvModeCalBkkaPgvR}{0.3}
\newcommand{\LvModeCalBkkaPgvT}{4.9}

\newcommand{\LvModeCalKmuaPgvT}{5.0}

\newcommand{\LvModeCalPwsaPgvT}{5.7}

\newcommand{\LvModeCalScale}{1.31}

\newcommand{\LvModeLagMax}{26}
\newcommand{\LvModeLagMin}{9}

\newcommand{\LvModeRecBkkaPgvR}{10.4}
\newcommand{\LvModeRecBkkaPgvT}{4.9}

\newcommand{\LvModeRecKmuaPgvT}{7.1}

\newcommand{\LvModeRecPwsaPgvR}{9.7}
\newcommand{\LvModeRecPwsaPgvT}{10.6}

\newcommand{\LvModeScale}{1.91}

\newcommand{\LvNayoLoPgvR}{0.57}
\newcommand{\LvNayoLoPgvT}{0.94}
\newcommand{\LvNayoLoPgvZ}{0.75}

\newcommand{\LvNgpaEpi}{895}
\newcommand{\LvNgpaLoETR}{1.1}

\newcommand{\LvNgpaLoPgvR}{0.65}
\newcommand{\LvNgpaLoPgvT}{0.79}
\newcommand{\LvNgpaLoPgvZ}{0.80}

\newcommand{\LvNgpaMidETR}{8.4}
\newcommand{\LvNgpaMidLin}{0.93}

\newcommand{\LvNgpaMidU}{3.4}
\newcommand{\LvNgpaPgaR}{2.8}
\newcommand{\LvNgpaPgaT}{5.5}
\newcommand{\LvNgpaPgaZ}{3.2}

\newcommand{\LvOneDKcbaScale}{1.7}

\newcommand{\LvOneDNayoScale}{4.0}

\newcommand{\LvOneDNgpaScale}{2.0}

\newcommand{\LvOneRunBkkaPgv}{3.6}
\newcommand{\LvOneRunBkkaPgvRec}{9.8}
\newcommand{\LvOneRunBkkaR}{4.95}

\newcommand{\LvOneRunBkkaT}{1.22}
\newcommand{\LvOneRunCity}{2.36}
\newcommand{\LvOneRunDelay}{42}

\newcommand{\LvOneRunKmuaPgv}{3.8}
\newcommand{\LvOneRunKmuaPgvRec}{9.8}
\newcommand{\LvOneRunKmuaR}{4.40}

\newcommand{\LvOneRunKmuaT}{1.67}

\newcommand{\LvOneRunPtnaT}{1.12}

\newcommand{\LvOneRunPwsaPgv}{4.7}
\newcommand{\LvOneRunPwsaPgvRec}{11.8}
\newcommand{\LvOneRunPwsaR}{4.72}

\newcommand{\LvOneRunPwsaT}{1.78}
\newcommand{\LvOneRunRms}{0.88}
\newcommand{\LvOneRunSepMax}{1.01}
\newcommand{\LvOneRunSepMin}{0.88}

\newcommand{\LvPtnaEpi}{1005}
\newcommand{\LvPtnaLoETR}{3.2}

\newcommand{\LvPtnaLoPgvR}{2.20}
\newcommand{\LvPtnaLoPgvT}{4.85}
\newcommand{\LvPtnaLoPgvZ}{0.92}

\newcommand{\LvPtnaMidETR}{1.3}

\newcommand{\LvPtnaPgaR}{14.9}
\newcommand{\LvPtnaPgaT}{18.4}
\newcommand{\LvPtnaPgaZ}{6.4}

\newcommand{\LvPwsaEpi}{1034}
\newcommand{\LvPwsaLoETR}{1.0}

\newcommand{\LvPwsaLoPgvR}{7.13}
\newcommand{\LvPwsaLoPgvT}{8.36}
\newcommand{\LvPwsaLoPgvZ}{1.05}

\newcommand{\LvPwsaMidETR}{1.2}

\newcommand{\LvPwsaPgaR}{21.8}
\newcommand{\LvPwsaPgaT}{23.8}
\newcommand{\LvPwsaPgaZ}{9.0}

\newcommand{\LvRayBkkaHV}{11.3}

\newcommand{\LvRayJointLag}{21}

\newcommand{\LvRayJointScale}{2.50}

\newcommand{\LvRayKcbaCc}{-0.74}

\newcommand{\LvRayKcbaHV}{0.8}

\newcommand{\LvRayKmuaHV}{9.5}

\newcommand{\LvRayLoveScale}{2.37}

\newcommand{\LvRayNgpaCc}{-0.87}

\newcommand{\LvRayNgpaHV}{0.9}

\newcommand{\LvRayPwsaHV}{7.8}

\newcommand{\LvRecPgvMax}{9.8}
\newcommand{\LvRecPgvMin}{3.6}

\newcommand{\LvThreeHorAmpMax}{2.0}
\newcommand{\LvThreeHorAmpMin}{1.2}

\newcommand{\LvThreeHorKcbaScale}{8.6}

\newcommand{\LvThreeHorLagMax}{41}
\newcommand{\LvThreeHorLagMin}{4}
\newcommand{\LvThreeHorMeanPerMax}{11.2}
\newcommand{\LvThreeHorMeanPerMin}{4.1}

\newcommand{\LvThreeHorMeanScale}{7.5}

\newcommand{\LvThreeHorNgpaScale}{6.6}
\newcommand{\LvThreeHorPgvRMax}{0.08}
\newcommand{\LvThreeHorPgvTMax}{1.2}
\newcommand{\LvThreeHorPgvTMin}{1.1}

\newcommand{\LvThreeVerAmpMax}{2.3}
\newcommand{\LvThreeVerAmpMin}{1.3}

\newcommand{\LvThreeVerMeanScale}{7.5}

\newcommand{\LvTmdbCorr}{0.99}
\newcommand{\LvTmdbEpi}{1048}
\newcommand{\LvTmdbLag}{60.9}
\newcommand{\LvTmdbLoETR}{0.5}

\newcommand{\LvTmdbLoPgvR}{5.97}
\newcommand{\LvTmdbLoPgvT}{3.36}
\newcommand{\LvTmdbLoPgvZ}{0.72}

\newcommand{\LvTmdbMidETR}{1.4}

\newcommand{\LvTmdbPgaR}{9.1}
\newcommand{\LvTmdbPgaT}{7.2}
\newcommand{\LvTmdbPgaZ}{5.1}
\newcommand{\LvTwoCcMax}{0.30}

\newcommand{\LvTwoOneScale}{2.14}
\newcommand{\LvTwoPtnaBaz}{95}

\newcommand{\LvTwoPtnaScale}{1.57}

\newcommand{\NfFreeRms}{0.54}
\newcommand{\NfFreeUsix}{1.30}

\newcommand{\NfThreeCity}{1.68}

\newcommand{\NfThreeRMax}{3.39}
\newcommand{\NfThreeRMin}{2.89}

\newcommand{\GtRatKmuaF}{1.22}

\newcommand{\GtRatPtnaF}{0.77}

\newcommand{\GtRatPwsaF}{1.61}
\newcommand{\UgLpHi}{0.90}
\newcommand{\UgLpLo}{0.77}
\newcommand{\UgMainLp}{0.69}
\newcommand{\UgMainMid}{3.3}
\newcommand{\UgMainSp}{1.7}
\newcommand{\UgMidHi}{3.7}
\newcommand{\UgMidLo}{2.8}
\newcommand{\UgSpHi}{2.4}
\newcommand{\UgSpLo}{2.0}
\newcommand{\RyVr}{1,290}
\newcommand{\RyZb}{2,389}
\newcommand{\RyVb}{3,332}
\newcommand{\RyCtop}{0.95}
\newcommand{\RyCdeep}{0.89}
\newcommand{\RyFtop}{1.96}
\newcommand{\RyFdeep}{0.29}
\newcommand{\RyCdeepPct}{11}

\newcommand{\RyUL}{0.69}
\newcommand{\RyUR}{1.33}
\newcommand{\RyRms}{0.38}
\newcommand{\RyAll}{0.98}
\newcommand{\RyShort}{0.67}
\newcommand{\RyMid}{1.26}
\newcommand{\RyLong}{1.19}

\newcommand{\RyT}{1.17}
\newcommand{\RyR}{1.28}
\newcommand{\RyZ}{1.70}

\newcommand{\RyLagT}{0.8}

\newcommand{\RyLooPwsa}{0.83}
\newcommand{\RyLooKmua}{0.36}
\newcommand{\RyLooBkka}{0.40}
\newcommand{\RyLooInMin}{0.29}
\newcommand{\RyLooInMax}{0.38}
\newcommand{\RyLooZbMin}{2,040}
\newcommand{\RyLooZbMax}{2,402}
\newcommand{\RyThreeCity}{1.38}
\newcommand{\RyThreeRms}{0.41}
\newcommand{\RyHybR}{1.12}
\newcommand{\RyHybRms}{0.33}
\newcommand{\RyHybShort}{0.84}
\newcommand{\RyHybMid}{1.36}
\newcommand{\RyHybLong}{1.28}
\newcommand{\RyHybSix}{1.51}
\newcommand{\RyThreeTMin}{0.92}
\newcommand{\RyThreeTMax}{1.33}

\newcommand{\RyThreeRMin}{1.24}
\newcommand{\RyThreeRMax}{1.50}
\newcommand{\RyThreeR}{1.39}

\newcommand{\RyThreeFastMin}{0.73}
\newcommand{\RyThreeFastMax}{0.95}
\newcommand{\RyThreePtna}{0.99}

\newcommand{\RyOldThreeR}{3.21}

\newcommand{\AbFAAR}{3.66}

\newcommand{\AbFABR}{1.69}

\newcommand{\AbFACR}{1.35}

\newcommand{\AbFADR}{1.09}
\newcommand{\AbFADRms}{0.58}

\newcommand{\AbFADRad}{3.07}

\newcommand{\AbFAERms}{0.50}

\newcommand{\AbFAERad}{1.47}

\newcommand{\AbFAFRms}{0.40}

\newcommand{\AbFPRms}{0.38}
\newcommand{\AbFPT}{1.17}
\newcommand{\AbFPRad}{1.28}

\newcommand{\AbFAGRms}{0.40}

\newcommand{\AbTBAR}{1.68}

\newcommand{\AbTBARad}{3.21}
\newcommand{\AbTPR}{1.38}

\newcommand{\AbTPT}{1.12}
\newcommand{\AbTPRad}{1.39}
\newcommand{\AbTPZ}{1.70}
\newcommand{\AbTBBR}{1.36}

\newcommand{\AbTBBZ}{1.36}
\newcommand{\AbWCAR}{7.60}

\newcommand{\AbWCBR}{7.08}

\newcommand{\AbWCCR}{3.96}
\newcommand{\AbWCCT}{4.56}
\newcommand{\AbWCCRad}{4.36}
\newcommand{\AbWCCZ}{0.99}
\newcommand{\AbWCDR}{5.00}
\newcommand{\AbWCDT}{4.61}
\newcommand{\AbWCDRad}{6.28}
\newcommand{\AbWCDZ}{3.33}

\newcommand{\MaHvAsLpLo}{0.58}
\newcommand{\MaHvAsLpHi}{0.89}
\newcommand{\MaHvMainLp}{0.92}

\newcommand{\MaHvAsMidLo}{0.85}
\newcommand{\MaHvAsMidHi}{1.08}
\newcommand{\MaHvMainMid}{0.94}

\newcommand{\MaPropZLong}{1.70}
\newcommand{\MaPropHLong}{1.28}
\newcommand{\AsPgvLo}{1.44}
\newcommand{\AsPgvHi}{2.56}
\newcommand{\AsPgvMain}{2.37}
\newcommand{\AsPsaLpLo}{1.13}
\newcommand{\AsPsaLpHi}{2.17}
\newcommand{\AsPsaLpMain}{1.23}
\newcommand{\AsPsaMidLo}{2.08}
\newcommand{\AsPsaMidHi}{4.05}
\newcommand{\AsPsaMidMain}{2.87}

\title{Long-period ground motion of the Bangkok basin in the 2025 $M_w$~7.7 Mandalay earthquake: a three-dimensional model driven by guided Love and Rayleigh waves}
\author{Sompote Youwai$^{1,}$\thanks{Corresponding author: \href{mailto:sompote.you@kmutt.ac.th}{sompote.you@kmutt.ac.th}} \quad Sutat Leelataviwat$^{1}$ \quad Teraphan Ornthammarath$^{2}$\\[6pt]
{\small $^{1}$Department of Civil Engineering,}\\
{\small King Mongkut's University of Technology Thonburi, Bangkok 10140, Thailand}\\
{\small $^{2}$Department of Civil and Environmental Engineering, Faculty of Engineering,}\\
{\small Mahidol University, Nakhon Pathom 73170, Thailand}}
\date{}

\begin{document}
\maketitle

\begin{abstract}
The 2025 $M_w$~7.7 Mandalay earthquake shook Bangkok, about 670~km from the rupture, and its spectral accelerations reached 1.2--1.6 times the Thai design value at 6~s. A three-dimensional finite element model of the Lower Central Plain, shaken from below by a recorded rock motion, falls about four times short of the records for any structure within the survey ranges. Seven accelerographs show that the basin amplifies the horizontal motion at 5--10~s \LvAmpHLo\ times over its western edge but the vertical motion only \LvAmpZLo\ times, and the wave train crosses the city at about 1~km/s. Guided Love and Rayleigh modes were therefore entered as incident waves by domain reduction, fixed in strength at the first basin station. With every input as recorded and seven physical parameters fitted within survey ranges, the model reproduces the transverse long-period motion with a ratio of \RyT\ and the radial with \RyR, and three-dimensional runs bring the ratio at 1.5--10~s to \RyThreeCity. The basin thus amplifies the long periods mainly through surface waves guided along the plain in the soft sediments, not through resonance of the soil column, which gives only 1.4--1.8 times at 5--7~s, nor through reflection at the gentle basin edges, since the whole plain driven from its edge falls about 7.6 times short. The peak near 6~s and the band of 1.5--3~s remain 1.4--1.5 times too low, and the fit points to a basement of about 3.3~km/s at 2.4--2.9~km, deeper than published.

\end{abstract}

\section*{Nomenclature}

\noindent\textbf{Acronyms}

\noindent{\small
\begin{tabularx}{\linewidth}{@{}lL@{}}
FAS & Fourier amplitude spectrum \\
GLO-30 & Copernicus global surface model at 30~m resolution \\
GPU & Graphics processing unit \\
H/V & Ratio of the horizontal to the vertical spectral amplitude \\
NEHRP & National Earthquake Hazards Reduction Program (site classes) \\
PGA & Peak ground acceleration \\
PGV & Peak ground velocity \\
PSA & Pseudo-spectral acceleration, 5\,\% damped \\
RMS & Root mean square \\
SH & Shear wave polarised in the horizontal plane \\
TMD & Thai Meteorological Department \\
USGS & United States Geological Survey \\
\end{tabularx}}

\medskip
\noindent\textbf{Stations and networks}

\noindent{\small
\begin{tabularx}{\linewidth}{@{}lL@{}}
PWSA, BKSI & TMD accelerographs in central Bangkok, above about 800~m of sediments; BKSI at 30~m depth \\
KMUA, BKKA & TMD accelerographs in southern Bangkok, above 520--540~m of sediments \\
PTNA & TMD accelerograph in Pathum Thani, 40~km north of central Bangkok \\
TMDB & TMD broadband sensor in a borehole 47~m deep, 1~km from BKKA \\
KCBA, NGPA & TMD accelerographs on class C ground west of the basin (edge stations) \\
NAYO, PANO & Broadband rock stations of the Thai seismic network (TM); NAYO at the Khun Dan dam on the north-eastern edge of the basin, PANO in north-eastern Thailand about 300~km farther from the rupture \\
S150A, R8EF0 & Raspberry Shake vertical geophones of the citizen network (AM) in Nonthaburi and western Bangkok \\
\end{tabularx}}

\medskip
\noindent\textbf{Symbols}

\noindent{\small
\begin{tabularx}{\linewidth}{@{}lL@{}}
$A(\omega)$ & Strength (surface amplitude spectrum) of a guided wave at the reference point, fixed by the transverse (Love) or vertical (Rayleigh) record of PTNA \\
$c$ & Phase velocity of the Love mode (km/s) \\
$D_{5-95}$ & Significant duration, the interval holding 5--95\,\% of the cumulative energy of a record (s) \\
$f$, $\omega$ & Frequency (Hz) and angular frequency, $\omega = 2\pi f$ (rad/s) \\
$G/G_{max}$ & Ratio of the strain-compatible to the small-strain shear modulus \\
$H$ & Depth to the rock with $V_s$ above 1,000~m/s (m) \\
$h$ & Layer thickness (m) \\
$k$ & Complex wavenumber of the Love mode (1/m) \\
$\ell$ & Distance along the direction of travel of the guided waves (m) \\
$M_w$ & Moment magnitude \\
$R$ & Ratio of the recorded to the predicted 5\,\%-damped spectral acceleration \\
$T$ & Period (s) \\
$U$ & Group velocity of the Love mode, the speed of the wave packet (km/s) \\
$u$, $u_B$, $u_L$, $u_R$ & Predicted ground motion; its parts from the base-rock wave and from the guided Love and Rayleigh waves \\
$V_p$ & Compression-wave velocity (m/s) \\
$V_s$ & Shear-wave velocity, strain-compatible (m/s) \\
$V_{s0}$ & Small-strain shear-wave velocity (m/s) \\
$V_{s30}$ & Time-averaged shear-wave velocity of the upper 30~m (m/s) \\
$\gamma$ & Unit weight (kN/m$^3$) \\
$\nu$ & Poisson's ratio \\
$\xi$ & Damping ratio (\%) \\
$\varphi(z)$ & Mode shape of a guided wave with depth $z$, 1 at the surface (for the Rayleigh wave a horizontal and a vertical shape) \\
\end{tabularx}}

\section{Introduction}

The $M_w$~7.7 Mandalay earthquake of 28 March 2025 ruptured several hundred kilometres of the Sagaing Fault in Myanmar and shook Bangkok, about 670~km from the nearest part of the rupture, harder than any earthquake recorded there before. The five accelerographs of the Thai Meteorological Department (TMD) in the city recorded peak ground accelerations (PGA) of 0.016--0.023~g and peak ground velocities (PGV) of 6--14~cm/s, which are three times the PGA and four to five times the PGV of two stations on stiff ground outside the basin, with spectral peaks at 1--3~s and 5--7~s and significant durations of up to 159~s \citep{ornthammarath2025}. High-rise buildings shook for minutes, a tower under construction collapsed, and the recorded spectra exceeded the Thai design spectrum at periods above 5~s, which led \citet{ornthammarath2025} to call for two- and three-dimensional models of the basin.

The ground conditions of Bangkok are well known near the surface and poorly known at depth. The city lies on the Lower Central Plain of Thailand, where 15--20~m of soft marine clay overlie alternating stiff clays and sands over a bedrock whose depth is disputed (Section~\ref{sec:data}). Microtremor surveys find predominant periods of 0.8--1.2~s from the soft clay and 2--5~s from the deep sediments \citep{tuladhar2004,pananont2025}, yet the ground response analyses of the city, including those behind its design spectrum, have been one-dimensional \citep{warnitchai2000,poovarodom2014}. A one-dimensional column cannot represent the surface waves that a basin traps and converts at its edges \citep{bard1985,kawase1996}, which dominate the long-period motion of deep basins under distant large earthquakes \citep{koketsu2008}. \citet{ornthammarath2025} identified the late phase of the Bangkok records at 0.1--0.2~Hz as Love waves, as \citet{ornthammarath2023} had proposed from earlier earthquakes, and the basin also resonates at long periods, since the ratio of the horizontal to the vertical motion peaks at 4--7~s in the main shock \citep{pananont2026} and near 0.2~Hz in older earthquakes \citep{subedi2021}, and ambient vibrations on the foundations of tall buildings peak at 6.8--7.8~s \citep{stolte2026}.

This paper asks what the records of Bangkok require of a model of the basin when every input is used as recorded, and it makes four contributions. It gives, to the authors' knowledge, the first three-dimensional model of the Bangkok basin, built from open data only, and the first simulation of the 2025 motion of the city tested against its records, since earlier studies of the event analysed the records \citep{ornthammarath2025}, measured the velocity structure with one-dimensional site response \citep{pananont2025} or simulated the regional motion with stochastic finite-fault methods and $V_{s30}$ site terms \citep{wang2025}. It shows, by sampling the published ranges of the deep structure, that vertically incident waves fall at least twofold short of the long-period motion that exceeded the design spectrum, and that the shortfall is horizontal. It measures from the waveforms the amplification of the basin over its edge, the speed of the long-period wave train and the ratio of the radial to the vertical motion. Finally, it proposes a model in which the guided Love and Rayleigh modes of the sediments, entered through the domain reduction method \citep{bielak2003} and fixed in strength at the first basin station, reproduce the transverse and most of the radial long-period motion with physical parameters only, and it tests that model by ablation and against a model of the whole plain driven from its edge. Sections~\ref{sec:data} and~\ref{sec:model} describe the data and the model, Section~\ref{sec:results} the waves from below, Section~\ref{sec:love} the waveforms and the proposed model, Section~\ref{sec:ablation} the ablation, and Section~\ref{sec:discussion} the mechanism and its implications.

\subsection{The study in brief}

\begin{figure}[!tbp]
\centering
\includegraphics[width=\linewidth]{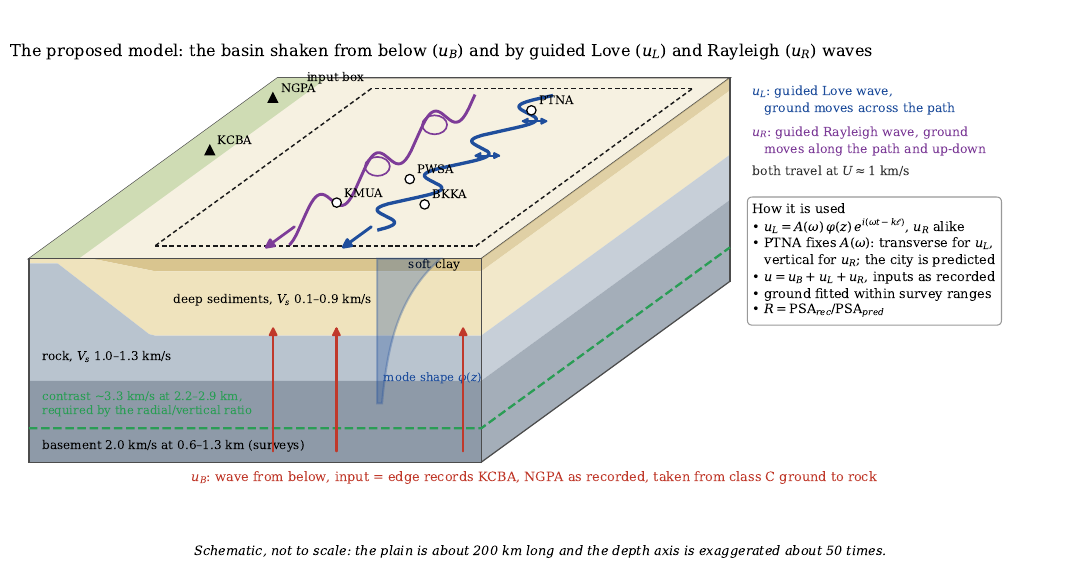}
\caption{The proposed model (schematic, not to scale): the basin of the Lower Central Plain shaken by three waves of the 2025 main shock, all with the records used as recorded. The base-rock wave $u_B$ rises from below with the records of the edge stations KCBA and NGPA, taken down to rock, as its input; the guided Love wave $u_L$ and the guided Rayleigh wave $u_R$ enter on the sides of a box inside the model with their mode shapes $\varphi(z)$, and their strengths $A(\omega)$ are fixed by the transverse and the vertical records of PTNA, so that PWSA, KMUA and BKKA are predictions. The green line marks the deep contrast that the ratio of the radial to the vertical motion requires (Section~\ref{sec:deep}). The baseline, a wave from below driven by the rock record of NAYO (case~1), is compared in Section~\ref{sec:results} and in the ablation of Section~\ref{sec:ablation}.}
\label{fig:concept}
\end{figure}

Figure~\ref{fig:concept} shows the proposed model, and Fig.~\ref{fig:steps} how it is reached. The paper shakes the basin in two ways, called case~1 and case~2, always with the records used as recorded. Case~1, the baseline, treats the basin as a stack of layers shaken by a shear wave rising from the rock below, driven by the record of NAYO, a rock station on the north-eastern edge of the basin. Its spectra fall about four times below those recorded in the city, no structure within the published surveys closes the gap, and the aftershocks show that the missing energy moves the ground horizontally. The records then show where it comes from, because a Love wave, a shear wave trapped in the soft sediments that moves the ground across its path, arrives from the north-north-west and crosses the city at about 1~km/s, more slowly than any wave from below could appear to travel.

In case~2, the proposed model, the same basin receives three waves of the same earthquake. The base-rock wave $u_B$ rises from below with the records of the stations on the western edge of the plain, on the same path as the city, taken from their class C ground down to rock as its input. The guided Love wave $u_L$ enters through the sides of a box inside the model with the shape $\varphi(z)$ that the layers give it and travels at its own speed at each period, and the guided Rayleigh wave $u_R$, which moves the ground along its path and vertically, enters in the same way. Their strengths $A(\omega)$ are fixed by the transverse and vertical records of PTNA, the first basin station that they reach, so the motion of PWSA, KMUA and BKKA downstream is a prediction. The model is linear, so the predicted motion is $u = u_B + u_L + u_R$, and its ground is fitted by changing only physical properties within their survey ranges (Section~\ref{sec:fit}). The test throughout is the ratio $R = \mathrm{PSA}_\mathrm{rec}/\mathrm{PSA}_\mathrm{pred}$ of the recorded to the predicted 5\,\%-damped spectral acceleration. Case~2 reaches the recorded level of the city on average, its transverse long-period motion with $R$ of about 1.2 and its radial motion with about 1.3, whereas the peak near 6~s and the band of 1.5--3~s remain 1.4--1.5 times too low, and the records require a stiffer and deeper basement than the published one. Section~\ref{sec:ablation} compares this model with variants that remove or replace one of its parts.

\section{Geological setting, records and rock input}
\label{sec:data}

\subsection{Geology of the Lower Central Plain}

Bangkok stands near the southern end of the Lower Central Plain, also called the Chao Phraya Plain, a flat lowland about 2~m above sea level that extends more than 200~km north from the Gulf of Thailand between uplands to the west and east (Fig.~\ref{fig:map}b). The plain is a fault-bounded basin that formed in the Plio-Pleistocene above the Cenozoic rift basins of central Thailand and holds almost 2,000~m of Quaternary sediment, of which only the upper 300~m is known in detail from boreholes \citep{sinsakul2000}. Its Pleistocene part, laid down by the ancestral Chao Phraya River, forms the alternation of stiff clays and dense sands under the city, whose confined aquifers were pumped so heavily that the ground subsided by up to 120~mm per year in the early 1980s \citep{phienwej2006}.

The soft clay at the top of the profile is young, since the Holocene sea rose to about 4~m above its present level around 6,000~years ago and the soft marine clay known as Bangkok clay was deposited in this sea and in the delta that built out as it fell back \citep{sinsakul2000,tanabe2003}. In the city this structured clay \citep{horpibulsuk2007} is 15--20~m thick and has shear wave velocities of only 70--120~m/s, against about 200--450~m/s in the stiff clays and sands below it to 100~m depth (Table~\ref{tab:profile}). Below 100~m the velocities rise gradually through deep sediments of 500--900~m/s to a bedrock 550--800~m deep in the array surveys \citep{poovarodom2014}, and the TMD stations stand above 545--800~m of sediments \citep{ornthammarath2025}. The deep structure is poorly constrained, however, because \citet{pananont2025} find a rock of 1,000--1,500~m/s at 300--500~m over a basement deeper than 1,000~m, and the Quaternary fill may continue below the depth that the surveys reach \citep{sinsakul2000}. The plain thus combines a strong impedance contrast at the base of the soft clay, which favours one-dimensional resonance near 1~s, with a deep, laterally extensive fill that forms a long waveguide for surface waves, and which of the two governs the long-period motion of the city is the question of this study.

\subsection{Records of the main shock}

\begin{figure}[!tbp]
\centering
\includegraphics[width=\linewidth]{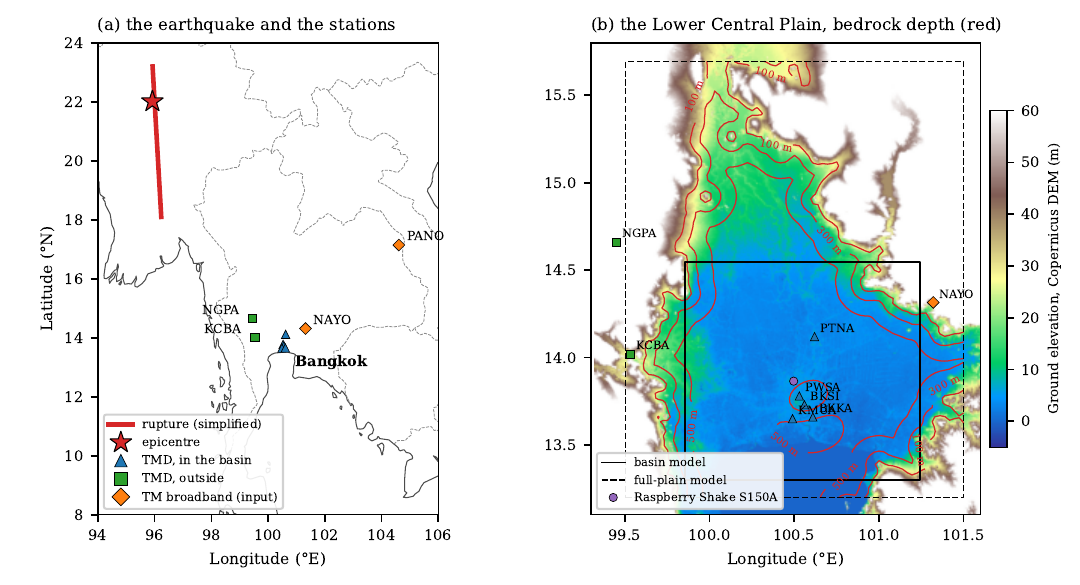}
\caption{(a) The 2025 $M_w$~7.7 Mandalay earthquake: the simplified rupture trace that reproduces the Joyner-Boore distances of \citet{ornthammarath2025}, the TMD accelerographs in and outside the Bangkok basin and the TM broadband stations used as rock input. (b) The Lower Central Plain: the Copernicus surface model, the depth to bedrock of the model (red contours), the stations and the extent of the basin model.}
\label{fig:map}
\end{figure}

The rupture propagated south from the epicentre near Mandalay (22.01$^\circ$N, 95.92$^\circ$E), so the motion at Bangkok is controlled by the distance to the rupture rather than to the epicentre. A straight trace along the Sagaing Fault from 23.2$^\circ$N to 18.1$^\circ$N reproduces within 4~km the Joyner-Boore distances of \citet{ornthammarath2025}, 647--678~km for the five Bangkok stations and 515 and 574~km for KCBA and NGPA, which stand on very dense soil or soft rock (NEHRP class C) west of the basin (Fig.~\ref{fig:map}a). The 5\%-damped spectra of these stations, digitised from Fig.~12 of \citet{ornthammarath2025}, are compared with the published structure in Section~\ref{sec:results} (Table~\ref{tab:records}), and the waveforms of seven stations, all but BKSI, together with TMDB, a borehole broadband sensor 47~m deep and 1~km from BKKA, are used in Section~\ref{sec:love}. PWSA and BKSI stand in the city centre above 800~m of sediments, KMUA and BKKA in the south above 520--540~m and PTNA in the north near the basin edge above about 600~m, and BKSI records at the bottom of a 30~m borehole. The only open record inside the basin, the vertical velocity of the Raspberry Shake AM.S150A 13~km north of the city centre, peaks at 3.2~cm/s, between the vertical PGV of the central stations and that of PTNA, which supports its reading (Supplementary Section~S1).

\subsection{Rock input}

No rock record inside or at the edge of the basin is open, so the input was chosen from the broadband stations of the Thai seismic network (TM). NAYO, at the Khun Dan dam on the north-eastern edge of the basin, stands \BkNayoRjb~km from the rupture, within 40~km of the Bangkok stations, and lost only runs of 0.25--1.2~s to clipping at the arrival of the S waves. These runs were rebuilt with cubic Hermite curves, which on an artificially clipped record of PANO reproduced the PGA within \BkDeclipPga\%, the PGV within \BkDeclipPgv\% and the spectrum at 0.5--6~s within \BkDeclipPsa\% (Supplementary Section~S1). The records were corrected for the instrument, band-passed between 0.05 and 1.5~Hz, cut to 240--560~s after the origin and rotated to the azimuth of Bangkok. The rock input is weak, since NAYO has a PGA of \BkNayoPga~mg, a PGV of \BkNayoPgv~cm/s and spectral accelerations of \BkNayoSaA--\BkNayoSaF~mg at 1--6~s, whereas KCBA and NGPA, 100--170~km closer to the rupture and on class C ground, recorded 4--6~mg, 1.4--2.5~cm/s and 4--19~mg, so the comparisons use both absolute values and ratios of the basin motion to its input.

\subsection{Aftershock records}

The aftershocks give the only other records of the same source region inside the basin, although only on vertical geophones. All five events of magnitude 5 or more that the USGS lists near the rupture until the end of July 2025 were recorded in Bangkok, an $M_w$~6.7 aftershock twelve minutes after the main shock and four events of magnitude 5.1--5.3, at epicentral distances of \BkAsDistLo--\BkAsDistHi~km (Supplementary Table~S1). No horizontal record of them is open in the basin, so the records come from S150A and a second Raspberry Shake, R8EF0, in the west of the city. They were processed like the rock input and used only where they exceed three times the pre-event noise, which for the $M_w$~6.7 event, in the coda of the main shock, means above 0.4~Hz, and their comparison with the main shock is given in Supplementary Section~S13.

\begin{table}[!htb]
\centering
\caption{The soil profile of the model under the centre of the basin. $V_{s0}$ is the small-strain velocity of the profile and $V_s$ the strain-compatible velocity of the equivalent-linear analysis used in the model, $\xi$ its damping ratio. The deep sediments are split into three equal layers between 350~m and the bedrock.}
\label{tab:profile}
\footnotesize\setlength{\tabcolsep}{4pt}
\begin{tabular}{@{}lrrrrrr@{}}
\toprule
Layer & $h$ (m) & $\gamma$ (kN/m$^3$) & $V_{s0}$ (m/s) & $V_s$ (m/s) & $\xi$ (\%) & $\nu$ \\
\midrule
Weathered crust & 2 & 17.5 & 120 & 119 & 2.3 & 0.45 \\
Soft clay upper & 6 & 16 & 70 & 66 & 3.2 & 0.45 \\
Soft clay lower & 6 & 16.5 & 95 & 91 & 2.6 & 0.45 \\
First stiff clay & 6 & 19.5 & 210 & 208 & 1.35 & 0.45 \\
First sand & 15 & 20 & 300 & 294 & 1.05 & 0.4 \\
Second stiff clay & 15 & 20 & 300 & 297 & 1.03 & 0.4 \\
Second sand & 25 & 20.5 & 380 & 374 & 0.86 & 0.4 \\
Third stiff clay & 10 & 20.5 & 400 & 396 & 0.82 & 0.4 \\
Third sand & 15 & 20.5 & 450 & 443 & 0.75 & 0.4 \\
Deep sediments 100--200~m & 100 & 21 & 500 & 495 & 0.68 & 0.38 \\
Deep sediments 200--275~m & 75 & 21.5 & 650 & 647 & 0.53 & 0.38 \\
Deep sediments 275--350~m & 75 & 21.5 & 650 & 647 & 0.53 & 0.38 \\
Deep sediments below 350~m & to bedrock & 22 & 900 & 895 & 0.4 & 0.35 \\
Bedrock (half-space below) &  & 23 & 2000 & 2000 & 0.5 & 0.3 \\
\bottomrule
\end{tabular}
\end{table}

\section{Basin model and methods}
\label{sec:model}

\subsection{Geometry and material properties}

\begin{figure}[!tbp]
\centering
\includegraphics[width=\linewidth]{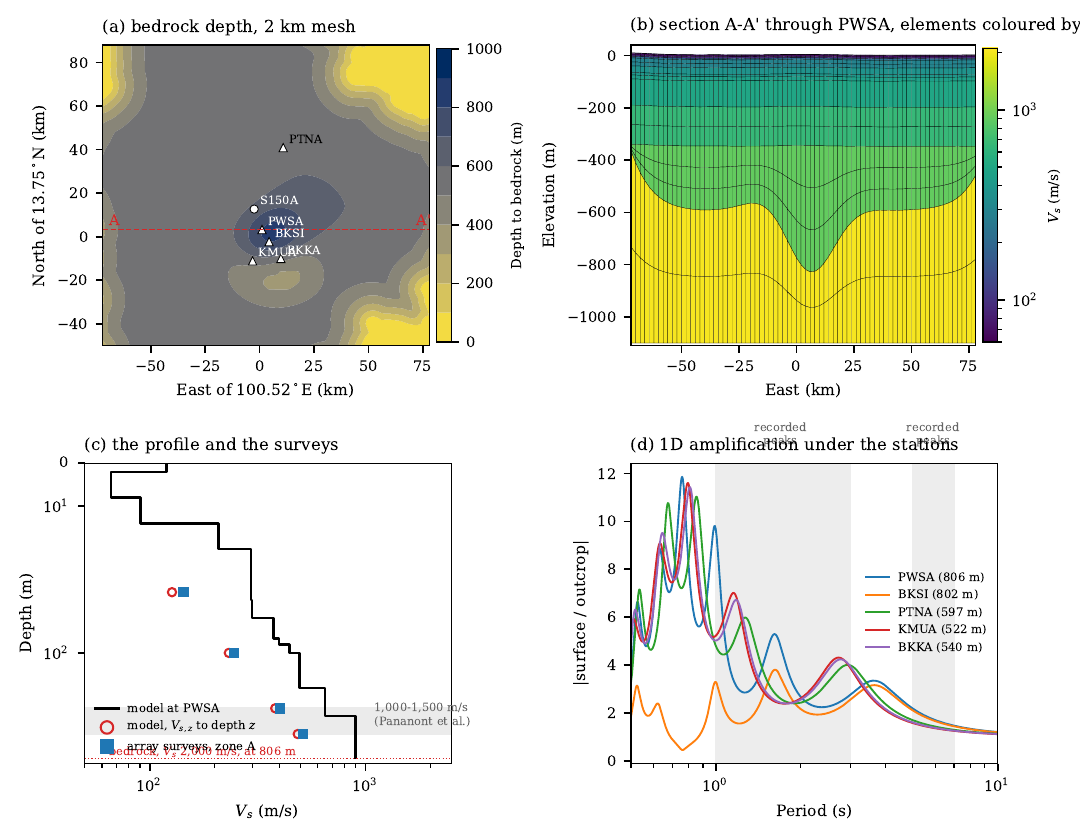}
\caption{The basin model: (a) depth to the rock of $V_s$ above 1,000~m/s through the published depths under the five stations; (b) section A--A$'$ through PWSA, coloured by shear wave velocity (published structure); (c) the profile at PWSA and its time-averaged velocities against the array surveys of \citet{poovarodom2014}, with the range of \citet{pananont2025} for the rock of 1,000--1,500~m/s; (d) the exact one-dimensional amplification of the published profile under the five stations (BKSI at 30~m depth), with the period bands of the recorded spectral peaks.}
\label{fig:model}
\end{figure}

The model covers the Lower Central Plain from 99.85 to 101.25$^\circ$E and 13.30 to 14.55$^\circ$N, \BkTwoXkm\ by \BkTwoYkm~km (Fig.~\ref{fig:model}). Its ground surface is the Copernicus GLO-30 surface model \citep{copdem}, taken as the median of the pixels in each mesh cell so that buildings and trees drop out, smoothed and capped at 25~m, and land higher than 25~m marks the uplands, which are taken as rock at the surface. The bedrock depth is fixed under the five TMD stations by the values of \citet{ornthammarath2025}, interpolated between them by simple kriging with a Gaussian covariance of 12~km about a regional mean of 600~m, kept between the 400 and 950~m of the array surveys \citep{poovarodom2014,poovarodom2016}, and tapered to the surface towards the uplands over about 15~km. This geometry is an interpolation of five points and of the mapped margins rather than a survey, and Section~\ref{sec:discussion} returns to its consequences.

The sediments follow the twelve-layer profile of Table~\ref{tab:profile}, whose time-averaged velocities to 30, 100, 300 and 500~m are \BkVsA, \BkVsB, \BkVsC\ and \BkVsD~m/s, close to the 143, 246, 401 and 513~m/s of the central sites of \citet{poovarodom2014}, and a soft layer is dropped where it thins below 1~m towards the uplands. The motion was weak, so the soil was taken as linear with the strain-compatible modulus and damping of an equivalent-linear analysis of the central column with the curves of \citet{darendeli2001}, whose largest strain was 0.01\% in the soft clay, with $G/G_{max}$ of 0.89 and damping of 3.2\%, and each layer carries Rayleigh damping of its strain-compatible ratio matched at 0.15 and 1.2~Hz. The Poisson's ratios, 0.45 near the surface and 0.30 in the rock, are lower than those of saturated soil, so the vertical motion of the model is less reliable than the horizontal.

\subsection{Mesh, boundaries and solution}

\begin{figure}[!tbp]
\centering
\includegraphics[width=\linewidth]{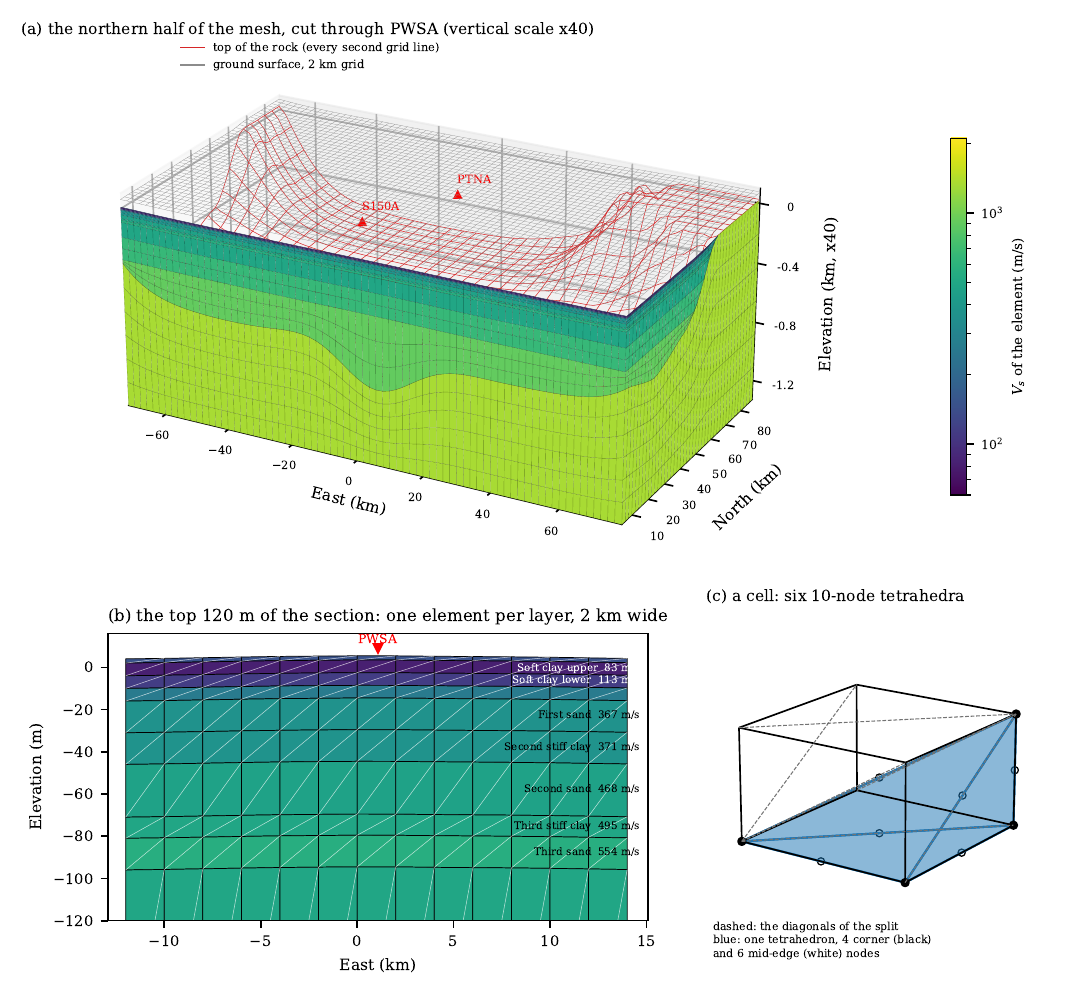}
\caption{The finite element mesh of the basin model with the starting structure: (a) the northern half, cut along the section through PWSA, with every element of the section and of the east face coloured by its shear wave velocity, the top of the rock (red) and the ground surface (grey) on the 2~km grid, with a vertical exaggeration of 40; (b) the top 120~m of the section near PWSA, with one element per layer and the traces of the tetrahedral split (white); (c) one cell of the structured mesh split into six 10-node tetrahedra along its main diagonal. The mesh has \BkThreeElem\ elements and \BkThreeNodes\ nodes.}
\label{fig:mesh}
\end{figure}

The model was solved with Tellus3D, whose dynamic analysis has been verified against exact three-dimensional solutions, a downhole array and a soil-structure test \citep{youwai2026}. The structured mesh has square cells of 2~km in plan and one element per layer, each cell split into six 10-node tetrahedra, so the model of the starting structure has \BkThreeElem\ quadratic tetrahedra with \BkThreeNodes\ nodes (Fig.~\ref{fig:mesh}, Supplementary Section~S2). It holds at least \BkPerLambdaCal\ quadratic elements per shear wavelength in depth at 1.5~Hz, whereas the 2~km cells resolve surface waves only at periods longer than about 5~s in the deep basin. The base is a compliant boundary \citep{joyner1975} that receives the rock motion as an outcrop motion in three directions and absorbs the downgoing waves, the sides carry viscous dashpots \citep{lysmer1969} more than \BkSideDist~km from every station, and the equations of motion were integrated with the average acceleration rule \citep{newmark1959} at a step of 0.02~s over 320~s, one run taking \BkThreeHours~h on a single GPU.

\subsection{One-dimensional reference and the structures tested}

Under each station the same profile, cut at the bedrock depth of the station, was solved as an exact one-dimensional column over an elastic half-space, in the frequency domain with the same damping and the same input. The difference between the three-dimensional model and these columns is the effect of the basin shape on vertically incident waves, and the difference between either and the records is what a model driven from below does not explain. The columns also make calibration affordable, since one column takes milliseconds whereas one three-dimensional run takes hours.

Three kinds of structure are tested with a wave from below in Section~\ref{sec:results}, all within the published ranges and all driven by the records as recorded. The first is the published profile of Table~\ref{tab:profile}. The second is a sample of \BkMcWideN\ structures across the ranges that the data leave open, a rock of 1,000--1,500~m/s below the published bedrock depth over a basement of 2,000--3,500~m/s at 1,000--2,500~m \citep{pananont2025}, damping ratios 0.25--2 times those of the equivalent-linear analysis and velocities of the upper 100~m within the $V_{s30}$ of 103--174~m/s measured across the city \citep{poovarodom2014}. The third, the starting structure, is the member of that range whose columns best fit the shape of the recorded spectra, a rock of 1,316~m/s over a basement of 2,036~m/s at 1,331~m with twice the published damping and the upper 100~m 25\,\% faster. It is the structure of the three-dimensional model in Section~\ref{sec:results} and the starting point of the fit in Section~\ref{sec:fit}.

\section{Results}
\label{sec:results}

\subsection{The published structure under-predicts the motion several times}

With the published profile and the NAYO record as input, the one-dimensional columns under-predict the recorded PGA \BkLitRatPgaLo--\BkLitRatPgaHi\ times (geometric mean \BkLitRatPga), the PGV \BkLitRatPgvLo--\BkLitRatPgvHi\ times (mean \BkLitRatPgv) and the significant duration by \BkLitDurShort~s on average (Table~\ref{tab:records}). Their spectra fall short at every period, by \BkLitRatShort\ times at 0.3--1~s, \BkLitRatMid\ times at 1--3~s and \BkLitRatLong\ times at 4--8~s (the dotted lines of Fig.~\ref{fig:fit} for the four stations with waveforms), with a root mean square logarithmic residual of \BkUncRms, so the records are typically \BkUncRmsFac\ times the prediction. The shortfall grows with period, so it cannot be a matter of input level alone. The columns amplify the rock motion \BkAmpLitThree\ times at 3~s and \BkAmpLitSix\ times at 6~s, whereas the basin records are \BkAmpRecThree\ and \BkAmpRecSix\ times those of KCBA and NGPA, which already contain the amplification of their own class C ground, because the velocity grows steadily with depth and the impedance contrast of 2.3 at the bedrock limits the fundamental amplification of the columns, at 2.7--3.6~s, to 3.2--4.3, against 11--12 at the resonances of the soft clay at 0.5--1.5~s.

\begin{table}[!htb]
\centering
\caption{Recorded and computed motion at the five TMD stations: PGA and PGV as the geometric mean of the two horizontal components and $D_{5-95}$ as their mean. The records are from Table~2 of \citet{ornthammarath2025}. 1D: the exact column of the published profile under the station with the NAYO rock record as recorded. $H$: depth to the rock of $V_s$ above 1,000~m/s.}
\label{tab:records}
\small
\begin{tabular}{@{}lr rr rr rr@{}}
\toprule
 & & \multicolumn{2}{c}{PGA (mg)} & \multicolumn{2}{c}{PGV (cm/s)} & \multicolumn{2}{c}{$D_{5-95}$ (s)} \\
\cmidrule(lr){3-4}\cmidrule(lr){5-6}\cmidrule(lr){7-8}
Station & $H$ (m) & rec. & 1D & rec. & 1D & rec. & 1D \\
\midrule
PWSA & \BkDepPwsa & \BkRecPwsaPga & \BkLitPwsaPga & \BkRecPwsaPgv & \BkLitPwsaPgv & \BkRecPwsaDur & \BkLitPwsaDur \\
BKSI & \BkDepBksi & \BkRecBksiPga & \BkLitBksiPga & \BkRecBksiPgv & \BkLitBksiPgv & \BkRecBksiDur & \BkLitBksiDur \\
PTNA & \BkDepPtna & \BkRecPtnaPga & \BkLitPtnaPga & \BkRecPtnaPgv & \BkLitPtnaPgv & \BkRecPtnaDur & \BkLitPtnaDur \\
KMUA & \BkDepKmua & \BkRecKmuaPga & \BkLitKmuaPga & \BkRecKmuaPgv & \BkLitKmuaPgv & \BkRecKmuaDur & \BkLitKmuaDur \\
BKKA & \BkDepBkka & \BkRecBkkaPga & \BkLitBkkaPga & \BkRecBkkaPgv & \BkLitBkkaPgv & \BkRecBkkaDur & \BkLitBkkaDur \\
\midrule
recorded/computed & & & \BkLitRatPga & & \BkLitRatPgv & & \\
\bottomrule
\end{tabular}
\end{table}

\subsection{No structure within the survey ranges removes the shortfall}

No structure within the published ranges removes the shortfall. Over \BkMcWideN\ structures sampled by Latin hypercube across those ranges, with bedrock depths varied by 25\% to cover the scatter between \citet{pananont2025} and \citet{poovarodom2014}, the columns amplified the NAYO record \BkMcWideAmpThreeLo--\BkMcWideAmpThreeHi\ times at 3~s and \BkMcWideAmpSixLo--\BkMcWideAmpSixHi\ times at 6~s (5th--95th percentiles), against the recorded \BkRobAmpRecThree\ and \BkRobAmpRecSix\ times over the stations outside the basin. A direct search for the largest amplification reached at most \BkMaxAmpSixAtSix\ at 6~s, so every structure in the ranges falls short of the records by at least \BkMaxAmpSixNeedS\ times, although the comparison favours the columns, which are measured against rock whereas the reference stations stand on amplifying ground.

\subsection{The effect of the basin shape}

\begin{figure}[!tbp]
\centering
\includegraphics[width=\linewidth]{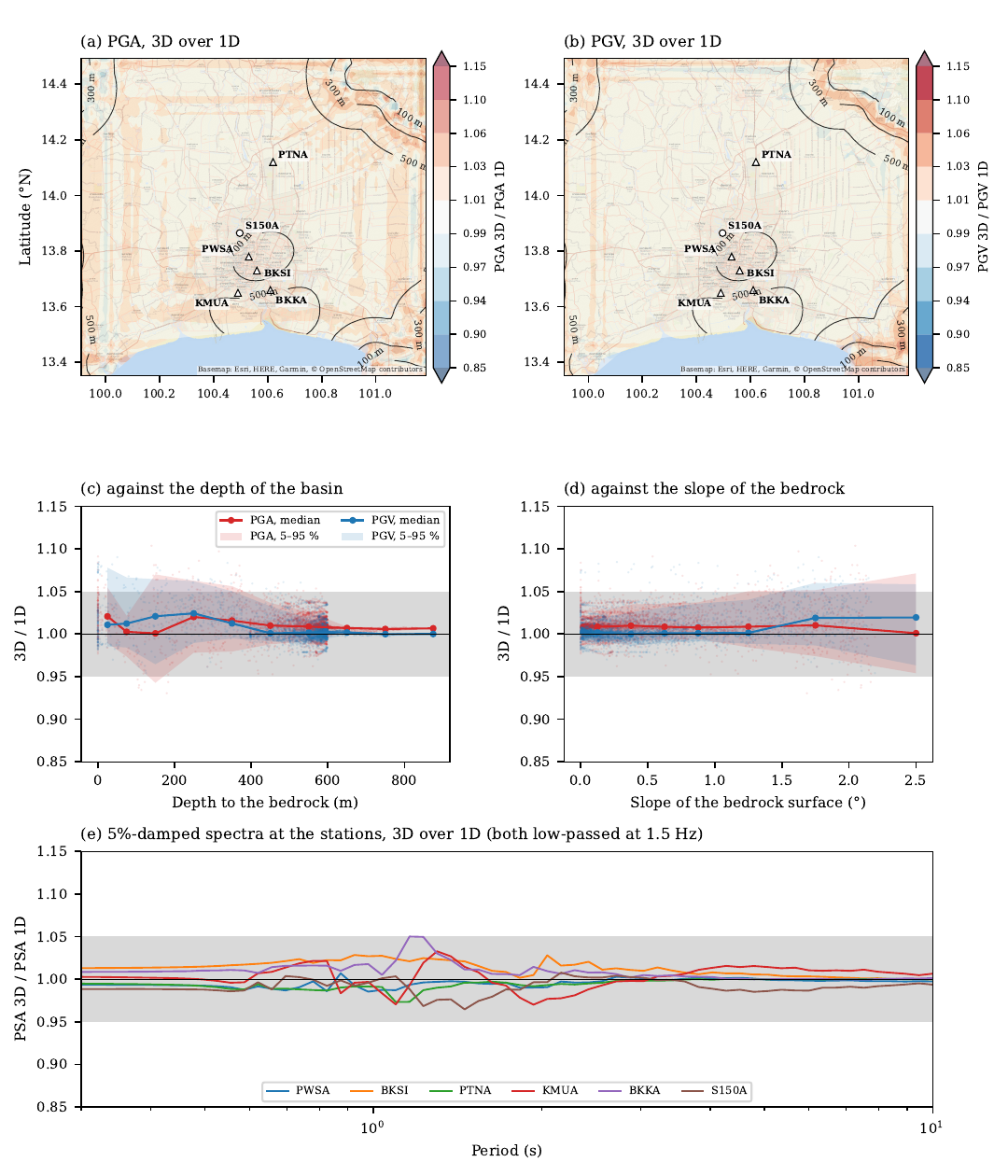}
\caption{The three-dimensional model of the starting structure against the exact one-dimensional column of the same structure under every corner of the 2~km grid, with the same NAYO input: (a) PGA and (b) PGV ratios of the three-dimensional model to the columns, with the depth to the bedrock as contours; the ratios against (c) the bedrock depth and (d) the bedrock slope, as points with the median and 5th--95th percentiles of each bin, the grey band marking $\pm$5\%; (e) the ratio of the spectra at the stations, both models low-passed at 1.5~Hz. The faint stripes parallel to the sides in (a) and (b) come from the absorbing boundaries.}
\label{fig:onethree}
\end{figure}

The basin shape adds almost nothing to a vertically incident input. With the starting structure and the NAYO input, the three-dimensional PGA and PGV differ from those of the exact column under each of \BkOtN\ grid points by less than 10\% everywhere, and over the deep basin by \BkOtPgaDeepLo--\BkOtPgaDeepHi\ times in PGA and \BkOtPgvDeepLo--\BkOtPgvDeepHi\ times in PGV (5th--95th percentiles, Fig.~\ref{fig:onethree}), and at the stations the spectra of the two models differ by \BkOtPsaLpLo--\BkOtPsaLpHi\ at 2--8~s, the band where the records exceed the columns several times. The bedrock of the model dips by at most \BkOtSlopeMax$^\circ$, so a vertically incident wave meets an almost flat interface and converts little energy into waves that travel along the basin, and the margins where such conversion happens lie 45--65~km from the stations. This holds for the smooth basin that five station depths allow and not necessarily for the real one, but within that geometry the shortfall at long periods must come from the incident wave field or from unresolved structure.

\subsection{The aftershocks: the shortfall is horizontal}

The aftershocks show that the shortfall is horizontal. Driven by the NAYO record of each event as recorded, the three-dimensional model of the starting structure reproduces the long-period vertical motion of the aftershocks, with recorded-to-computed Fourier ratios of \UgLpLo--\UgLpHi\ at 0.07--0.2~Hz and \UgMainLp\ for the main shock, and falls short by \UgMidLo--\UgMidHi\ times at 0.2--0.5~Hz and \UgSpLo--\UgSpHi\ times at 0.5--1.5~Hz (\UgMainMid\ and \UgMainSp\ in the main shock), whereas the horizontal motion of the main shock at long periods falls about four times short with the same input. The missing long-period energy is therefore horizontally polarised, and since the vertical shortfall at 0.2--0.5~Hz is nearly the same in point sources of magnitude 5.1--6.7, it belongs to the path rather than to the main rupture.

\subsection{The recorded long-period motion against the design spectrum}

\begin{figure}[!tbp]
\centering
\includegraphics[width=\linewidth]{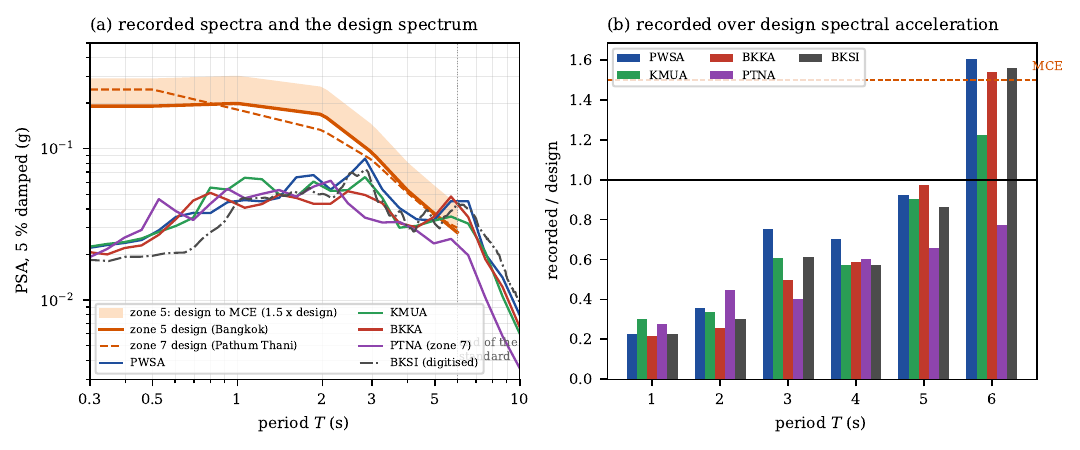}
\caption{The recorded motion against the Thai design spectrum \citep{dpt2018}: (a) 5\,\%-damped spectra of the horizontal motion (geometric mean) at PWSA, KMUA, BKKA and PTNA from the waveforms and at BKSI digitised from \citet{ornthammarath2025}, with the design spectra of zones~5 (Bangkok) and~7 (Pathum Thani) and the band between the design level and the maximum considered earthquake of zone~5; (b) the ratio of the recorded to the design spectral acceleration at 1--6~s, against zone~7 for PTNA and zone~5 for the others.}
\label{fig:designrec}
\end{figure}

The records themselves can be set against zone~5 of the Thai design spectrum \citep{dpt2018}, which covers Bangkok, without any model (Fig.~\ref{fig:designrec}). At 1--4~s the recorded spectra of the four stations in Bangkok are 0.2--0.8 times the design value and at 5~s 0.86--0.97 times, but at 6~s, the longest period of the standard, they are \GtRatKmuaF--\GtRatPwsaF\ times, so PWSA, BKKA and BKSI reached about the level of the maximum considered earthquake, 1.5 times the design value, in an earthquake 670~km away. PTNA, in zone~7, stayed at \GtRatPtnaF\ of its design value.

\section{The TMD waveforms, the guided waves and the proposed model}
\label{sec:love}

Section~\ref{sec:results} shows that a wave from below falls about four times short of the long-period motion of the city and that the shortfall is horizontal. The three-component accelerograms of the main shock at PWSA, KMUA, BKKA, PTNA and TMDB in the basin and at KCBA and NGPA on the western edge of the plain show what the model must receive instead. The operator band-passed the edge records at 0.1~Hz, so every record was high-passed at 0.1~Hz before two were compared, and the start times that the files do not give were inferred from the common file length, the lag between TMDB and BKKA and the P onset of PWSA (Supplementary Section~S4, Table~S3).

\subsection{What the waveforms show}

The edge stations record the incoming Love wave at periods of 2--5~s (Supplementary Fig.~S5), where the transverse energy is \LvNgpaMidETR\ times the radial energy at NGPA and \LvKcbaMidETR\ times at KCBA and the arrival travels at about \LvNgpaMidU~km/s from the epicentre, the group velocity of Love waves in the crust. At 5--10~s the edge motion is not clearly transverse and slightly below 1~cm/s on every component, as at the broadband rock station NAYO, which gives \LvNayoLoPgvT~cm/s on its transverse component.

\begin{figure}[!tbp]
\centering
\includegraphics[width=\linewidth]{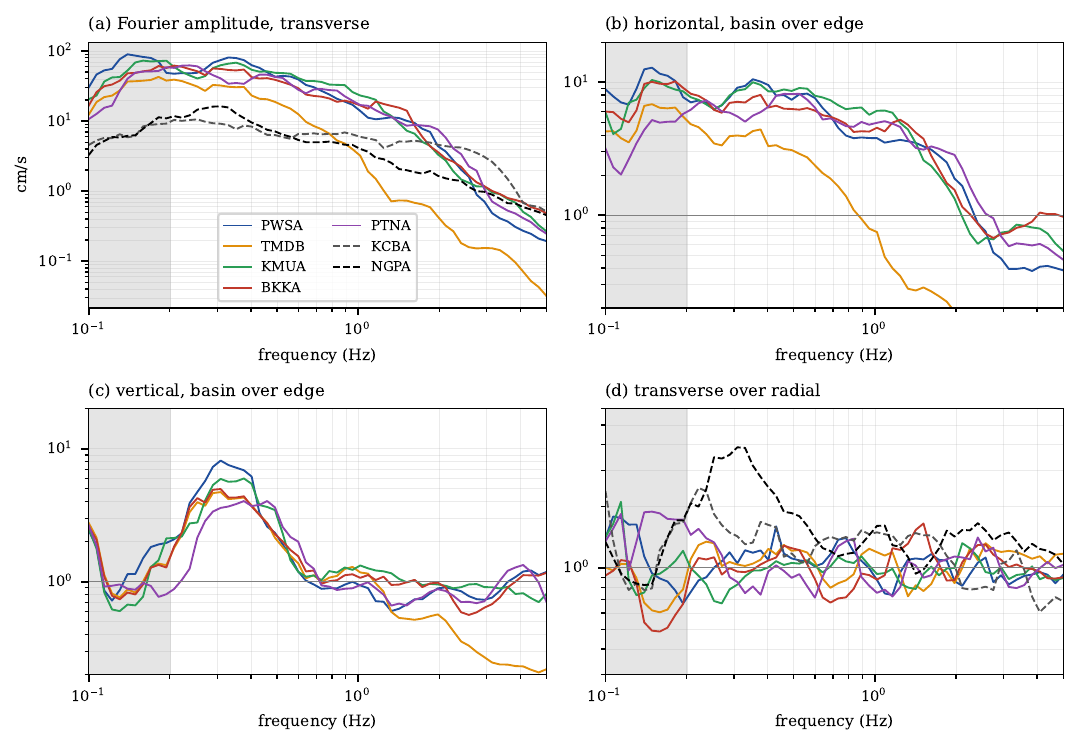}
\caption{Fourier spectra of the TMD waveforms (dashed: edge stations KCBA and NGPA). (a) Transverse acceleration. (b) Horizontal and (c) vertical amplitude of the basin stations over the geometric mean of the edge stations. (d) Transverse over radial amplitude. The shaded band, 0.1--0.2~Hz, is the band of the three-dimensional runs on the 3~km mesh.}
\label{fig:lovespectra}
\end{figure}

The basin amplifies the horizontal motion strongly and the vertical motion hardly at all at long periods (Fig.~\ref{fig:lovespectra}). The Fourier amplitude of the horizontal motion of the four surface stations is \LvAmpHLo\ times that of the edge stations at 0.1--0.2~Hz, \LvAmpHMid\ times at 0.2--0.5~Hz and \LvAmpHHi\ times at 0.5--1~Hz, with a peak of \LvAmpHMax\ near \LvAmpHMaxF~Hz, whereas the vertical ratio is \LvAmpZLo\ at 0.1--0.2~Hz and \LvAmpZMid\ at 0.2--0.5~Hz. Inside the basin the motion loses the polarisation that it has at the edge, since the transverse and radial energies are equal at PWSA and KMUA, and two surface stations correlate at only \LvBasinCorrMin--\LvBasinCorrMax\ at 0.1--0.5~Hz.

\begin{figure}[!tbp]
\centering
\includegraphics[width=\linewidth]{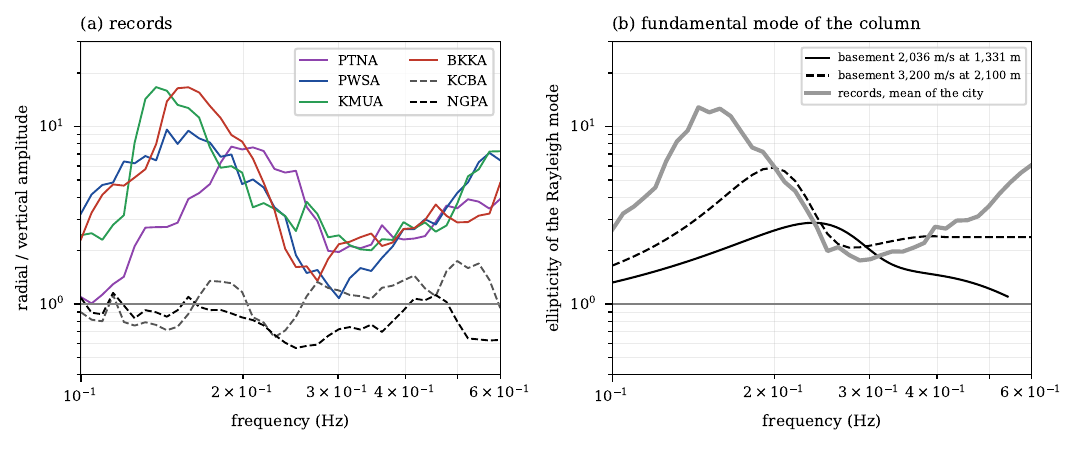}
\caption{(a) Recorded ratio of the radial to the vertical Fourier amplitude over the 300~s of the surface-wave train (dashed: edge stations). (b) Ellipticity of the fundamental Rayleigh mode of the starting column and of a column with a basement of 3,200~m/s at 2,100~m (Section~\ref{sec:deep}), with the mean recorded ratio of the three stations of the city.}
\label{fig:loveellip}
\end{figure}

The long-period wave train crosses the city three to four times more slowly than it travels outside, since its envelope at 0.12--0.2~Hz moves from PTNA to the three stations of the city at \LvGrpBasinLo--\LvGrpBasinHi~km/s against \LvGrpEdgeOn~km/s between the two edge stations (Supplementary Section~S5, Fig.~S6), which identifies the train as a surface wave guided by the sediments. The ratio of the radial to the vertical Fourier amplitude over the train (Fig.~\ref{fig:loveellip}a) peaks at \LvEllPwsaPeak, \LvEllKmuaPeak\ and \LvEllBkkaPeak\ at \LvEllPwsaFp--\LvEllBkkaFp~Hz in the city and at \LvEllPtnaPeak\ at \LvEllPtnaFp~Hz at PTNA, falls to 1--2 near 0.3~Hz and stays near 1 at the edge. This agrees with the resonance at 4--7~s that \citet{pananont2026}, \citet{stolte2026} and \citet{subedi2021} report, and the records add the comparison with the edge, the trough and the shift of the peak from PTNA to the city.

\subsection{The input: edge records taken down to rock}

The base-rock wave of the proposed model takes its input from the western edge of the plain, because the class C stations KCBA and NGPA stand on the same path as the city and record 1.5--4.1 times the motion of NAYO at 1--5~s (Supplementary Section~S6). Their records are taken from the surface of their class C ground down to rock through 30~m of 360~m/s, the velocity that defines the class, and with this input alone the columns still fall short at long periods (Section~\ref{sec:ablation}).

\subsection{The guided Love mode as the incident wave}

The guided waves enter the model as incident waves of their own. A new incident wave prescribes, on the box of the domain reduction, the fundamental Love mode of a layered column with its shape in depth and its complex wavenumber at each frequency, so each frequency travels at its own speed and decays as the damping requires, which extends the Rayleigh-wave input of \citet{nguyen2022} for a building and the modal input of \citet{fah1994} for a finite-difference model of a basin. On a layer over a half-space the surface motion inside the box follows the exact mode within 0.1\,\% on a 2.5~m mesh, and the motion outside it is 0.1--0.7\,\% of the peak inside (Supplementary Section~S8).

\begin{figure}[!tbp]
\centering
\includegraphics[width=\linewidth]{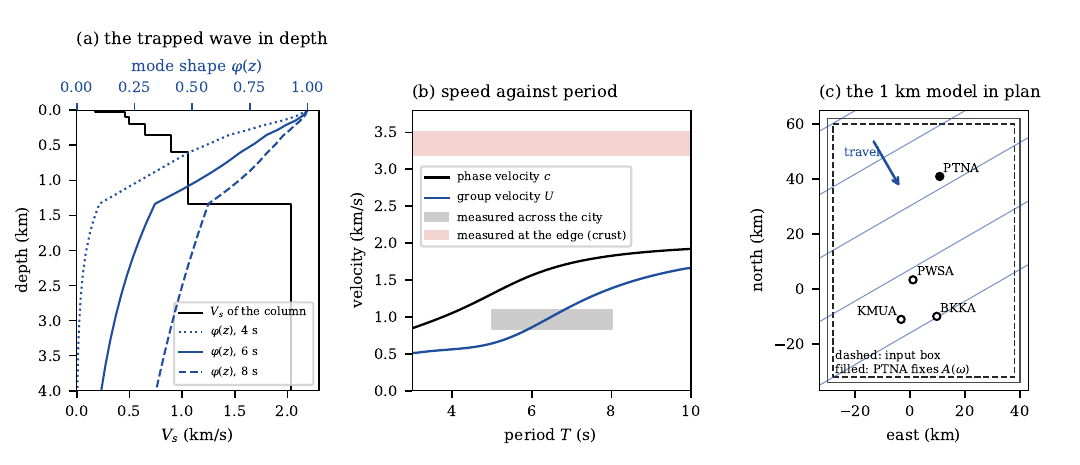}
\caption{What the guided Love mode is. (a) Shear-wave velocity of the reference column of the 1~km model and the mode shape $\varphi(z)$ at 4, 6 and 8~s. (b) Phase velocity $c$ and group velocity $U$ of the mode against period, with the speeds measured across the city and at the edge stations. (c) The 1~km model in plan: the input box (dashed), the wave fronts and the direction of travel, and the stations, of which PTNA fixes the strength $A(\omega)$ and the others are predictions.}
\label{fig:loveexplain}
\end{figure}

Figure~\ref{fig:loveexplain} shows what the mode is. The soft sediments over the stiffer rock trap the shear wave, so it travels horizontally with an amplitude that is largest at the surface and decays into the rock (Fig.~\ref{fig:loveexplain}a), with $\varphi$ falling to \LvExpPhiKm\ at 1~km depth at 6~s. Each frequency component of the transverse motion is
\begin{equation}
u_L(\ell, z, t) = A(\omega)\,\varphi(z;\omega)\,e^{i[\omega t - k(\omega)\,\ell]},
\label{eq:love}
\end{equation}
where $\ell$ is the distance along the direction of travel, $\omega = 2\pi f$ the angular frequency and $k$ the complex wavenumber, whose real part gives the phase velocity $c = \omega/\mathrm{Re}\,k$ and whose imaginary part the decay by damping. Long periods reach deeper into the stiffer rock and travel faster, and the wave packet moves at the group velocity $U = \mathrm{d}\omega/\mathrm{d}(\mathrm{Re}\,k)$, \LvExpUsix~km/s at 6~s against a phase velocity of \LvExpCsix~km/s (Fig.~\ref{fig:loveexplain}b), which is the speed that the envelope of the records shows across the city. The solver prescribes Eq.~(\ref{eq:love}) on the box of the domain reduction (Fig.~\ref{fig:loveexplain}c), and the model computes everything else that the basin does to the wave.

\begin{figure}[!tbp]
\centering
\includegraphics[width=\linewidth]{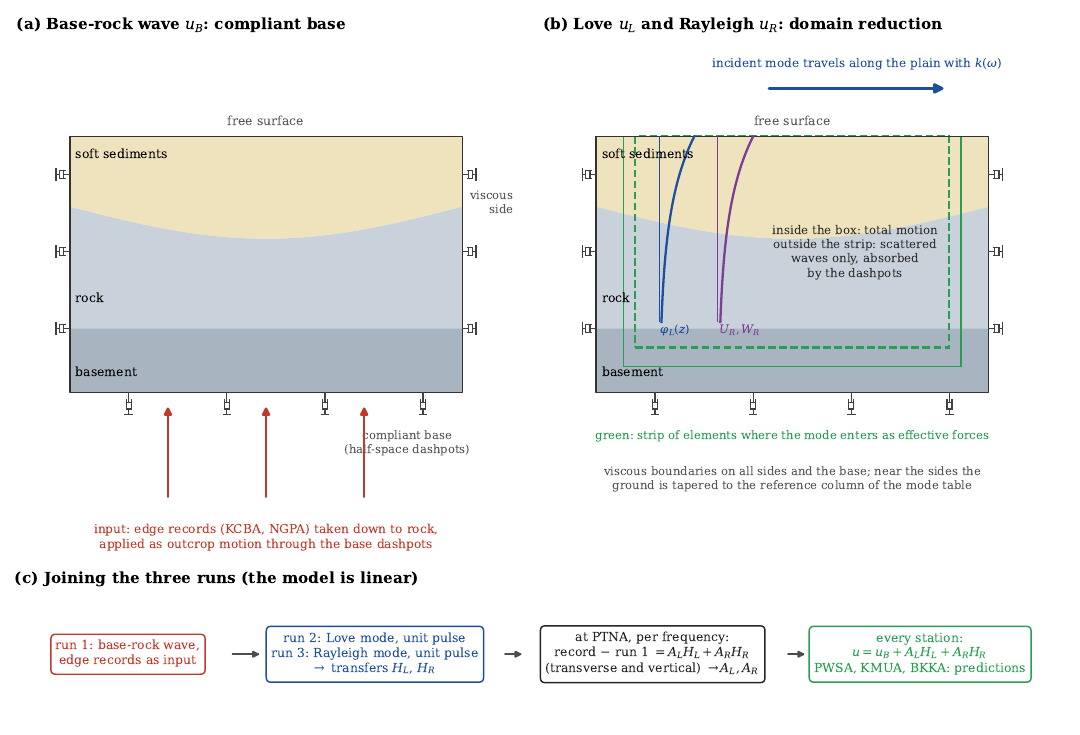}
\caption{How the proposed model shakes the three-dimensional basin (schematic, not to scale). (a) The base-rock wave $u_B$: a compliant base, the dashpots of the half-space through which the edge records, taken down to rock, enter as outcrop motion, with viscous sides. (b) The Love wave $u_L$ and the Rayleigh wave $u_R$ by domain reduction: the free field of the mode, its shape with depth ($\varphi_L$; $U_R$ and $W_R$) travelling along the plain with its complex wavenumber $k(\omega)$, is prescribed on the strip of elements between the two green lines; inside the box the motion is total, outside the strip only the scattered waves remain and are absorbed by the viscous boundaries; near the sides the ground is tapered to the reference column of the mode table. (c) The three runs are joined by linear superposition, with the strengths $A_L$ and $A_R$ of the modes fixed at PTNA, so that PWSA, KMUA and BKKA are predictions.}
\label{fig:bcsketch}
\end{figure}

The guided modes enter a model from 19~km north of PTNA to the coast, 70 by 96~km on a 1~km mesh with 362,881 elements, whose 24 layers were merged to nine with a change of 0.1\,\% in the Love phase velocity at 3--8~s and which carries the modes down to a period of about 3.3~s. Near its sides the structure is tapered to one reference column, on which the incident modes are defined. Figure~\ref{fig:bcsketch} shows how the three waves enter the model. The base-rock wave enters through a compliant base, with the edge records applied as outcrop motion, under viscous sides. The Love and Rayleigh modes enter by domain reduction, because their free field is prescribed on a strip of elements around an inner box two cells inside the sides and 600~m into the basement, which turns it into effective forces, so the inside carries the total motion and the outside only the scattered waves, which viscous boundaries absorb. Each mode is run with a unit pulse, and since the model is linear the three runs add (a single run with two of the waves reproduces their sum within 0.88--1.01; Supplementary Section~S10). The strengths of the two modes are solved at each frequency from what the base-rock run leaves of the transverse and the vertical records of PTNA, so PWSA, KMUA and BKKA, 28--44~km downstream, are predictions.

\subsection{The guided Rayleigh mode over a deep basement}
\label{sec:deep}

The radial motion of the city is as large as the transverse one, and the records identify it as a Rayleigh wave (Fig.~\ref{fig:loveellip}). At the edge stations the radial motion at 0.1--0.2~Hz correlates with the vertical motion shifted by a quarter period, with coefficients of \LvRayKcbaCc\ and \LvRayNgpaCc, and in the city the ratio of the radial to the vertical motion peaks at 10--17 near 0.15~Hz with a trough near twice that frequency, as a Rayleigh mode does over a strong contrast at depth. Over the starting structure the Rayleigh mode is too weak in its horizontal motion to carry this radial motion (Supplementary Section~S9), but the same ratio fixes the deeper structure over which it is strong.

A column with a basement of about 3,200~m/s under a rock of 1,316~m/s reproduces the recorded peak frequencies with the basement at \LvEllPtnaZb~m under PTNA and \LvEllBkkaZb--\LvEllKmuaZb~m under the city, while keeping the fit of the Love wave. These depths exceed the 1.5--2.1~km of the published surveys, among them a layer of 2,000--3,200~m/s at 1,500--1,900~m in southern Bangkok \citep{wongpanit2017} and basement depths of 450--2,100~m quoted by \citet{subedi2021} after \citet{phienwej2006}. The depth trades against the velocity of the rock above the contrast, so these values are an upper estimate, but the records require a contrast far stronger and deeper than the basement of 2,036~m/s at 1,331~m of the starting structure.

Over such a contrast the Rayleigh mode carries the radial motion, so it was entered as a third incident wave in the same way as the Love mode. Its table gives at each frequency the complex wavenumber and the shapes with depth of the horizontal and the vertical motion of the fundamental mode, and its signal is the vertical acceleration at the surface. In a test with 10~m of soil over a stiffer half-space the surface motion inside the input box matches the exact mode within 1.5\,\% at 2.5~Hz and 3.4\,\% at 1.5~Hz for both components, and the start-up tail outside the box, which comes from the quarter-period lag of the horizontal motion, is 0.8\,\% of the peak for the input pulse of the Bangkok runs (Supplementary Section~S9). With the ground fitted in Section~\ref{sec:fit} the reference column has a ratio of the radial to the vertical motion of about 8 at 6~s and a Rayleigh group velocity of \RyUR~km/s there.

\subsection{Calibration and result of the proposed model}
\label{sec:fit}

The proposed model is calibrated with its inputs used exactly as recorded and only physical parameters free, so the fitted model describes the ground and can be carried to another earthquake. Seven parameters were fitted, each within the range that the surveys or the geology of the plain allow (Table~\ref{tab:fit}): the velocity of the rock under the sediments, the depth and the velocity of the basement, and multipliers on the published velocities and damping ratios above and below 100~m. The misfit includes the arrival of the transverse wave train, because a fit to the spectra alone, with a misfit of \NfFreeRms, raised the group velocity of the Love mode to \NfFreeUsix~km/s at 6~s, far above the measured 0.84--1.09~km/s.

\begin{figure}[!tbp]
\centering
\includegraphics[width=\linewidth]{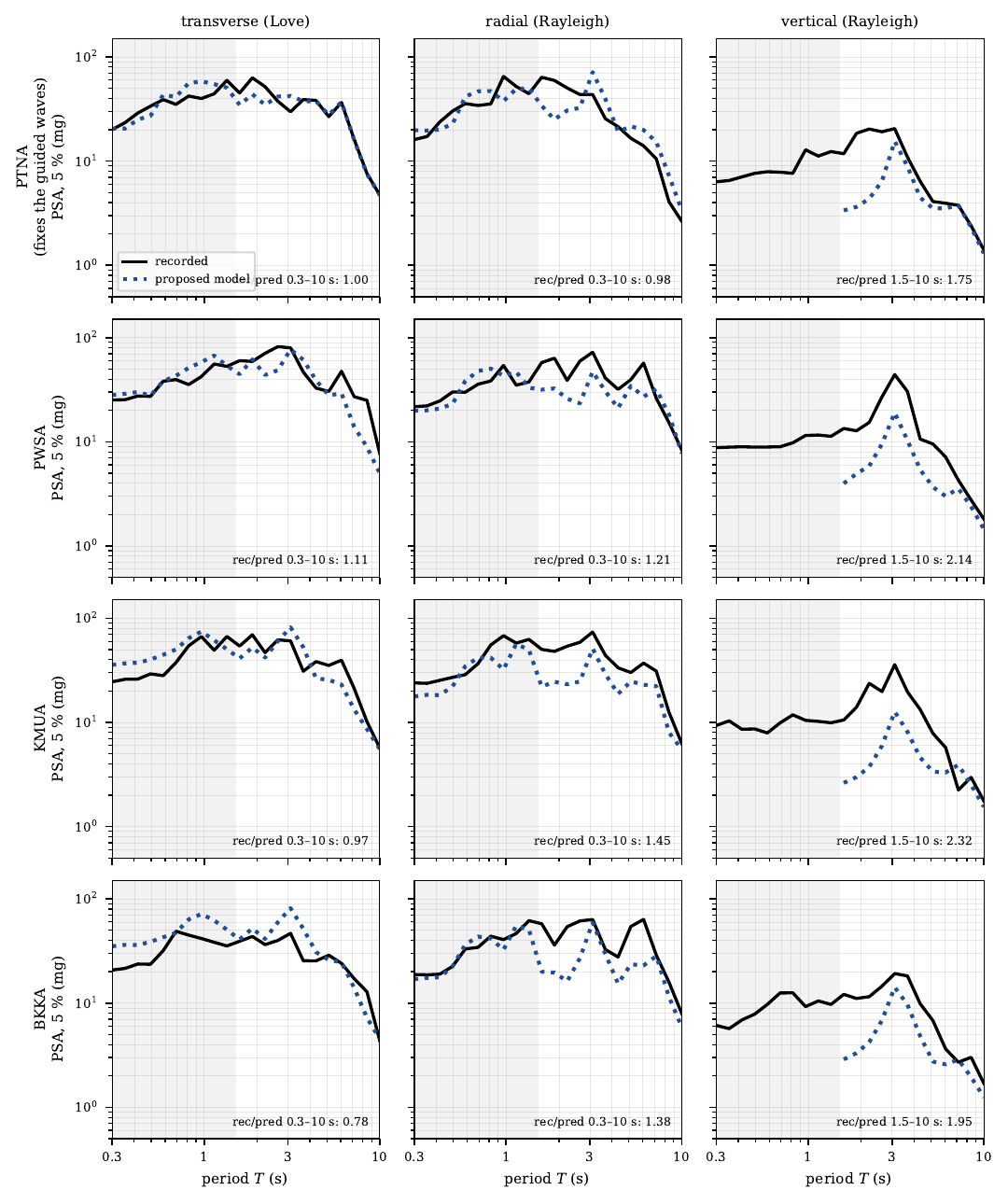}
\caption{Recorded response spectra (5\,\% damped) against the proposed model by component, at PTNA and the three city stations, with the record of NGPA, taken down to rock, as the input: transverse, mainly carried by the Love wave; radial, by the Rayleigh and the base-rock waves; and vertical, by the Rayleigh wave alone. The proposed model is the three-dimensional run with the base-rock, Love and Rayleigh waves at periods of 1.5~s and longer, and below 1.5~s (shaded), where the 1~km mesh does not resolve the waves, the columns and mode theory of the same model; its vertical motion comes only from the Rayleigh wave and is shown from 1.5~s. PTNA fixes the strengths of the Love and Rayleigh waves, so its transverse and vertical motion are fitted there; PWSA, KMUA and BKKA are predictions. The alternatives are compared in Section~\ref{sec:ablation}.}
\label{fig:fit}
\end{figure}

The calibration runs in four steps (Supplementary Section~S12). A fast forward model predicts the spectra of the city for a trial set of the seven parameters in about 3~s, because the base-rock wave passes through the exact column under each station, driven by both edge records taken down to rock, and the Love and Rayleigh waves are carried from PTNA by the modes of the reference column, the radial motion through the ellipticity of the column of each station. A misfit joins the logarithmic residuals of the horizontal spectra of PWSA, KMUA and BKKA at 22 periods from 0.3 to 10~s with the lag of the transverse wave train. Differential evolution, with 70 trial sets over 60 generations within the bounds of Table~\ref{tab:fit}, finds its minimum, and three fits that each leave out one station test it. Finally, the three-dimensional model is rebuilt with the fitted parameters and run, which checks the fast model (Supplementary Section~S11) and gives the result of Fig.~\ref{fig:fit}.

Fitted with all three waves, the ground has a rock of \RyVr~m/s and a basement of \RyVb~m/s at \RyZb~m, velocities below 100~m \RyCdeepPct\,\% lower than in the profile and damping \RyFtop\ times the published values in the top 100~m and \RyFdeep\ times below, with no parameter at a bound. The recorded spectra of the city are then \RyAll\ times the predicted ones on average with a scatter of \RyRms, \RyShort\ times below 1~s, \RyMid\ times at 1--3~s and \RyLong\ times at 3--10~s, with the transverse component at 3--10~s \RyT\ times and the radial one \RyR\ times the prediction. The transverse train arrives within \RyLagT~s, although the Love group velocity of \RyUL~km/s at 6~s lies below the 0.84--1.09~km/s measured across the city.

Two tests use what the fit does not see. The recorded vertical motion of the city, which is not in the misfit, is \RyZ\ times the predicted one at 3--10~s, so the vertical motion that the Rayleigh wave carries from PTNA decays too fast along the path. Leaving one station out, the fit predicts KMUA with a misfit of \RyLooKmua\ and BKKA with \RyLooBkka, against \RyLooInMin--\RyLooInMax\ for the stations it includes, but PWSA with only \RyLooPwsa, because the ellipticity of its column peaks sharply near 6~s, and the basement stays between \RyLooZbMin\ and \RyLooZbMax~m in the three fits.

The three-dimensional model confirms the gain and shows where the fit falls short (Fig.~\ref{fig:fit}). Base-rock, Love and Rayleigh runs on the 1~km model rebuilt with the fitted parameters, driven by the record of NGPA, give spectra at 1.5--10~s of \RyThreeFastMin--\RyThreeFastMax\ times those of the fast model for the same input, the lowest at PWSA, where the three-dimensional field smooths the sharp ellipticity of the column. The recorded spectra of the city at 1.5--10~s are then \RyThreeCity\ times the predicted ones with a scatter of \RyThreeRms, against \NfThreeCity\ for the fit with the Love wave alone, the transverse component at 3--10~s is within \RyThreeTMin--\RyThreeTMax, and the radial one is \RyThreeRMin--\RyThreeRMax\ times too low, against \NfThreeRMin--\NfThreeRMax\ without the Rayleigh wave, while at PTNA, where both strengths are fixed, the ratio is \RyThreePtna. Joined at 1.5~s to the columns, which the 1~km mesh cannot replace at shorter periods, the prediction over 0.3--10~s is \RyHybR\ times below the records with a scatter of \RyHybRms, and \RyHybShort, \RyHybMid\ and \RyHybLong\ times below them at 0.3--1, 1--3 and 3--10~s.

Two misfits remain, and they are reported rather than absorbed. The recorded spectra of PWSA, KMUA and BKKA peak near 6~s at about 50~mg, where the three-dimensional model gives 20--27~mg, so the ratio at 5--7.5~s is \RyHybSix, and the band of 1.5--3~s falls 1.3--1.5 times short, while the model has a peak near 3~s, the resonance of the sediments over the rock, that the records do not show. PTNA is matched at 6~s, so the recorded motion at 6~s grows from PTNA to the city, which none of the variants of Section~\ref{sec:ablation} does.

Table~\ref{tab:complit} sets the fitted ground against previous studies. The sediments and the rock under them stay within the published values, the velocities of the upper 100~m within 5\,\% of the profile and the rock inside the range of \citet{pananont2025}, whereas the basement lies 0.3--0.5~km deeper and is slightly stiffer than published, as the ratio of the radial to the vertical motion also requires. The damping, about twice the published values in the upper 100~m and well below them deeper, and the Love group velocity, about 20\,\% slower at 6~s than the speed measured across the city, are the parts of the fitted ground that a survey of the deep structure would test first.

\begin{table}[!tbp]
\centering
\caption{Calibration of case~2 with physical parameters, every input used as recorded: the seven parameters, their bounds, case~2 as used in Sections~5.3--5.4, the fit with the Love wave only, the fit with the Love and Rayleigh waves and the edge records taken down to rock (the result of this study), and the range of the three fits of the latter that each left out one station of the city. An asterisk marks a value at its bound; $^{\dagger}$ the speed measured across the city. The multipliers apply to the published shear wave velocities and damping ratios.}
\label{tab:fit}
\scriptsize\setlength{\tabcolsep}{2.5pt}
\begin{tabularx}{\linewidth}{L r r r r r}
\toprule
Parameter & Bounds & Case 2, Sec.~5.3 & Love & Love + Rayleigh & Leave one out \\
\midrule
Rock $V_s$ (m/s) & 800--1,500 & 1,053 & 1,342 & 1,290 & 1,153--1,295 \\
Basement depth (m) & 1,000--3,000 & 1,331 & 2,751 & 2,389 & 2,040--2,402 \\
Basement $V_s$ (m/s) & 2,000--3,500 & 2,036 & 3,497$^{*}$ & 3,332 & 3,299--3,473 \\
$V_s$ mult., top 100 m & 0.80--1.25 & 1.25$^{*}$ & 1.01 & 0.95 & 0.93--1.02 \\
$V_s$ mult., 100 m to rock & 0.80--1.20 & 1.00 & 0.85 & 0.89 & 0.88--0.97 \\
Damping mult., top 100 m & 0.50--2.00 & 2.00$^{*}$ & 1.99$^{*}$ & 1.96 & 1.88--2.00 \\
Damping mult., below 100 m & 0.12--1.00 & 0.25 & 0.94 & 0.29 & 0.29--0.80 \\
\midrule
Edge records & & as recorded & as recorded & at rock & \\
RMS $\ln$ PSA, 0.3--10 s & & 0.73 & 0.58 & 0.38 & 0.36--0.83 (left out) \\
$R$, 0.3--10 s & & 1.40 & 1.09 & 0.98 & \\
$R$ radial, 3--10 s & & & 3.07 & 1.28 & \\
Love $U$ at 6 s (km/s) & 0.84--1.09$^{\dagger}$ & 0.88 & 0.73 & 0.69 & \\
\bottomrule
\end{tabularx}
\end{table}

\begin{table}[!tbp]
\centering
\caption{The ground of the proposed model against previous studies. The profile of Table~\ref{tab:profile} is a compilation, with the layering of the borehole record \citep{sinsakul2000} and velocities whose time averages agree with the array surveys of \citet{poovarodom2014}; it is not taken from a single publication. The damping ratios of the profile are the strain-compatible values of an equivalent-linear analysis with the curves of \citet{darendeli2001}. The group velocity is measured in this study (Section~\ref{sec:love}).}
\label{tab:complit}
\scriptsize\setlength{\tabcolsep}{3pt}
\begin{tabularx}{\linewidth}{>{\raggedright\arraybackslash}p{2.6cm} >{\raggedright\arraybackslash}X >{\raggedright\arraybackslash}p{2.3cm} >{\raggedright\arraybackslash}p{2.0cm}}
\toprule
Parameter & Previous studies & Proposed model & Comparison \\
\midrule
$V_s$, top 100~m & 66--443~m/s, profile of Table~\ref{tab:profile}; time averages 143~m/s to 30~m and 246~m/s to 100~m \citep{poovarodom2014} & 63--420~m/s ($\times$\RyCtop) & within 5\,\% \\
$V_s$, 100~m to the rock & 495--895~m/s, same profile; time averages 401~m/s to 300~m and 513~m/s to 500~m \citep{poovarodom2014} & 442--800~m/s ($\times$\RyCdeep) & \RyCdeepPct\,\% slower \\
Depth of the sediments & 550--800~m \citep{poovarodom2014}; 545--800~m under the TMD stations \citep{ornthammarath2025} & same depths & same \\
Rock $V_s$ under the sediments & 1,000--1,500~m/s \citep{pananont2025}; 2,000~m/s \citep{poovarodom2014} & \RyVr~m/s & inside the range of \citet{pananont2025} \\
Basement $V_s$ & more than 2,000~m/s \citep{pananont2025}; 2,000--3,200~m/s \citep{wongpanit2017} & \RyVb~m/s & just above the published upper value \\
Basement depth & 1,500--1,900~m \citep{wongpanit2017}; 450--2,100~m \citep{subedi2021} after \citet{phienwej2006}; more than 1,000~m \citep{pananont2025} & \RyZb~m (\RyLooZbMin--\RyLooZbMax~m leaving one station out) & 0.3--0.5~km deeper than published \\
Damping, top 100~m & 0.75--3.2\,\% \citep{darendeli2001} & 1.5--6.3\,\% ($\times$\RyFtop) & twice published \\
Damping, deep sediments and rock & 0.4--0.7\,\%, rock 0.5\,\% \citep{darendeli2001} & 0.12--0.20\,\% ($\times$\RyFdeep) & below published \\
Edge stations KCBA, NGPA & NEHRP class C, $V_{s30}$ of 360--760~m/s \citep{ornthammarath2025} & 30~m of 360~m/s & lower bound of class C \\
Resonance of the deep basin & horizontal-to-vertical peak at 4--7~s \citep{subedi2021,pananont2026,stolte2026} & Rayleigh ellipticity peak near 6~s & consistent \\
Group velocity at 6~s & 0.84--1.09~km/s, measured across the city & Love \RyUL~km/s & about 20\,\% slower \\
\bottomrule
\end{tabularx}
\end{table}

\section{Ablation and comparison}
\label{sec:ablation}

The proposed model joins four parts: the edge records taken down to rock as the input of the base-rock wave, the guided Love wave, the guided Rayleigh wave and the ground fitted with physical parameters. Table~\ref{tab:ablation} and Fig.~\ref{fig:ablation} test it at the three city stations, with every input as recorded, against variants that remove or replace one part, add structure or drive the whole plain from its edge. The variants fall into three groups that are compared only within each group: the columns and mode theory over 0.3--10~s (A1--A7), the three-dimensional runs over 1.5--10~s with NGPA as the input (B1, B2), and the whole plain over 5--9~s with KCBA and NGPA as the inputs (C1--C4).

\subsection{The parts of the proposed model}

\begin{figure}[!tbp]
\centering
\includegraphics[width=\linewidth]{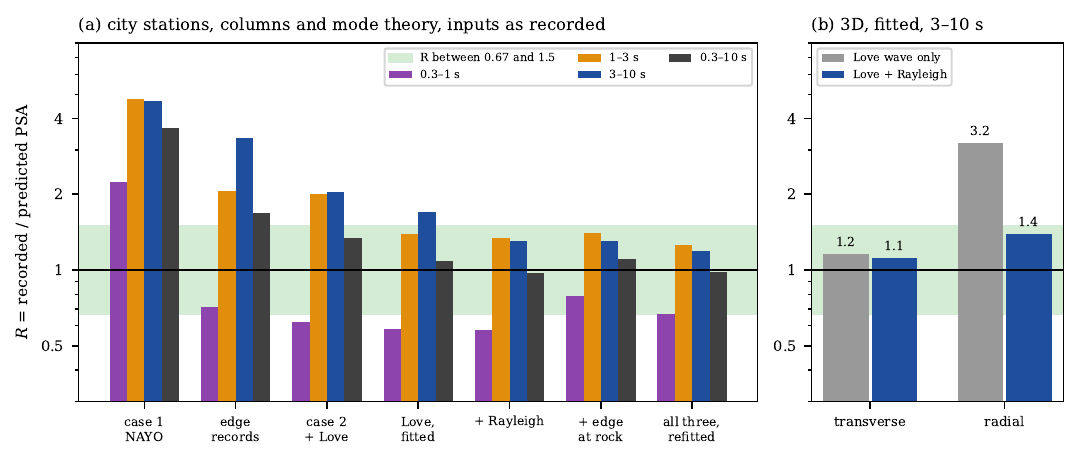}
\caption{How the misfit falls step by step. (a) Ratio $R$ of the recorded to the predicted spectral acceleration at PWSA, KMUA and BKKA, by period band, computed with the columns and the mode theory: the base-rock wave with NAYO as its input (case~1), the base-rock wave with the edge records, the base-rock wave plus the guided Love wave (case~2), the Love wave with the ground fitted, the guided Rayleigh wave added without changing the ground, the edge records taken down to rock, and the ground refitted with all three waves (Table~\ref{tab:fit}), all with the inputs as recorded. (b) $R$ for the transverse and the radial component at 3--10~s in three dimensions, for the fit with the Love wave only and for the fit with the Love and Rayleigh waves. The green band marks $R$ between 0.67 and 1.5.}
\label{fig:steps}
\end{figure}

\begin{figure}[!tbp]
\centering
\includegraphics[width=\linewidth]{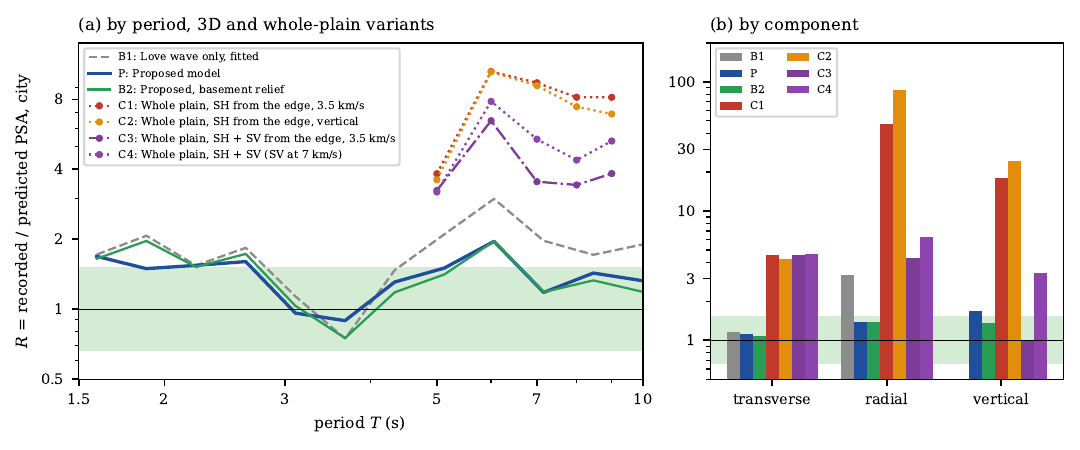}
\caption{Ablation and comparison at the city stations PWSA, KMUA and BKKA: (a) the ratio $R$ of the recorded to the predicted spectral acceleration by period for the three-dimensional variants (B1, P, B2; input NGPA) and the whole-plain variants (C1--C4; 5--9~s, mean over the inputs KCBA and NGPA); (b) $R$ by component, at 3--10~s for the three-dimensional variants and at 5--9~s for the whole plain. The labels are those of Table~\ref{tab:ablation}. The green band marks $R$ between 0.67 and 1.5.}
\label{fig:ablation}
\end{figure}

Each part of the proposed model removes a distinct part of the misfit. With the starting structure and the rock record of NAYO the recorded spectra of the city are \AbFAAR\ times the predicted ones (A1), and with the edge records as the input of the base-rock wave alone \AbFABR\ times (A2). The Love wave brings the average to \AbFACR\ (A3) and, with the ground fitted, to \AbFADR\ with a misfit of \AbFADRms\ (A4), but the radial motion stays \AbFADRad\ times too low. The Rayleigh wave, added without changing the ground, lowers the radial ratio to \AbFAERad\ and the misfit to \AbFAERms\ (A5), and taking the edge records down to rock lowers the misfit to \AbFAFRms, mostly below 1~s (A6). Refitted with all parts, the proposed model leaves a misfit of \AbFPRms, a transverse ratio of \AbFPT\ and a radial ratio of \AbFPRad, and a basement fixed under each station at the depth of its radial to vertical peak does not lower it further (A7, \AbFAGRms). Figure~\ref{fig:steps} draws these steps by period band: each lowers $R$ at 3--10~s, from \LvCmbFirstNayoBaseLong\ to \RyLong, whereas below 1~s the edge records overshoot until they are taken down to rock, and at 1--3~s no step brings $R$ below \RyMid.

\subsection{Three-dimensional variants}

In three dimensions the Rayleigh wave is the part that matters most. With the Love wave alone (B1) the recorded spectra of the city at 1.5--10~s are \AbTBAR\ times the predicted ones and the radial motion \AbTBARad\ times too low, and the proposed model brings these to \AbTPR\ and \AbTPRad, while the transverse ratio stays near \AbTPT. A basement that deepens from about 2.2~km under PTNA to 2.5--2.8~km under the city, following the ratios of the radial to the vertical motion (B2), leaves the horizontal level nearly unchanged at \AbTBBR, but brings the vertical motion of the city, which no variant fits, from \AbTPZ\ to \AbTBBZ\ times the prediction and the transverse arrivals within 4~s. It is a sound alternative with the same horizontal fit and a better vertical one, but the flat basement is kept because its depth comes from the same fit as the other parameters rather than from a separate inversion.

\subsection{The whole plain and the direction of arrival}

The model of the whole plain shows why the strengths of the guided waves are fixed inside the basin. Driven from the edge by a plane SH wave that travels at 3,500~m/s (C1) or arrives vertically (C2), the whole plain with the fitted ground under-predicts the city \AbWCAR\ and \AbWCBR\ times at 5--9~s, because the smooth basin amplifies the incident wave only 1.2--1.4 times at 6--7~s along the whole path and the radial motion stays almost absent. A plane SV wave driven by the radial edge records, which could generate Rayleigh waves at the edges of the basin, leaves the shortfall at \AbWCCR\ times with the wave at 3,500~m/s (C3) and \AbWCDR\ times at 7,000~m/s (C4), so a model driven from outside the basin cannot reproduce the amplification of 5--10 over the edge unless the regional surface waves themselves are known. Guided waves arriving from another direction than 330$^\circ$ change the ratio of the city at 5--7.5~s only within 1.18--1.65 and miss the arrival of the transverse train (Supplementary Section~S7).

\subsection{Main shock and aftershocks}

The aftershocks, recorded in the city only on vertical geophones, cannot drive the proposed model, whose inputs at the edge and at PTNA are not open for them, so they test the records and case~1 (Supplementary Section~S13). The vertical ratio of the city to NAYO is \BkAsRatMidLo--\BkAsRatMidHi\ at 0.2--0.5~Hz in the aftershocks against \BkAsRatMainMid\ in the main shock, and the ratio of the horizontal to the vertical motion at NAYO is nearly the same in all events, so the large horizontal motion of the main shock is made between the rock and the city. Simulated with case~1, the recorded peak vertical velocity of the city is \AsPgvLo--\AsPgvHi\ times the simulated one in the aftershocks and \AsPgvMain\ times in the main shock, which lies within their range. The proposed model falls short of the vertical motion of the main shock by \MaPropZLong\ at 3--10~s, against \MaPropHLong\ for the horizontal, because its base-rock wave is SH and carries no vertical motion.

\subsection{What the ablation shows}

The ablation supports the proposed model in three ways: each of its parts lowers the misfit, the alternatives with more structure do not lower it further, and the variants without a wave fixed inside the basin fall far short. It also marks what no variant supplies, the peak near 6~s in the city and the band of 1.5--3~s, which grow between PTNA and the city in the records but in none of the models.

\begin{table}[!tbp]
\centering
\caption{Ablation and comparison: the proposed model (P) against variants that remove, replace or add one part, at the three city stations PWSA, KMUA and BKKA. $R$ is the ratio of the recorded to the predicted spectral acceleration (geometric mean of the horizontal components, or the component named), RMS the root mean square of its natural logarithm over periods and stations; the vertical motion is not fitted in any variant. All inputs are used as recorded.}
\label{tab:ablation}
\scriptsize\setlength{\tabcolsep}{3pt}
\begin{tabularx}{\linewidth}{l L r r r r r}
\toprule
 & Variant & $R$ & RMS & $R$ transv. & $R$ radial & $R$ vertical \\
\midrule
\multicolumn{7}{l}{\emph{Columns and mode theory, both edge inputs, 0.3--10~s (components at 3--10~s)}} \\
A1 & Case 1: NAYO from below, published structure & 3.66 & 1.37 & -- & -- & -- \\
A2 & Base-rock wave, edge records & 1.69 & 0.91 & -- & -- & -- \\
A3 & + Love wave, ground of Sec. 5.3 & 1.35 & 0.71 & -- & -- & -- \\
A4 & Love wave, ground fitted & 1.09 & 0.58 & 1.20 & 3.07 & -- \\
A5 & + Rayleigh wave, same ground & 0.98 & 0.50 & 1.20 & 1.47 & 1.95 \\
A6 & + edge records at rock, same ground & 1.11 & 0.40 & 1.21 & 1.47 & 1.95 \\
P & \textbf{Proposed model} & 0.98 & 0.38 & 1.17 & 1.28 & 1.70 \\
A7 & Proposed, station basement depths fixed & 1.00 & 0.40 & 1.23 & 1.45 & 1.72 \\
\midrule
\multicolumn{7}{l}{\emph{Three-dimensional model, input NGPA, 1.5--10~s (components at 3--10~s)}} \\
B1 & Love wave only, fitted (3D) & 1.68 & 0.63 & 1.16 & 3.21 & -- \\
P & \textbf{Proposed model (3D)} & 1.38 & 0.41 & 1.12 & 1.39 & 1.70 \\
B2 & Proposed, basement relief (3D) & 1.36 & 0.43 & 1.09 & 1.38 & 1.36 \\
\midrule
\multicolumn{7}{l}{\emph{Whole plain, 216 by 276~km at 3~km, inputs KCBA and NGPA, 5--9~s}} \\
C1 & Whole plain, SH from the edge, 3.5 km/s & 7.60 & -- & 4.61 & 46.90 & 18.09 \\
C2 & Whole plain, SH from the edge, vertical & 7.08 & -- & 4.27 & 85.86 & 24.51 \\
C3 & Whole plain, SH + SV from the edge, 3.5 km/s & 3.96 & -- & 4.56 & 4.36 & 0.99 \\
C4 & Whole plain, SH + SV (SV at 7 km/s) & 5.00 & -- & 4.61 & 6.28 & 3.33 \\
\bottomrule
\end{tabularx}
\end{table}

\section{Discussion}
\label{sec:discussion}

\subsection{What a wave from below explains and what the waveforms add}

The comparison separates the three effects named in the introduction, since the layers explain the short periods, the basin shape adds almost nothing to a wave from below, and neither explains a shortfall of about four that grows with period. Four lines of evidence point to waves that arrive horizontally through the basin as the missing part. The class C stations outside the basin already record 3--5 times the NAYO motion at 1--3~s, so more energy enters the basin than a rock record at the same distance suggests. \citet{ornthammarath2025} identify the late phase of the records at 0.1--0.2~Hz as Love waves, which an input arriving vertically at the base cannot generate. The shortfall of duration lies in the east-west component, close to the transverse direction for waves arriving from the north-north-west along the plain. And the aftershocks show that the missing long-period energy is horizontally polarised, as Love waves are, and as Rayleigh waves are in the basin, where their radial motion is 10--17 times their vertical motion near 0.15~Hz.

The waveforms of Section~\ref{sec:love} divide the shortfall of about four into three parts. About half of it was the choice of NAYO as the reference, since the edge of the plain receives 1.5--4.1 times its motion at 1--5~s, which brings the ratio $R$ over 0.3--10~s from \LvCmbFirstNayoBaseAll\ to \LvCmbFirstEdgeBaseAll. A second part is the guided surface waves, which no plane wave from below or from the side excites in the model and which the guided-mode inputs supply (Section~\ref{sec:fit}). The third is the peak near 6~s and the band of 1.5--3~s, which remain \RyHybSix\ and \RyHybMid\ times too low. The supershear rupture may also raise the regional motion, since \citet{ornthammarath2026} find large positive residuals at azimuths of 110--155$^\circ$ from the fault, but the reference stations of this study lie at 147--157$^\circ$ and 900--1,030~km, at the edge and beyond the range of that finding, and the basin-to-edge ratio of \LvAmpHLo\ at 5--10~s is measured over less than 110~km on nearly the same path.

\subsection{Why the basin amplifies the long-period motion}
\label{sec:mechanism}

\begin{figure}[!tbp]
\centering
\includegraphics[width=\linewidth]{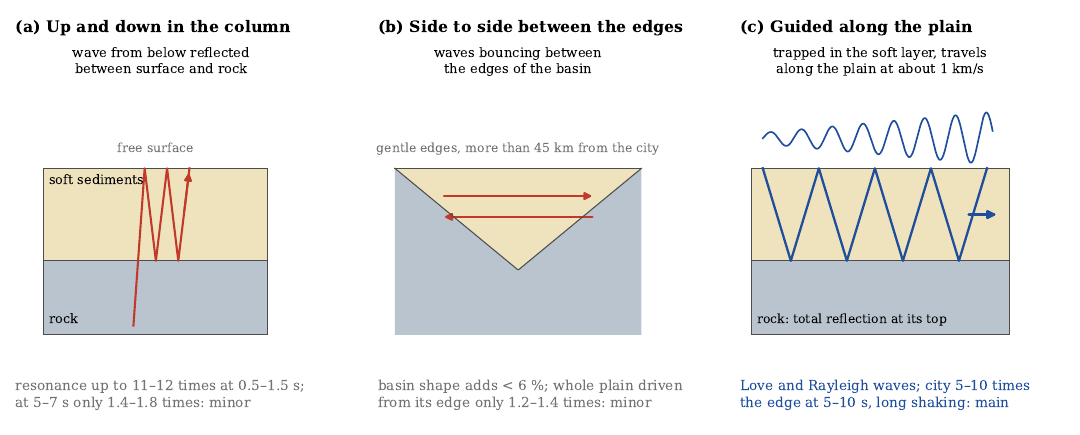}
\caption{Three ways in which a basin amplifies the motion, with the evidence of this study for Bangkok (schematic, not to scale): (a) waves from below reverberating between the surface and the rock, which control the short periods; (b) waves reflected between the edges of the basin, a small effect for the wide plain with gentle edges; (c) surface waves guided along the plain, trapped in the soft sediments by reflection at their base and at the surface, which carry the long-period motion.}
\label{fig:mechanism}
\end{figure}

A basin can amplify the motion in three ways (Fig.~\ref{fig:mechanism}), and the records and models of this study weigh them. Waves from below that reverberate between the surface and the rock explain the short periods, with amplifications of up to 11--12 at 0.5--1.5~s, but give only 1.4--1.8 at 5--7~s, where the records are 4--10 times those of the stations outside the basin. Waves reflected between the edges add little, because the edges of the plain are gentle and more than 45~km from the city, so the basin shape changes the response to a wave from below by less than 6\,\% and the whole plain driven from its edge amplifies the incident wave only 1.2--1.4 times at 6--7~s. The long-period motion comes instead from waves guided along the plain and trapped in the soft sediments by reflection at their base and at the surface, which three observations identify: the horizontal motion of the city at 5--10~s is \LvAmpHLo\ times that of the edge whereas the vertical motion is \LvAmpZLo\ times, the long-period wave train crosses the city at about 1~km/s, and the ratio of the radial to the vertical motion peaks at 10--17 near 0.15~Hz. The proposed model, built on these guided waves, reproduces the transverse long-period motion within \RyThreeTMin--\RyThreeTMax\ in three dimensions, whereas every model driven only from below or from the edge falls about four times short or more.

\subsection{Comparison with other basins}

Bangkok behaves like the other soft-sediment basins shaken by large earthquakes, in none of which a vertically incident column explains the long-period motion (Supplementary Section~S3, Table~S2). In Osaka during the 2011 Tohoku earthquake, 770~km away, the motion in the basin was more than 20 times that just outside it and one-dimensional site response fell three times short at the wrong period, whereas the surface-wave amplification of the same profile matched both \citep{tsai2017,bowden2017}. In Mexico City, whose lacustrine clay of 30--100~m/s resembles the marine clay of Bangkok, the long shaking of 1985 has been traced to regional Lg waves and to surface-wave overtones of the deep basin \citep{campillo1988,cruzatienza2016}, and in Kathmandu, Kanto and Yufutsu the long-period peaks came from surface waves generated at basin edges \citep{asimaki2017,furumura2007,hatayama2007,koketsu2008}, whereas in Singapore, with 50~m of marine clay and a period of about 1~s, one-dimensional columns reproduce the records of distant Sumatra earthquakes \citep{panlee2002}. Bangkok has no steep edge within 45~km of its stations, so its long-period motion must arrive with the incident field along the plain.

\subsection{Implications and limitations}

For engineering use, the records themselves show that an earthquake 670~km away reached the level of the maximum considered earthquake of the Thai design spectrum at 6~s, the longest period that the standard covers, at three of the five stations in Bangkok, whereas one-dimensional site response with a rock input, the basis of the design spectrum, falls several times short at 5--7~s. The proposed model reproduces the transverse and most of the radial long-period motion with physical parameters only and could estimate it between the stations and for other distant earthquakes from the same direction, provided the guided waves entering the plain are known, but it under-predicts the peak near 6~s by about \RyHybSix. For the geological characterisation of the plain, the long-period hazard depends less on the local layering, which is well known, than on the deep structure and the regional path, which are not. The fitted basement of \RyVb~m/s at \RyZb~m and the depth of 2.2--2.9~km that the ratio of the radial to the vertical motion implies exceed the published 1.5--2.1~km \citep{wongpanit2017,subedi2021}, and a mapped deep basement is the single geological input whose survey would most change a future model.

The study has clear limits. The bedrock geometry between the stations is an interpolation, and the comparison of the published structure with the records in Section~\ref{sec:results} used spectra digitised from a published figure whose horizontal component is not stated. The waveforms come from seven stations only, four of them on the surface in the basin and three of those within 16~km, so the direction of the guided waves cannot be resolved, the start times of five records are inferred, and the edge stations stand on class C ground and are filtered at 0.1~Hz. The strengths of the guided waves are taken from PTNA, so the model carries the waves over 28--44~km and does not predict them from the source, the edge records are taken down to rock through a nominal class C layer rather than a measured profile, PWSA is not predicted when it is left out of the fit, and the fit rests on three stations and one earthquake. The soil was taken as linear, which suits the strains below 0.01\% of this event but not a stronger one. The peak near 6~s and the 1.5--3~s band, which the guided waves do not explain, point to the next steps: a mapped deep basement, from the wells and seismic lines of the Cenozoic basins under the plain or from long-period arrays at more sites, horizontal records of the aftershocks, and a model of the whole plain fine enough to generate the guided waves rather than receive them.

\section{Conclusions}

A three-dimensional finite element model of the Bangkok basin, \BkTwoXkm\ by \BkTwoYkm~km, built from open data, was compared with the records of the 2025 $M_w$~7.7 Mandalay earthquake with every input used as recorded. Shaken from below by the NAYO rock record as recorded, the columns of the published structure under-predict the recorded PGA \BkLitRatPga\ times, the PGV \BkLitRatPgv\ times and the spectra typically \BkUncRmsFac\ times, by more at longer periods, and no structure within the published ranges reaches the recorded long-period amplification. The basin shape changes the response to such a wave by less than 6\%, and five aftershocks show that the vertical motion at long periods is reproduced whereas the horizontal motion of the main shock is not, so the missing energy is horizontally polarised.

The waveforms of seven TMD stations locate it. The western edge of the plain receives a Love wave at 2--5~s, the horizontal motion of the basin at 5--10~s is \LvAmpHLo\ times that of the edge whereas the vertical motion is \LvAmpZLo\ times, and the long-period wave train crosses the city at about 1~km/s. With the edge records as input the shortfall of the columns falls from about four to \LvCmbFirstEdgeBaseAll, and the rest lies at long periods. The recorded spectra themselves reached 1.2--1.6 times the design value of Bangkok at 6~s.

The guided Love and Rayleigh modes of the sediments, entered through the domain reduction method, verified against the exact modes within 0.1\,\% for the Love mode and 1.5--3.4\,\% for the Rayleigh mode, and fixed in strength by the transverse and vertical records of PTNA, supply the transverse and the radial motion. With every input used as recorded and seven physical parameters fitted within their survey ranges, none at a bound, the model reaches \RyAll\ of the recorded level of the city with a scatter of \RyRms, the transverse long-period motion within \RyT\ and the radial within \RyR, and three-dimensional runs with the fitted parameters bring the ratio of the city at 1.5--10~s from \NfThreeCity\ to \RyThreeCity\ and the radial ratio from \RyOldThreeR\ to \RyThreeR.

The long-period motion of the city is thus amplified mainly by Love and Rayleigh waves trapped in the soft sediments and guided slowly along the plain, whereas the resonance of the soil column gives only 1.4--1.8 times at 5--7~s and reflection between the gentle edges of the basin adds little. An ablation shows that each part of the proposed model lowers the misfit and that the whole plain driven from its edge falls \AbWCAR\ times short, so the guided waves must be fixed inside the basin. The peak near 6~s at the city stations and the band of 1.5--3~s remain \RyHybSix\ and \RyHybMid\ times too low, and PWSA is not predicted when it is left out of the fit. The fitted basement of \RyVb~m/s at \RyZb~m and the ratio of the radial to the vertical motion, which peaks at 10--17 near 0.15~Hz in the city, both require a contrast far deeper than the published basement, and a mapped deep basement with a model of the whole plain is what a predictive model of the long-period motion of Bangkok needs next.

\section*{Data and code availability}

The accelerograms of the TMD stations used in Section~\ref{sec:love} are records of the Thai Meteorological Department and are not open. The TM broadband records of NAYO and PANO and their aftershock records are open at the EarthScope Data Management Center, and the records of the Raspberry Shakes AM.S150A and AM.R8EF0 are open at the Raspberry Shake FDSN service. The peak values, durations and coordinates of the TMD stations are taken from Table~2 of \citet{ornthammarath2025}, whose spectra were digitised from its Fig.~12 (CC~BY~4.0). The Copernicus GLO-30 surface model is open on the Copernicus and AWS open-data services. The basin geometry, input motions, digitised spectra and the scripts that build the model and the figures are available in the \texttt{paper\_cal} folder of the Tellus3D source \citep{youwai2026}.

\section*{Declaration of competing interest}

The authors declare that they have no known competing financial interests or personal relationships that could have appeared to influence the work reported in this paper.

\section*{Supplementary data}

The supplementary material (Sections S1--S13, Figs.~S1--S14 and Tables~S1--S3) follows the references of this preprint.

\clearpage
\appendix
\setcounter{section}{0}
\setcounter{figure}{0}
\setcounter{table}{0}
\setcounter{equation}{0}
\renewcommand{\thesection}{S\arabic{section}}
\renewcommand{\thefigure}{S\arabic{figure}}
\renewcommand{\thetable}{S\arabic{table}}
\renewcommand{\theequation}{S\arabic{equation}}
\begin{center}
{\Large\bfseries Supplementary material}
\end{center}

This supplement gives the details behind the main text: the records and the rebuilding of the rock input (S1), the mesh and boundaries (S2), the comparison with other basins (S3), and for Section~5 of the main paper the TMD waveforms (S4), the speed of the wave train (S5), the columns driven by the edge records (S6), the plane-wave runs of the whole plain (S7), the guided Love mode (S8), the tests of the radial motion (S9), the single run with both waves (S10) and the intermediate models of the Love wave (S11) and the calibration of the proposed model (S12), and the comparison of the main shock with the aftershocks (S13).

\section{Records and rock input}
\label{sec:s1}

\paragraph{The citizen record of the main shock.} The Raspberry Shake AM.S150A in Nonthaburi, 13~km north of the city centre, recorded the vertical velocity with a 4.5~Hz geophone at 100 samples per second. Its record corrected for the instrument has a peak of 3.2~cm/s between 0.05 and 1.5~Hz, 298~s after the origin, with a pre-event noise four orders of magnitude lower. The peak lies below the vertical PGV of PWSA and BKSI (4.8 and 4.1~cm/s), 10 and 15~km away in the deeper centre of the basin, and above that of PTNA (2.4~cm/s) near its edge, which supports the reading of its response. Four other Raspberry Shakes within 40~km of the city returned no data for the event.

\paragraph{Choice of the rock input.} Of the fourteen TM stations within 1,600~km of the rupture, CMMT, LOEI, NONG and PBKT, all north of 15$^\circ$N, were saturated for most of the shaking, the three channels of TMDB in Bangkok were out of service and SRDT returned no data, so only PANO, SURA and SRIT recorded without clipping. NAYO, at the Khun Dan dam on the north-eastern edge of the basin, stands \BkNayoRjb~km from the rupture and lost only three runs of 0.25--0.58~s on the east component, one of 0.67~s on the north and one of 1.2~s on the vertical, all at the arrival of the S waves. PANO, on the Khorat plateau \BkPanoRjb~km from the rupture, is not clipped and serves as the alternative input.

\begin{figure}[!tbp]
\centering
\includegraphics[width=\linewidth]{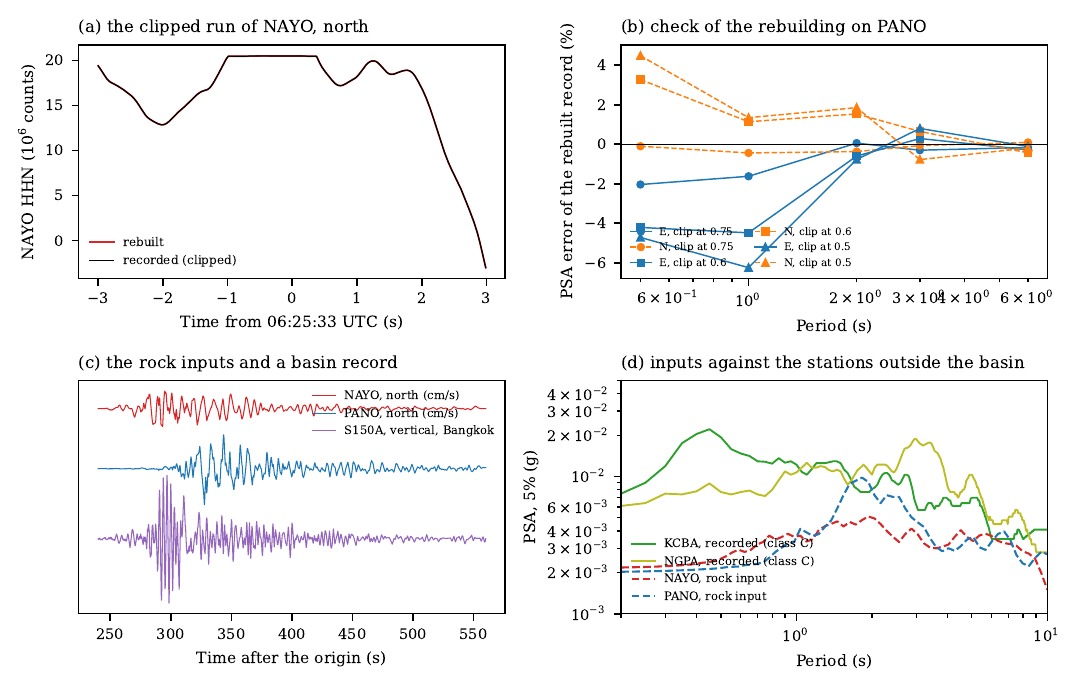}
\caption{The rock input: (a) the clipped run of the north component of NAYO and its rebuilding; (b) the error of the rebuilt spectrum when the unclipped PANO record is clipped at 0.75, 0.6 and 0.5 of its peak and rebuilt; (c) the north velocity of NAYO and PANO and the vertical velocity of the Raspberry Shake S150A in Bangkok, offset for clarity; (d) the spectra of the two inputs against the stations KCBA and NGPA outside the basin.}
\label{fig:input}
\end{figure}

\paragraph{Rebuilding the clipped runs.} The clipped runs of NAYO were rebuilt with a cubic Hermite curve that matches the value and slope of the record at both ends of each run, the slopes taken from a line through the eight samples next to each end. The record approached the clip level on the broad crests of slow waves, so the rebuilt peaks exceed it by less than 0.1\%. To check the method, the unclipped PANO record was clipped at 0.75, 0.6 and 0.5 of its peak and rebuilt in the same way (Fig.~\ref{fig:input}b). At the clip levels of 0.75 and 0.6, whose runs are as long as those of NAYO, the rebuilt records reproduce the PGA of the original within \BkDeclipPga\%, its PGV within \BkDeclipPgv\% and its spectrum at 0.5--6~s within \BkDeclipPsa\%. The runs of the model used an earlier rebuilding with a fitted polynomial, whose input differs from the final one by at most 0.4\% of the peak. The records were resampled at 0.02~s, and their horizontal components were turned into the radial and transverse directions of the station and back into east and north with the azimuth of Bangkok, which differs by \BkNayoBazDiff$^\circ$ for NAYO.

\paragraph{Aftershock records.} The aftershocks were recorded by S150A and by R8EF0 in the west of the city (13.78$^\circ$N, 100.40$^\circ$E), installed in April 2025 with a vertical geophone and a horizontal accelerometer whose noise exceeds the aftershock motion (Table~\ref{tab:aftershocks}). The records were corrected for the instrument, band-passed between 0.05 and 1.5~Hz and cut to a window of 320~s from 10~s before the S waves at NAYO, and their Fourier spectra, smoothed with a Konno-Ohmachi window of bandwidth 40, were compared with those of the 320~s before each event. Above 0.07~Hz the four smaller events exceed three times the noise over nearly the whole band, whereas the $M_w$~6.7 aftershock arrived in the coda of the main shock and stands above it only from 0.4~Hz upwards.

\begin{table}[!tbp]
\centering
\caption{The main shock and the five aftershocks of $M_w \ge 5$ recorded in the basin: origin (UTC), magnitude ($m_b$ for 29 March, $M_w$ otherwise) and epicentre (USGS), epicentral distance to central Bangkok and to NAYO, the vertical peak acceleration of the processed NAYO input (0.05--1.5~Hz), and the vertical peak ground velocity recorded by the Raspberry Shake geophones in the window of the input, with the band, analysed from 0.07~Hz, in which the Fourier spectrum of the record exceeds three times that of the noise before the event (before the main shock for the $M_w$~6.7 aftershock, which arrived in its coda). The main shock is listed by its epicentre, although its rupture came within about 670~km of Bangkok.}
\label{tab:aftershocks}
\footnotesize
\setlength{\tabcolsep}{3pt}
\begin{tabular}{l r c r r r l r c}
\toprule
Origin (UTC) & $M$ & Lat., lon. & Bangkok & NAYO & NAYO $a_z$ & Station & PGV$_z$ & Band \\
 & & ($^\circ$) & (km) & (km) & (mg) & & (cm/s) & (Hz) \\
\midrule
2025-03-28 06:20 & 7.7 & 22.01, 95.92 & 1,036 & 1,025 & 1.92 & S150A & 3.22 & 0.07--1.5 \\
2025-03-28 06:32 & 6.7 & 21.70, 95.97 & 1,003 & 994 & 0.172 & S150A & 0.215 & 0.41--1.5 \\
2025-03-29 09:20 & 5.1 & 19.69, 96.08 & 810 & 815 & 0.0102 & S150A & 0.00622 & 0.08--1.5 \\
2025-04-13 02:24 & 5.3 & 21.23, 96.09 & 952 & 945 & 0.0108 & S150A & 0.00797 & 0.07--1.5 \\
2025-05-17 15:54 & 5.1 & 21.42, 96.06 & 972 & 964 & 0.00743 & R8EF0 & 0.0105 & 0.07--1.3 \\
2025-07-18 09:30 & 5.1 & 22.67, 95.96 & 1,099 & 1,084 & 0.00974 & S150A & 0.00842 & 0.07--1.4 \\
 & & & & & & R8EF0 & 0.0106 & 0.07--1.4 \\
\bottomrule
\end{tabular}
\end{table}

\section{Mesh and boundaries}
\label{sec:s2}

The ground of the model is capped at 25~m and smoothed over one cell because the thin top layers follow the ground, and where it rose by tens of metres between neighbouring columns of the structured mesh at the hill edges the cells distorted and produced spurious velocities of up to 100~m/s in a first run, which disappeared with the smoother ground. The bedrock is tapered to the surface towards the uplands with $\tanh(d/15~\mathrm{km})$, where $d$ is the distance to the nearest upland.

The mesh is structured. The plan is divided into square cells of 2~km, each column follows the layer boundaries interpolated from a grid of boreholes at the cell corners, and each layer is one element thick, so the elements are thin vertically and wide in plan. Each cell between two layer boundaries is a hexahedron split into six 10-node tetrahedra along its main diagonal, the same way in every cell so that neighbouring elements share their faces (Fig.~4c of the main paper), and where a layer pinches out its boundaries meet, the nodes merge and the tetrahedra without volume are dropped. The model of the starting structure has \BkMeshCols\ = \BkMeshCells\ cells in plan and \BkMeshLayers\ layers, the fifteen of the sediments and six of the rock, which would give \BkMeshMaxTets\ tetrahedra if every layer were present everywhere. The pinched layers at the margins remove the rest, so the mesh has \BkThreeElem\ quadratic tetrahedra with \BkThreeNodes\ nodes, about 2.56 million displacement unknowns. The soft clay is resolved with elements of 6~m, about 9 per wavelength of a shear wave of 1.5~Hz, and the thickest elements of the deep sediments and rock still hold \BkPerLambdaCal\ quadratic elements, about 6.6 nodes, per wavelength.

\begin{figure}[!tbp]
\centering
\includegraphics[width=\linewidth]{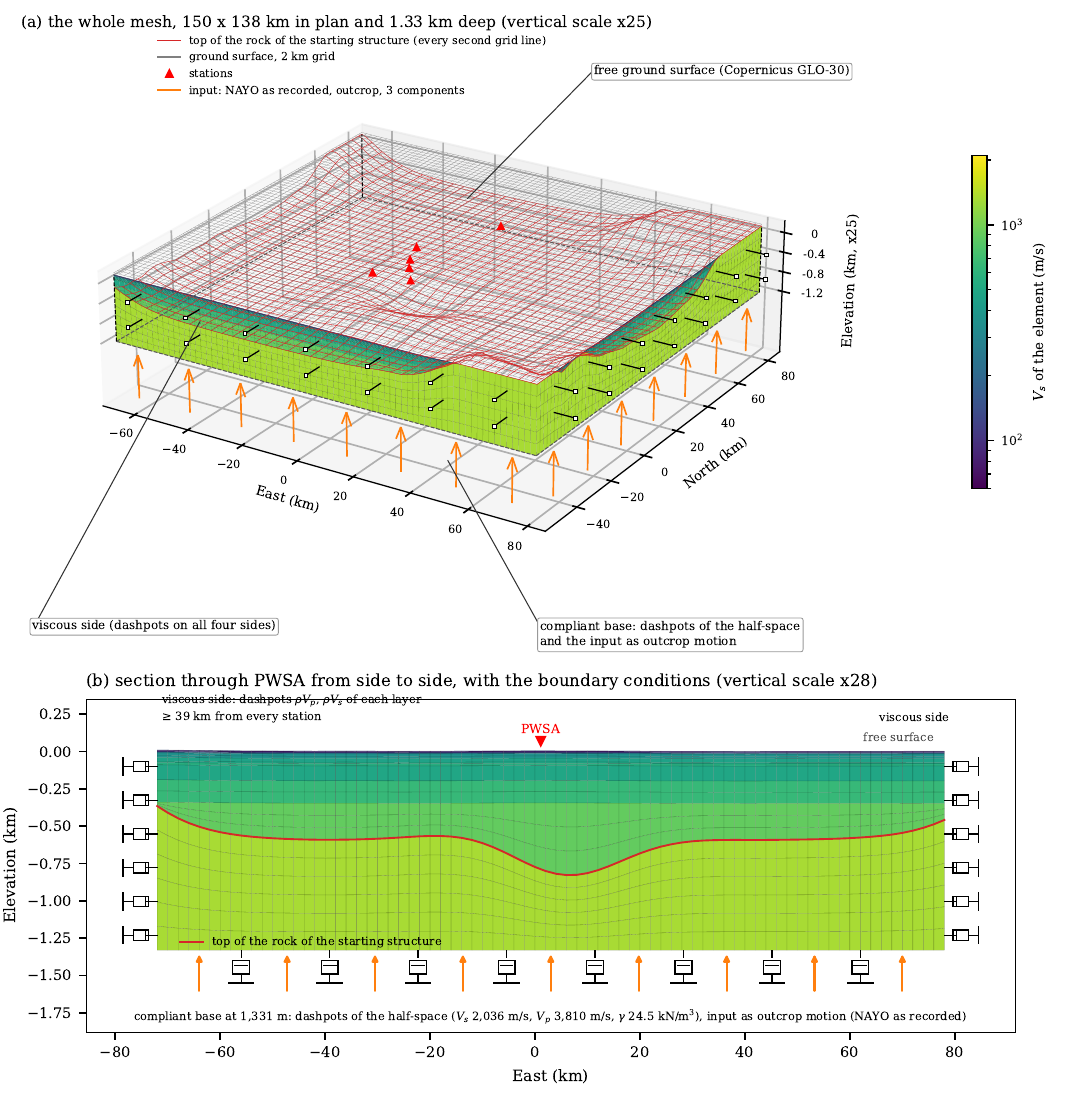}
\caption{The whole model and its boundary conditions: (a) the full mesh, \BkTwoXkm\ by \BkTwoYkm~km in plan and down to the basement of the starting structure, with the elements of the south and east faces coloured by their shear wave velocity, the stations, the viscous dashpots of the four sides and the input arriving through the compliant base; (b) the section through PWSA from side to side, with the dashpots of the sides and of the base and the NAYO record, as recorded, applied as outcrop motion at the base.}
\label{fig:meshbc}
\end{figure}

The base is a compliant boundary \citep{joyner1975} with dashpots that take the velocities of the half-space, and the sides carry viscous dashpots that take the velocities of each layer (Fig.~\ref{fig:meshbc}). The 16,000 steps of the model, with 82,397 boundary supports released to the dashpots and the compliant base, were solved with the effective matrix factorised once on the GPU by cuDSS and ran in \BkThreeHours~h on an NVIDIA RTX~PRO~6000 with 98~GB of memory. The computed motion was low-passed at 1.5~Hz, the band of the input, which removes a small spurious content above 2~Hz that the coarse mesh produces where the sediments thin out at the margins. A three-dimensional model and an unfiltered column compared without this filter differ by up to 25\% near 0.6~s for that reason alone, so both were filtered alike in the comparisons of the main paper.

\section{Comparison with other basins}
\label{sec:s9}

\begin{figure}[!tbp]
\centering
\includegraphics[width=\linewidth]{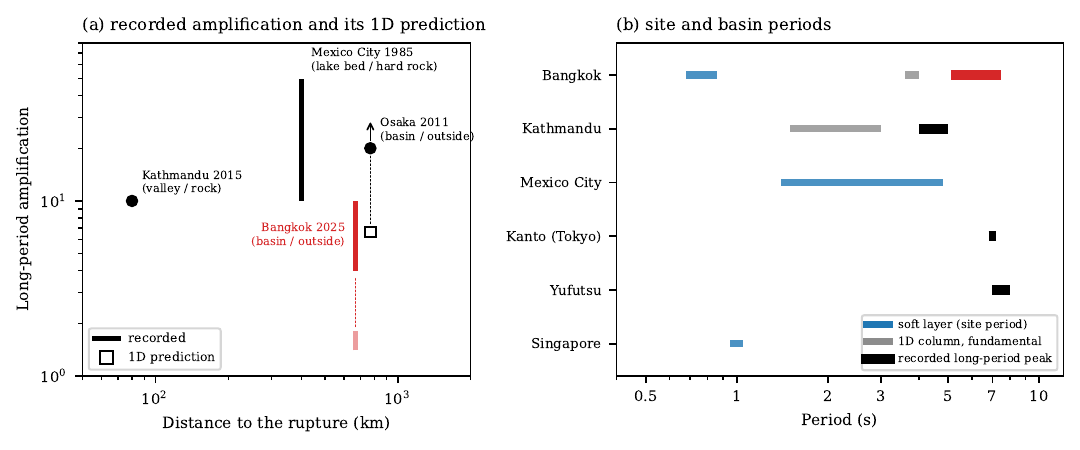}
\caption{Bangkok against other soft-sediment basins: (a) the recorded long-period amplification against the distance to the rupture, with the one-dimensional prediction where it is published (Bangkok: the column of the published profile over rock; Osaka: one third of the recorded value, \citealp{tsai2017}), the reference of each ratio in brackets; (b) the period of the soft layer, the fundamental period of the one-dimensional column and the period of the recorded long-period peak. Sources as in Table~\ref{tab:basins}; Bangkok in red.}
\label{fig:basins}
\end{figure}

Table~\ref{tab:basins} and Fig.~\ref{fig:basins} set Bangkok against the other soft-sediment basins shaken by large earthquakes. In Mexico City a three-dimensional model shows that surface-wave overtones of the deep basin lengthen the shaking by 170--290\% \citep{cruzatienza2016}. In Kathmandu the recorded peak at 4--5~s lay outside the 1.5--3~s band of the one-dimensional columns and came from surface waves generated at the edges of the valley \citep{asimaki2017}, and in the Kanto and Yufutsu basins the motions of about 7~s and 7--8~s were surface waves generated at the basin margins and focused by the three-dimensional structure \citep{furumura2007,hatayama2007,koketsu2008}.

\begin{table}[!tbp]
\centering
\caption{Bangkok against other soft-sediment basins shaken by large earthquakes. Amplifications are those of the records in the basin over the reference named, at long periods; the 1D column is the vertically incident response of the local profile. Values left blank are not given by the sources.}
\label{tab:basins}
\scriptsize\setlength{\tabcolsep}{3pt}
\begin{tabularx}{\linewidth}{@{}>{\raggedright\arraybackslash}p{1.75cm}>{\raggedright\arraybackslash}p{2.1cm}>{\raggedright\arraybackslash}p{1.9cm}>{\raggedright\arraybackslash}p{2.0cm}L@{}}
\toprule
Basin, event & Soft layer and basin & Periods & Recorded amplification & What explains the long-period motion \\
\midrule
Bangkok, 2025 $M_w$~7.7, 670~km & marine clay 15--20~m; bedrock 550--800~m \citep{poovarodom2014} & clay 0.68--0.86~s \citep{subedi2021}; H/V 5.1--7.5~s \citep{ornthammarath2023} & 4--10 over class C sites at 5--7~s \citep{ornthammarath2025}; 1D 1.4--1.8 & not 1D, not basin shape under vertical input (this study); Love waves in the late phase \citep{ornthammarath2025} \\
Mexico City, 1985 $M_s$~8.1, about 400~km \citep{koketsu2008} & lacustrine clay 10--100~m, $V_s$ 30--100~m/s \citep{cruzatienza2016} & lake-bed sites 1.4--4.8~s \citep{singh1988} & 10--50 over hard rock at 0.2--0.7~Hz \citep{cruzatienza2016} & regional Lg incident field \citep{campillo1988}; surface-wave overtones of the deep basin lengthen the shaking by 170--290\% \citep{cruzatienza2016} \\
Osaka, 2011 $M_w$~9.0, 770~km & & & more than 20 over sites just outside the basin \citep{tsai2017} & 1D site response three times too low and at the wrong period; surface-wave amplification of the same profile fits \citep{tsai2017,bowden2017} \\
Kanto (Tokyo), 2004 $M_w$~6.6, about 200~km & sediments 3--4~km \citep{furumura2007} & about 7~s \citep{furumura2007} & & Rayleigh waves from the basin edge, focused by the 3D structure \citep{furumura2007}; basin-induced Love waves \citep{yoshimoto2014} \\
Yufutsu, 2003 $M_w$~8.0, more than 250~km & & 7--8~s \citep{hatayama2007} & & surface waves generated in the basin or at its margins, reproduced in 3D \citep{hatayama2007,koketsu2008} \\
Kathmandu, 2015 $M_w$~7.8, rupture beneath & lacustrine clay; basin about 250~m, up to 500~m \citep{asimaki2017} & 1D 1.5--3~s; recorded 4--5~s \citep{asimaki2017} & about 10 \citep{takai2016} & surface waves from the basin edges, outside the 1D band \citep{asimaki2017} \\
Singapore, Sumatra events, about 400~km & Kallang marine clay about 50~m \citep{panlee2002} & about 1~s \citep{panlee2002} & & 1D vertical SH reproduces the downhole records \citep{panlee2002} \\
\bottomrule
\end{tabularx}
\end{table}

\section{TMD waveforms: records and processing}
\label{L:sec:records}

\begin{figure}[!htb]
\centering
\includegraphics[width=0.6\textwidth]{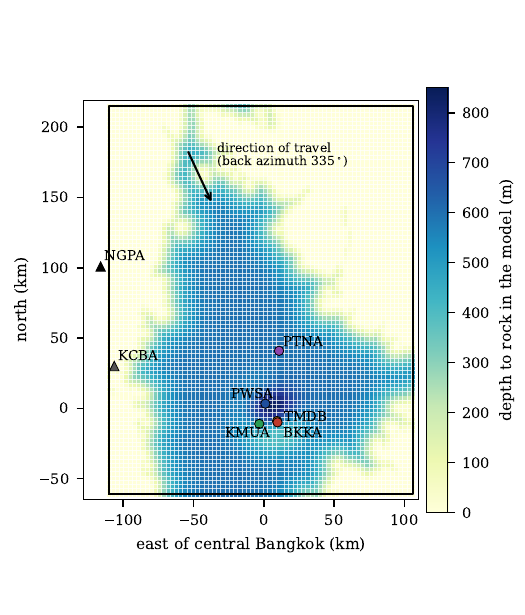}
\caption{The seven stations on the depth to rock of the model (circles: basin stations, triangles: edge stations). The frame is the model in plan and the arrow is the direction in which the incident wave travels. NGPA lies 6~km outside the frame.}
\label{L:fig:map}
\end{figure}

The records are three-component accelerograms of the main shock at seven TMD stations (Fig.~\ref{L:fig:map}, Table~\ref{L:tab:stations}). PWSA, KMUA, BKKA and PTNA are surface accelerographs on the soft clay of the basin, and TMDB is a broadband sensor in a borehole 47~m deep and 1~km from BKKA, whose record falls off above 1~Hz. KCBA and NGPA stand on the western edge of the plain in Kanchanaburi, \LvKcbaEpi\ and \LvNgpaEpi~km from the epicentre, on ground that \citet{ornthammarath2025} place in site class C. They are therefore not rock stations, and their motion at periods shorter than about 2~s carries a site response of its own, which limits the comparison to longer periods.

Two properties of the files set the limits of the analysis. The records of KCBA and NGPA were band-passed at 0.1--50~Hz when they were corrected, so they hold nothing below 0.1~Hz, and every record was therefore high-passed at 0.1~Hz here before any two were compared. The start time is written in the file only for KCBA and NGPA. BKKA, KMUA and PTNA have the length of the same 13-minute file and were given its nominal start at 06:20:00~UTC, with an uncertainty of about 0.5~s. TMDB starts \LvTmdbLag~s later, which follows from its lag to BKKA at a correlation of \LvTmdbCorr, and PWSA starts about 116~s later, which follows from its P onset against those of its neighbours and is uncertain by about 2~s.

Each record was integrated to velocity and rotated into the radial and transverse directions of the back azimuth to the epicentre, which is 331--337$^\circ$ at the seven stations. The peak accelerations agree with those that \citet{ornthammarath2025} list for the same stations, 19--23~mg at PWSA and 5--6~mg at KCBA against 21--24 and 5--6~mg in the files, so the files and the published table describe the same motion. The peak velocity of KCBA is lower in the file, 1.4--1.7~cm/s against 1.8--2.5~cm/s, which is the effect of its 0.1~Hz filter and a first sign of how much of the motion lies at long periods.

\begin{table}[!htb]
\centering
\caption{The records: epicentral distance, peak ground acceleration (PGA) on the radial (R), transverse (T) and vertical (Z) components, peak velocity (PGV) at 0.1--0.2~Hz and the ratio of the transverse to the radial energy in that band and at 0.2--0.5~Hz.}
\label{L:tab:stations}
\footnotesize\setlength{\tabcolsep}{4pt}
\begin{tabular}{@{}lr rrr rrr rr@{}}
\toprule
 & & \multicolumn{3}{c}{PGA (mg)} & \multicolumn{3}{c}{PGV (cm/s)} & \multicolumn{2}{c}{$E_T/E_R$} \\
\cmidrule(lr){3-5}\cmidrule(lr){6-8}\cmidrule(lr){9-10}
Station & km & R & T & Z & R & T & Z & 0.1--0.2 & 0.2--0.5 \\
\midrule
NGPA (edge) & \LvNgpaEpi & \LvNgpaPgaR & \LvNgpaPgaT & \LvNgpaPgaZ & \LvNgpaLoPgvR & \LvNgpaLoPgvT & \LvNgpaLoPgvZ & \LvNgpaLoETR & \LvNgpaMidETR \\
KCBA (edge) & \LvKcbaEpi & \LvKcbaPgaR & \LvKcbaPgaT & \LvKcbaPgaZ & \LvKcbaLoPgvR & \LvKcbaLoPgvT & \LvKcbaLoPgvZ & \LvKcbaLoETR & \LvKcbaMidETR \\
PTNA & \LvPtnaEpi & \LvPtnaPgaR & \LvPtnaPgaT & \LvPtnaPgaZ & \LvPtnaLoPgvR & \LvPtnaLoPgvT & \LvPtnaLoPgvZ & \LvPtnaLoETR & \LvPtnaMidETR \\
PWSA & \LvPwsaEpi & \LvPwsaPgaR & \LvPwsaPgaT & \LvPwsaPgaZ & \LvPwsaLoPgvR & \LvPwsaLoPgvT & \LvPwsaLoPgvZ & \LvPwsaLoETR & \LvPwsaMidETR \\
KMUA & \LvKmuaEpi & \LvKmuaPgaR & \LvKmuaPgaT & \LvKmuaPgaZ & \LvKmuaLoPgvR & \LvKmuaLoPgvT & \LvKmuaLoPgvZ & \LvKmuaLoETR & \LvKmuaMidETR \\
BKKA & \LvBkkaEpi & \LvBkkaPgaR & \LvBkkaPgaT & \LvBkkaPgaZ & \LvBkkaLoPgvR & \LvBkkaLoPgvT & \LvBkkaLoPgvZ & \LvBkkaLoETR & \LvBkkaMidETR \\
TMDB (47 m deep) & \LvTmdbEpi & \LvTmdbPgaR & \LvTmdbPgaT & \LvTmdbPgaZ & \LvTmdbLoPgvR & \LvTmdbLoPgvT & \LvTmdbLoPgvZ & \LvTmdbLoETR & \LvTmdbMidETR \\
\bottomrule
\end{tabular}
\end{table}

\subsection*{The wave that enters the plain}

\begin{figure}[!htb]
\centering
\includegraphics[width=\textwidth]{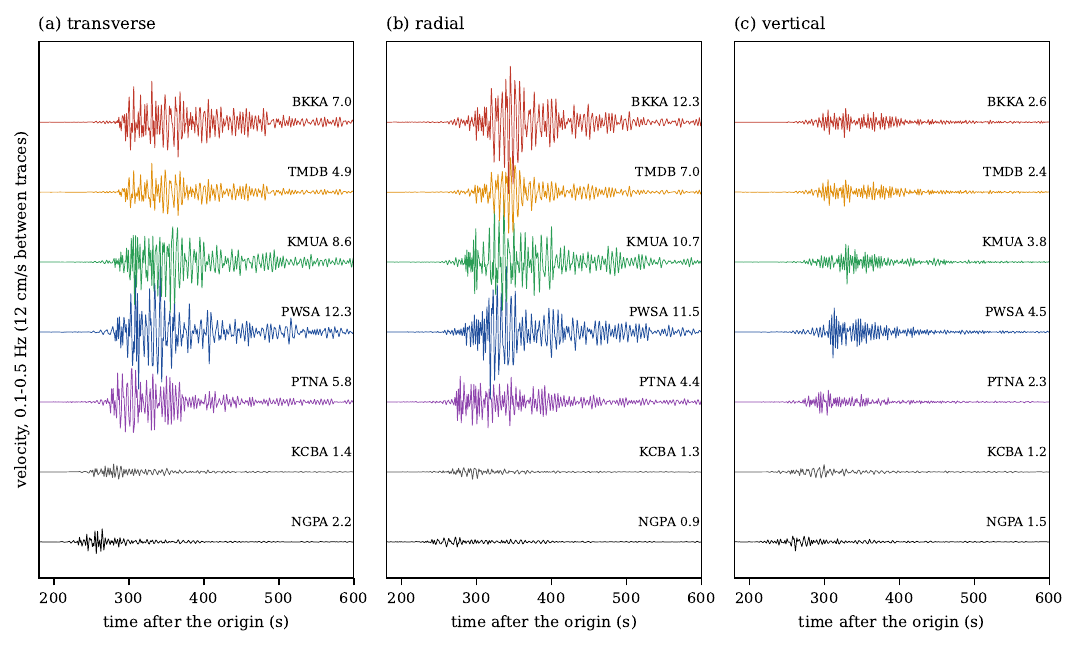}
\caption{Velocity at 0.1--0.5~Hz, ordered by epicentral distance from NGPA (bottom) to BKKA (top), with the peak of each trace in cm/s.}
\label{L:fig:records}
\end{figure}

The edge stations record the incoming Love wave directly at periods of 2--5~s (Fig.~\ref{L:fig:records}). In that band the transverse energy is \LvNgpaMidETR\ times the radial energy at NGPA and \LvKcbaMidETR\ times at KCBA, the horizontal motion of NGPA is almost linear, with a linearity of \LvNgpaMidLin, and its direction is 64$^\circ$ from north, which is within 2$^\circ$ of the transverse direction. The envelope of this arrival peaks at a time that corresponds to \LvNgpaMidU~km/s from the epicentre at NGPA and \LvKcbaMidU~km/s at KCBA, the group velocity of Love waves in the crust. The reading of \citet{ornthammarath2025} is therefore confirmed at the edge, in the band where the records allow it.

At 5--10~s the edge motion is no longer clearly transverse, since the transverse, radial and vertical peaks are all about 0.8~cm/s and the energy ratio is \LvNgpaLoETR\ at both stations (Table~\ref{L:tab:stations}). The band lies next to the 0.1~Hz corner of the filter of these two records, so a part of this may be the filter, but the broadband rock station TM.NAYO, east of the basin and with no such filter, records \LvNayoLoPgvT, \LvNayoLoPgvR\ and \LvNayoLoPgvZ~cm/s on the same three components. Three stations on both sides of the plain, 200~km apart, thus agree that the motion outside the basin at 5--10~s is slightly below 1~cm/s.

\subsection*{The response of the basin}

The basin amplifies the horizontal motion strongly and the vertical motion hardly at all at long periods (Fig.~7 of the main paper). The Fourier amplitude of the horizontal motion of the four surface stations is \LvAmpHLo\ times that of the edge stations at 0.1--0.2~Hz, \LvAmpHMid\ times at 0.2--0.5~Hz and \LvAmpHHi\ times at 0.5--1~Hz, and it peaks at \LvAmpHMax\ times near \LvAmpHMaxF~Hz. The vertical ratio is \LvAmpZLo\ at 0.1--0.2~Hz and rises to \LvAmpZMid\ at 0.2--0.5~Hz, with a peak at 0.3--0.4~Hz. Motion that grows several times on the horizontal components and not on the vertical one is the signature of SH or Love motion in the sediments, and the vertical peak at 0.3--0.4~Hz points to Rayleigh waves in that narrower band, as the earlier study inferred from citizen seismometers.

Inside the basin the motion loses the polarisation that it has at the edge. At 0.1--0.2~Hz the transverse and radial energies are equal at PWSA and KMUA, the radial energy is three times the transverse at BKKA and the transverse is three times the radial at PTNA (Table~\ref{L:tab:stations}). The stations also resemble each other little, because the correlation between any two surface stations at 0.1--0.5~Hz is only \LvBasinCorrMin--\LvBasinCorrMax, whereas TMDB and BKKA, 1~km apart, correlate at \LvTmdbCorr. The wave field in the city is therefore not a single plane wave, and a phase velocity cannot be measured across the stations, since the correlation skips cycles.

\section{Speed of the long-period wave train}
\label{L:sec:speed}

\begin{figure}[!htb]
\centering
\includegraphics[width=\textwidth]{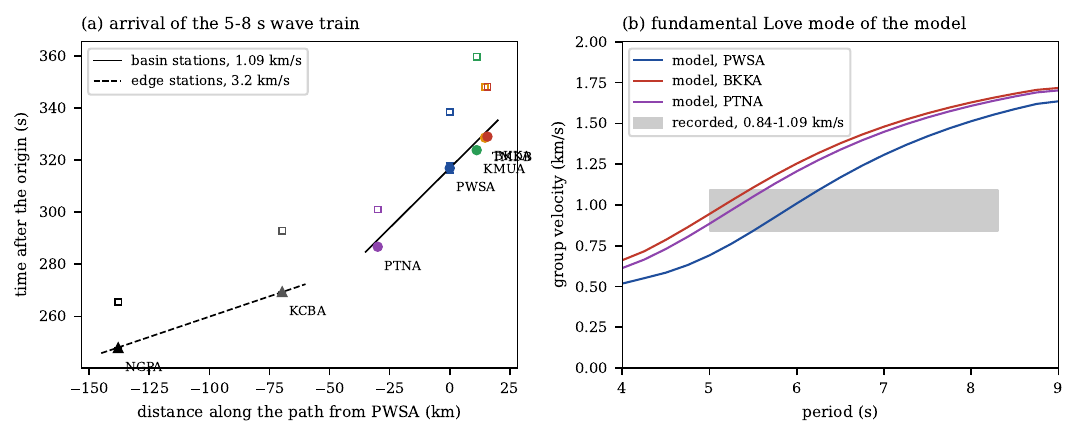}
\caption{(a) Arrival of the horizontal envelope at 0.12--0.2~Hz against the distance along the path: time of the first tenth of the energy (filled symbols, with the uncertainty of the start time) and time of the peak (open squares). (b) Group velocity of the fundamental Love mode of the model columns under three stations and the range recorded across the basin.}
\label{L:fig:group}
\end{figure}

The 5--8~s wave train crosses the city three to four times more slowly than it travels outside the basin (Fig.~\ref{L:fig:group}a). Its horizontal envelope at 0.12--0.2~Hz reaches the first tenth of its energy \LvGrpNgpaOn~s after the origin at NGPA and \LvGrpKcbaOn~s at KCBA, which gives \LvGrpEdgeOn~km/s between the two edge stations. Between PTNA, 30~km upstream of central Bangkok, and the three stations of the city the same measure gives \LvGrpBasinOn~km/s, and the peak and the centroid of the envelope give \LvGrpBasinPeak\ and \LvGrpBasinCen~km/s. The measurement rests on four stations and on the start time of PWSA, which is uncertain by 2~s, so its range of \LvGrpBasinLo--\LvGrpBasinHi~km/s should be read as about 1~km/s and no finer.

A speed of 1~km/s cannot belong to a wave that crosses the basin from below or to the crustal Love wave of the edge, and it identifies the train as a surface wave guided by the sediments. The train is also long and nearly monochromatic, about 150~s at a period of 6--7~s (Fig.~\ref{L:fig:hist}), which is how a dispersed surface wave looks near a minimum of its group velocity. Section~\ref{L:sec:plane} compares this speed with the Love mode of the model.

\section{Columns driven by the edge records}
\label{L:sec:cols}

\begin{figure}[!htb]
\centering
\includegraphics[width=\textwidth]{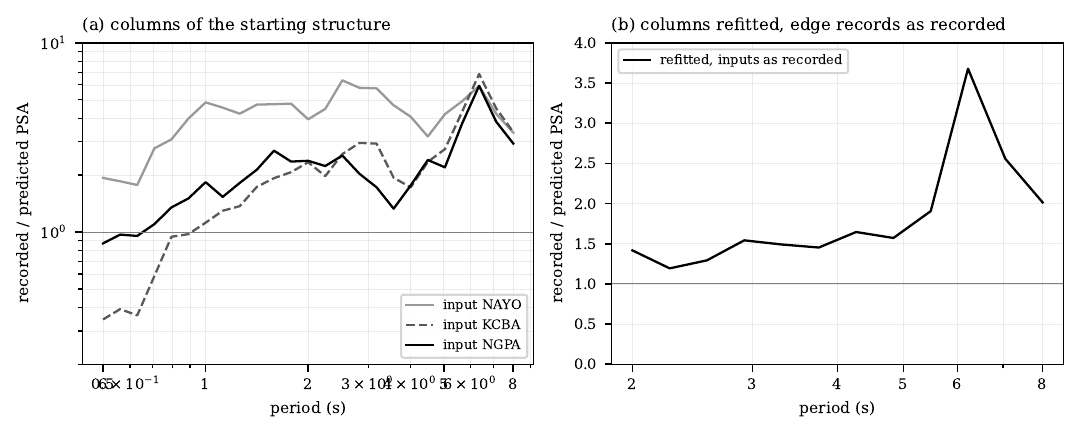}
\caption{Recorded over predicted spectral acceleration of the columns under the four surface stations. (a) Columns of the starting structure with three inputs as recorded. (b) Columns refitted to the new records with the edge records as recorded.}
\label{L:fig:oned}
\end{figure}

The first test keeps the one-dimensional columns of the starting structure and changes only the input. Each column under a surface station was driven by the east and north records of an edge station as outcrop motion, and the recorded 5\,\%-damped spectra were divided by the predicted ones (Fig.~\ref{L:fig:oned}a). With TM.NAYO as recorded the columns fall short of the recorded spectra by \LvOneDNayoScale\ times over 0.5--8~s. With KCBA and NGPA as the input the shortfall falls to \LvOneDKcbaScale\ and \LvOneDNgpaScale, because the edge motion is already 1.5--4.1 times that of NAYO at 1--5~s. About half of the shortfall was thus the choice of a reference station east of the basin, and not a property of the basin.

The other half remains and it sits at long periods. Over 2--8~s the columns of the starting structure fall short by \LvCalMainScale\ times, and refitted to the new records with the inputs as recorded the columns leave a misfit of \LvCalOneRms\ and a ratio of 3.7 at 6~s (Fig.~\ref{L:fig:oned}b), and it does not fall when the basement is allowed to lie as deep as 8~km, since the best depth stays at \LvCalDeepZb~m with a misfit of \LvCalDeepRms. No column of this family reproduces the 6~s motion from the edge motion, whatever its depth.

\section{The model of the whole plain with a plane SH wave}
\label{L:sec:plane}

\subsection*{Model, incident wave and resolved band}

The model is the basin of the starting structure over the whole Lower Central Plain, 216~km by 276~km in plan, with 681,886 ten-node tetrahedra of 3~km in plan and 944,362 nodes \citep{youwai2026}. Its direct factorisation takes 78~GB of the 80~GB of an A100 graphics card, so this mesh is the finest that one such card holds for this extent, and a mesh widened by 14~km to take in NGPA did not fit. The incident wave is a plane SH wave entered by the domain reduction method on a box two elements inside the sides and 400~m into the basement. It travels away from a back azimuth of 335$^\circ$, the direction that the polarisation of the edge records gives, and its free field in each column is the exact response of the layers of that column.

Two runs were made, one with an apparent velocity of 3,500~m/s, which is the speed of the crustal wave measured at the edge, and one with the same wave arriving vertically. The model is linear, so each run was made once with a band-limited impulse of 0.05--1~Hz as the outcrop motion, at a time step of 0.1~s, and took 72 and 56 minutes. The response to the earthquake is the impulse response convolved with the outcrop motion of the wave, and that motion is the transverse record of KCBA or NGPA divided by the response of the model column under that station, so the model returns the edge record at the edge by construction.

The mesh sets the band of the test. The fundamental Love mode of the column under PWSA has a phase velocity of \LvDispPwsaCE~m/s at 5~s, so its wavelength spans \LvDispPwsaNE\ nodes of the quadratic elements at 5~s and only \LvDispPwsaND\ at 4~s. The comparison is therefore made at 0.1--0.2~Hz, which the mesh resolves and the edge records hold. This is the band of the largest amplification, but it is not the band in which the edge records show the Love wave most clearly.

\subsection*{Recorded and predicted motion}

\begin{figure}[!htb]
\centering
\includegraphics[width=\textwidth]{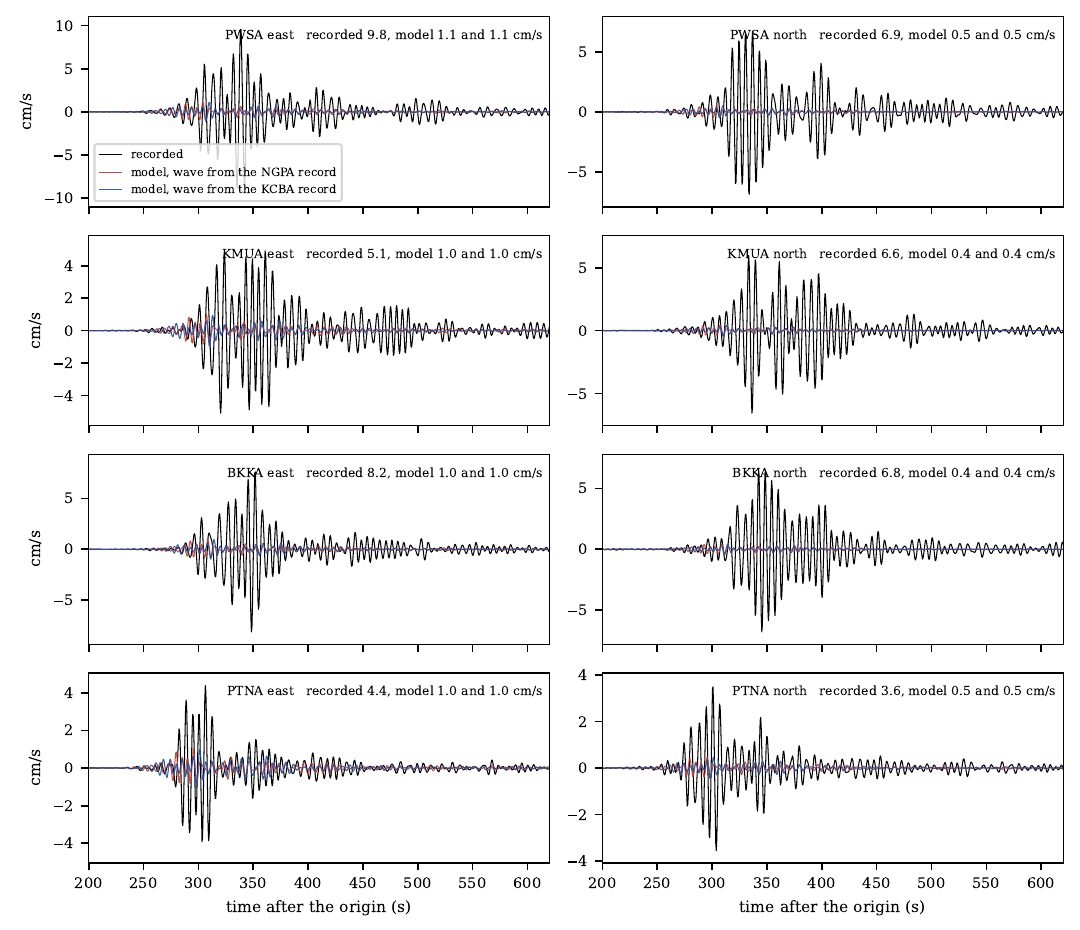}
\caption{Recorded velocity at 0.1--0.2~Hz (black) and the velocity of the three-dimensional model for the horizontally travelling wave whose outcrop motion is taken from the record of NGPA (red) or KCBA (blue).}
\label{L:fig:hist}
\end{figure}

\begin{figure}[!htb]
\centering
\includegraphics[width=\textwidth]{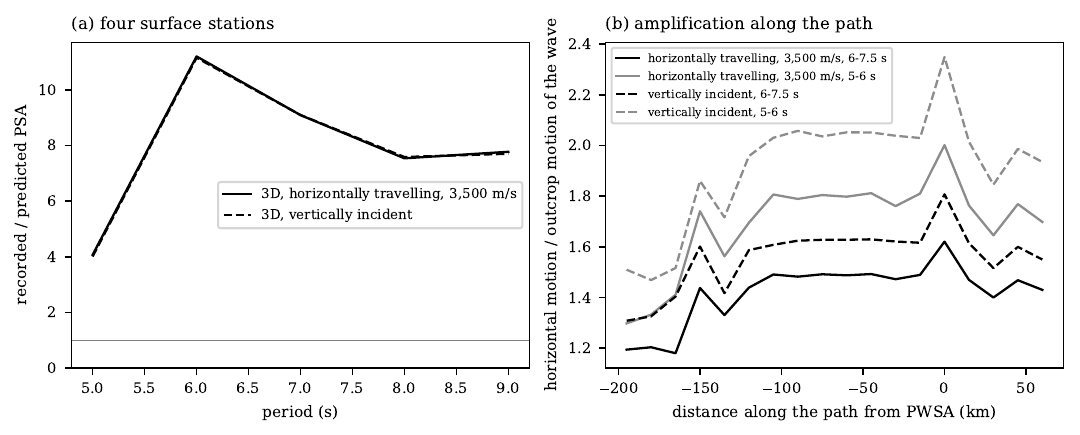}
\caption{(a) Recorded over predicted spectral acceleration of the three-dimensional model at the four surface stations, mean of the two sources of the wave. (b) Horizontal motion of the model over the outcrop motion of the wave along the path through PWSA.}
\label{L:fig:amp}
\end{figure}

Neither run reproduces the motion of the city (Fig.~\ref{L:fig:hist}). The horizontally travelling wave gives a peak transverse velocity of \LvThreeHorPgvTMin--\LvThreeHorPgvTMax~cm/s at the four surface stations at 0.1--0.2~Hz, against recorded east and north peaks of \LvRecPgvMin--\LvRecPgvMax~cm/s. The recorded spectra at 5--9~s are \LvThreeHorMeanScale\ times the predicted ones on average, \LvThreeHorKcbaScale\ with KCBA as the source of the wave and \LvThreeHorNgpaScale\ with NGPA, and the ratio varies between \LvThreeHorMeanPerMin\ and \LvThreeHorMeanPerMax\ with period (Fig.~\ref{L:fig:amp}a). The vertically incident wave gives \LvThreeVerMeanScale. The direction of arrival therefore makes no difference in this model at these periods.

The model treats the wave as a column would. Its horizontal motion over the outcrop motion of the wave is \LvThreeHorAmpMin--\LvThreeHorAmpMax\ at the four stations for the horizontally travelling wave and \LvThreeVerAmpMin--\LvThreeVerAmpMax\ for the vertical one, and it is nearly uniform along 250~km of the path (Fig.~\ref{L:fig:amp}b). The radial motion that the model produces from the transverse wave is at most \LvThreeHorPgvRMax~cm/s, whereas the recorded radial motion is as large as the transverse. A plane wave that crosses the smooth basin of the model at 3,500~m/s converts almost nothing into guided waves, so the model contains no mechanism that could build the recorded amplitude.

The timing shows the same defect from another side. The recorded envelope lags the predicted one by \LvThreeHorLagMin--\LvThreeHorLagMax~s at the four stations, least at PTNA and most at BKKA, which is the delay of a wave that has travelled part of its way at the speed of the sediments and not at that of the crust.

\subsection*{The same test with the fitted deep basement}

The test was repeated with the ground of case~2 fitted with three waves (main paper, Table~3): the sediments with the fitted multipliers, a rock of 1,290~m/s and a flat basement of 3,332~m/s at 2,389~m, the box of the incident wave 400~m into the basement, and the same mesh. The edge records are taken down through the column of the model under each edge station. With the wave travelling at 3,500~m/s the recorded spectra of the four surface stations at 5--9~s are 7.6 times the predicted ones with KCBA as the input and 5.6 times with NGPA, and with the wave arriving vertically 7.9 and 4.7 times, against 7.5 with the starting structure. By period the shortfall for the travelling wave is 3.4, 9.2, 8.2, 6.8 and 6.9 at 5, 6, 7, 8 and 9~s, the largest at the period of the recorded peak. The horizontal motion over the incident wave is 1.1--1.2 at 0.10--0.13~Hz, 1.2--1.4 at 0.13--0.17~Hz and 1.3--1.7 at 0.17--0.20~Hz at the monitors in the basin from PTNA to the coast, and 1.5--2.1 only near the western margin, so the deep basement does not create a resonance of the plain near 6~s, and the radial motion of the city stays at 0.1--0.2~cm/s against 2--9~cm/s recorded. An inclined plane SV wave was then added to the solver to test whether in-plane waves entering at the edge generate the radial motion. The free field of each boundary column is the exact P-SV transfer of its layers for the horizontal slowness of the wave, with the state vector of the two displacements and the two tractions carried through the layers by the matrix exponential of the system matrix and an incident SV wave, a reflected P and a reflected SV wave in the half-space; its signal is the horizontal outcrop motion, that of the bare half-space for the same wave, and its static term is the field of the bare half-space. A Python twin of the transfer reproduces the vertical incidence of the SH column exactly, the ratio of the vertical to the horizontal motion at a free surface hit by SV before and after the critical angle (0.37793 and 4.78101, against the exact values), and a surface motion unchanged by a dummy layer, and the transfer in Tellus3D agrees with it to six digits. In the two-layer ground of the Love-mode check, with the wave arriving vertically and at a horizontal slowness of 1/400~s/m, the surface and buried motion inside the box match the exact field within 0.1--0.2\,\% of the peak for both components, after a common shift of 0.13~s of the input pulse of the check, and the motion outside the box is at most 0.1\,\%. A first version that set the static term of the vertical motion to zero left 30--125\,\% outside the box, because a pulse whose displacement has a mean then starts the vertical free field with an offset, a load the model feels at once.

The SV runs use the impulse of the SH runs as the horizontal outcrop motion along the path, from the same back azimuth, at 3,500~m/s and at 7,000~m/s. Each is driven by the radial record of an edge station taken down through the P-SV transfer of the model column under it, and added to the SH run driven by the transverse record. With the SV wave at 3,500~m/s the city is under-predicted \AbWCCR\ times in the horizontal motion at 5--9~s, \AbWCCT\ times in the transverse, \AbWCCRad\ times in the radial and \AbWCCZ\ times in the vertical motion, and with the SV wave at 7,000~m/s \AbWCDR, \AbWCDT, \AbWCDRad\ and \AbWCDZ\ times.

\subsection*{Direction of arrival}

A different direction of arrival does not change the choice either. With the guided waves arriving from back azimuths of 250--370$^\circ$ instead of 330$^\circ$, the ratio of the city at 5--7.5~s varies between 1.18 and 1.65, lowest near 290$^\circ$, but only 330--340$^\circ$ match the arrival of the transverse train, within 0--9~s, whereas from 290$^\circ$ the predicted train arrives 17--45~s early and from 250--280$^\circ$ 30--74~s early, and the lower ratio there comes from a shorter, less damped path from PTNA to the city. The proposed model therefore keeps the back azimuth of 330$^\circ$, which the polarisation of the edge records and the arrival times both support.

\subsection*{The Love mode of the model against the recorded speed}

The model does carry a wave of the recorded speed, although the plane wave does not excite it. The group velocity of the fundamental Love mode of the model columns is \LvGrpModelLoE--\LvGrpModelHiE~km/s at 5~s, \LvGrpModelLoF--\LvGrpModelHiF~km/s at 6~s and \LvGrpModelLoG--\LvGrpModelHiG~km/s at 7~s under PWSA, BKKA and PTNA (Fig.~\ref{L:fig:group}b). The recorded \LvGrpBasinLo--\LvGrpBasinHi~km/s falls inside this range at 5--6~s and about a quarter below it at 7~s, so the model carries a wave of the right kind, and its speed is right at 5--6~s and too high at the longest periods, as far as a four-station measurement can tell. Section~\ref{L:sec:mode} repeats the comparison with the waveforms, which is the sharper test. The train that shakes Bangkok at 5--8~s is thus the fundamental Love mode of the basin sediments, which also explains its length, since the group velocity of the mode changes from 0.7 to 1.5~km/s across the band and spreads the train over 30~km of path by tens of seconds.

\section{The guided Love mode: verification and model}
\label{L:sec:mode}

\subsection*{The incident mode and its verification}

The plane wave fails because it is the wrong wave, so the solver was given the right one. A new type of incident wave prescribes, on the box of the domain reduction, the fundamental Love mode of a layered column: at each frequency the motion is transverse, it has the shape of the mode with depth, and it travels along the surface with the wavenumber of the mode, so that each frequency moves at its own speed. The shape and the wavenumber come from a finite-element solution of the column in depth, and the Rayleigh damping of the layers enters as the imaginary part of the wavenumber, which makes the wave decay along its path as it does in the model. The signal must hold no static displacement, because a guided mode cannot carry one, and a first trial with a signal that did gave a false start of the whole field.

The implementation was checked on a case with an exact answer, 10~m of 100~m/s over a half-space of 200~m/s, with a pulse of 2.5~Hz. The phase velocity of the computed mode satisfies the dispersion equation of a layer over a half-space to four figures. Inside the box the surface motion of the three-dimensional model follows the exact mode with a root-mean-square error of 0.4--1.1\,\% of its peak on a 5~m mesh and 0.1\,\% on a 2.5~m mesh, and outside the box, where only scattered waves may exist, the motion is 0.1--0.7\,\% of the peak inside on the finer mesh.

\subsection*{The model between PTNA and the coast}

The guided mode cannot be entered on the full model, because its sides stand on the uplands, where no sediment carries the mode, and because its 3~km mesh resolves the mode only above 5~s. A smaller model was therefore built from 19~km north of PTNA to the coast, 70~km by 96~km in plan at 1~km, with 362,881 elements, which takes 26~GB of the card and 27--31 minutes for 300~s of motion. Its 24 layers were merged to nine, which changes the Love phase velocity of the column by 0.1\,\% at 3--8~s. The structure is one reference column within 3~km of the sides and passes into the basin itself over the next 8~km, so that the incident mode, which is that of the reference column, is exact on the box. The mesh carries the mode down to a period of about 3.3~s, where its wavelength still spans six nodes, and the comparison is made at 0.1--0.3~Hz.

The wave travels away from a back azimuth of 330$^\circ$, the direction that the polarisation of PTNA gives. Its amplitude is not taken from the edge stations. The model is linear, so the run was made with an impulse, and the spectrum of the mode was then fixed so that the model returns the transverse record of PTNA at PTNA. PWSA, KMUA and BKKA, 28--44~km downstream, play no part in this and are predictions.

\section{Tests of the radial motion and the deep basement}
\label{L:sec:second}

\subsection*{A second Love mode from another direction}

The first candidate for the radial motion is a second Love mode that crosses the city in another direction, and it was tested with the mode theory of the column of the intermediate Love-mode model (Section~S11), which follows the three-dimensional model there. Two plane Love modes cross the basin, the first away from a back azimuth of 330$^\circ$ and the second away from a back azimuth that is scanned in steps of 5$^\circ$. Their two amplitude spectra are solved at each frequency from the east and north records of the reference stations, and the other stations are predictions on both components.

A second mode adds the missing energy but is not identified by the records. With the one mode of that column the recorded east and north spectra of the city are \LvTwoOneScale\ times the predicted ones. With a second mode whose amplitude is solved from PTNA alone the best back azimuth is \LvTwoPtnaBaz$^\circ$ and the ratio falls to \LvTwoPtnaScale, and when one station of the city joins PTNA as a reference the ratio at the two remaining stations is 1.20--1.45. Three of the four choices of reference put the second wave on the same axis, 95--125$^\circ$ or 280--305$^\circ$, which cannot be told apart with so few stations. The predicted and the recorded waveforms do not agree for any direction, however, since their correlation never exceeds \LvTwoCcMax. Any wave with a polarisation across the first one would raise the level in the same way, so the test shows that the energy is there to be explained and does not show where it comes from.

\subsection*{The Rayleigh mode and the ratio of the radial to the vertical motion}

The second candidate is the Rayleigh mode, and the records speak about it directly. At the edge stations the radial motion at 0.1--0.2~Hz is a Rayleigh wave: its correlation with the vertical motion shifted by a quarter period is \LvRayKcbaCc\ at KCBA and \LvRayNgpaCc\ at NGPA, and the radial amplitude is \LvRayKcbaHV\ and \LvRayNgpaHV\ times the vertical. In the city the radial amplitude is \LvRayPwsaHV, \LvRayKmuaHV\ and \LvRayBkkaHV\ times the vertical in the same band, and the correlation with the shifted vertical is weak. The fundamental Rayleigh mode of the column of the intermediate Love-mode model (Section~S11) cannot produce such a ratio, because its ellipticity at the surface reaches only \LvEllModelMax\ in 0.1--0.3~Hz.

The ratio has a clear shape against frequency, however, and that shape constrains the deep structure (Fig.~8 of the main paper). It peaks at \LvEllPwsaPeak, \LvEllKmuaPeak\ and \LvEllBkkaPeak\ at \LvEllPwsaFp, \LvEllKmuaFp\ and \LvEllBkkaFp~Hz at the three stations of the city and at \LvEllPtnaPeak\ at \LvEllPtnaFp~Hz at PTNA, falls to between 1 and 2 near 0.3~Hz, and stays near 1 at the edge stations. A peak of the horizontal over the vertical motion followed by a trough near twice its frequency is what a Rayleigh mode shows over a strong contrast at depth, and the vertical peak of the basin at 0.3--0.4~Hz (Fig.~7c of the main paper) is the trough seen from the other component. In the column, a basement of 2,800~m/s or more in place of 2,036~m/s makes the mode almost purely horizontal at one frequency of the band, and a joint fit to the arrival of the Love wave and to the frequencies of the peak and the trough prefers a basement of 3,200~m/s at 2,100~m under a rock of 1,316~m/s. This column keeps the fit of the Love wave, with a spectral ratio of \LvJointLoveScale\ and a lag of \LvJointLoveLag~s, and brings the peak of the ellipticity to \LvEllJointMax\ at \LvEllJointFp~Hz. That is the frequency recorded at PTNA and not that of the city, and with the basement velocity and the rock velocity of this fit the recorded peaks correspond to a basement at \LvEllPtnaZb~m under PTNA and at \LvEllBkkaZb--\LvEllKmuaZb~m under the city.

A plane Rayleigh mode from the direction of PTNA still does not carry the radial motion. When the radial record of PTNA is carried downstream by the wavenumber of the mode, the recorded radial spectra of the city are \LvRayLoveScale\ times the predicted ones in that column and \LvRayJointScale\ in a column with a basement of 3,200~m/s at 2,100~m, and the envelope misses the recorded arrival by \LvRayJointLag~s in the root mean square, early at some stations and late at others. The radial train of the city does not arrive after that of PTNA as a wave from the north-north-west would, so it is not a plane wave from that direction, whatever its type.

\subsection*{The guided Rayleigh mode as an incident wave}

The tests above used the starting structure, over which the Rayleigh mode is too weak in its horizontal motion. Over the deep contrast that the ratio of the radial to the vertical motion requires it carries the radial motion, so it was entered into the model as a third incident wave (main paper, Section~5.4). The table of the mode gives, at each frequency, the real and imaginary parts of the wavenumber and the shapes with depth of the horizontal motion along the direction of travel and of the vertical motion, both over the vertical motion at the surface, from quadratic finite elements in depth with $u_x = U(z)\cos kx$ and $u_z = W(z)\sin kx$. The wavenumber is found by Newton steps on $\omega(k)$, the damping enters as the first-order change of $\omega^2$ from the imaginary parts of the moduli, and the decay along the path is $\omega\xi_\mathrm{mode}/U$, with $U$ the group velocity. For a homogeneous half-space with a Poisson's ratio of 0.25 the generator gives a phase velocity of 0.9194 times the shear wave velocity and a ratio of the horizontal to the vertical surface motion of 0.6812, against the exact 0.9194 and 0.681.

The check of the incident mode in Tellus3D uses the ground of the Love-mode check, 10~m of 100~m/s over 200~m/s with a Poisson's ratio of 0.3, a box of 80 by 40 by 30~m inside a model of 120 by 80 by 40~m and elements of 2.5~m. With a Ricker pulse of 2.5~Hz, the vertical and the horizontal surface motion inside the box match the exact mode within 0.7--1.1\,\% and 1.4--1.5\,\% of the peak, and with a pulse of 1.5~Hz within 1.8--1.9\,\% and 2.4--3.4\,\%. Outside the box the motion is 3--12\,\% of the peak at 2.5~Hz and 11--35\,\% at 1.5~Hz, almost all of it in the first 0.5~s, before the pulse arrives. It is the tail of the horizontal motion, which lags the vertical by a quarter period and is therefore the Hilbert transform of a pulse that starts at rest, and it grows with the ratio of the width of the pulse to its delay. A first table that started at 0.3~Hz cut the low frequencies of the pulse and gave 10--26\,\% outside the box at 2.5~Hz and 42--137\,\% at 1.5~Hz, so the tables start at 0.05~Hz in the check and at 0.06~Hz in the Bangkok runs, where the tail of the input pulse, centred at 25~s, is 0.8\,\% of its peak.

\section{One run with the base-rock wave and the Love mode together}
\label{L:sec:onerun}

The sum of separate runs rests on the linearity of the model, so it was checked with one run that carries both waves at once. The solver was extended so that several incident waves enter on the same box and their free fields add. On the verification case of Section~\ref{L:sec:mode}, with the Love mode travelling along one axis and a vertically incident SH wave polarised along the other entered together, the surface motion follows the exact mode within 0.4--1.1\,\% of its peak and the exact layered column within 0.1--0.2\,\%. Outside the box the motion is below 0.4\,\% of the peak inside at all monitors but one, which reaches 4.3\,\% on the 5~m mesh, as it did for the Love mode alone.

The combined run uses the reconciled model of Section~S11 on the 1~km mesh, with twice the published damping in the two merged layers of the top 100~m and a quarter of the published damping below, and a mode table recomputed for that damping. Three waves enter on the box. Two are vertically incident SH waves polarised east and north, whose outcrop motion is the record of NGPA as recorded, low-passed at 1.5~Hz and delayed by \LvOneRunDelay~s for the travel at 3,500~m/s to the mean distance of the city. The third is the Love mode, whose surface motion at the upstream corner was fixed before the run so that it supplies what the base-rock wave of the reconciled column leaves of the transverse record of PTNA. The run covers 620~s at a step of 0.1~s and took 75 minutes on an A100 card. Its motion is the prediction itself, with no scaling afterwards, and it is compared with the records at 1.5--10~s, because the inputs are low-passed at 1.5~Hz and the merged top layers do not represent the soft clay at shorter periods.

\begin{figure}[!htb]
\centering
\includegraphics[width=\textwidth]{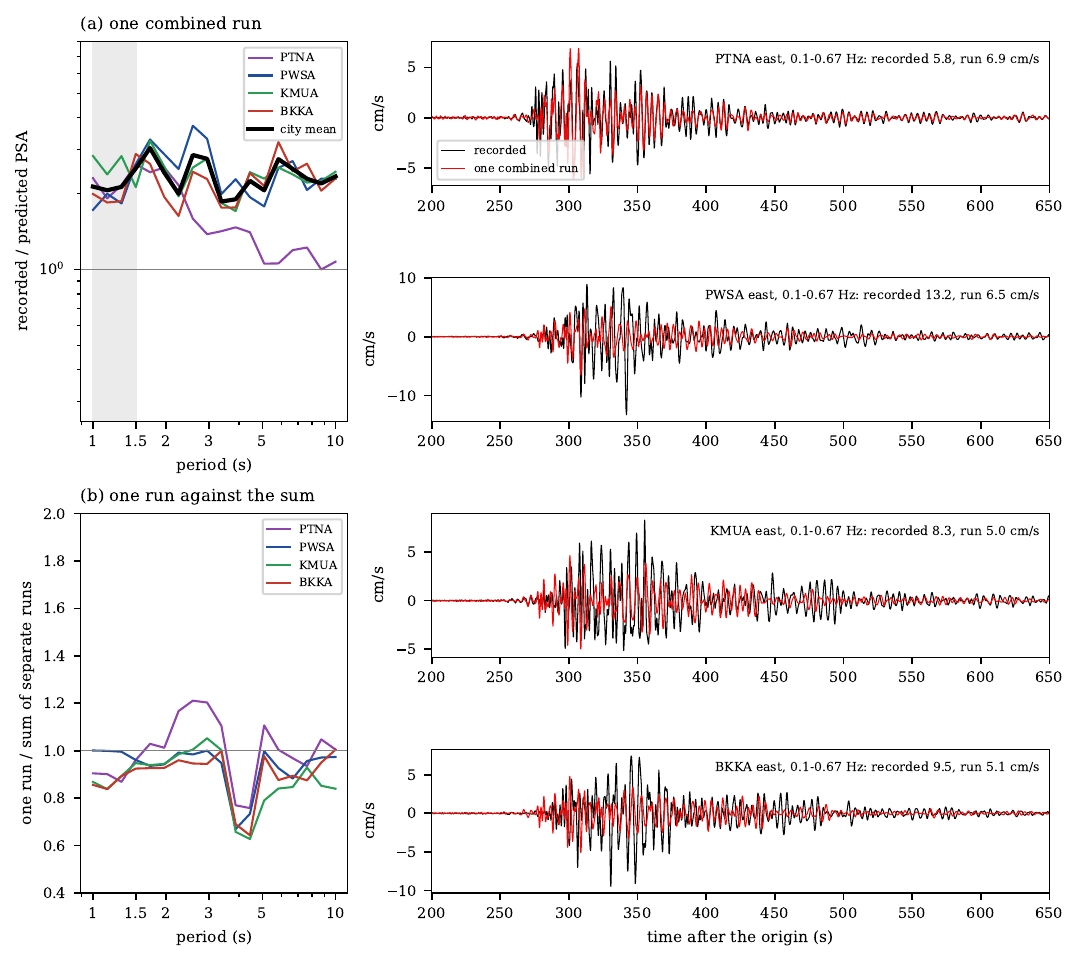}
\caption{The single run with the base-rock wave (record of NGPA, vertically incident, east and north) and the guided Love mode together, in the reconciled model. (a) Recorded over predicted spectral acceleration (geometric mean of the east and north components); the shaded band, below 1.5~s, is outside the band of the run. (b) Spectra of the single run over those of the sum of the separate runs for the same input. Right: recorded and predicted east velocity at 0.1--0.67~Hz.}
\label{L:fig:onerun}
\end{figure}

The single run confirms the superposition on which the proposed model rests (main paper, Section~5.3). Its spectra are on average \LvOneRunSepMin--\LvOneRunSepMax\ times those of the sum of the separate runs for the same input at the four stations over 1.5--10~s (Fig.~\ref{L:fig:onerun}b). The largest departure, a ratio near 0.65 at 3.5--4~s in the city, lies in the band where the Love mode and the base-rock wave overlap. A linear model has no coupling between the waves, so the departure must come from the two differences between the calculations, the three-dimensional base-rock wave against the column and the damping of the top 100~m in the Love mode, although the run does not separate the two.

Against the records the single run gives the result of the sum, with one input station in place of two. The recorded spectra of the city are \LvOneRunCity\ times the predicted ones at 1.5--10~s, with a scatter of \LvOneRunRms\ in the natural logarithm (Fig.~\ref{L:fig:onerun}a). On the transverse component the ratio is \LvOneRunPwsaT, \LvOneRunKmuaT\ and \LvOneRunBkkaT\ at PWSA, KMUA and BKKA, and on the radial component it is \LvOneRunPwsaR, \LvOneRunKmuaR\ and \LvOneRunBkkaR. The peak velocities at 0.1--0.67~Hz are \LvOneRunPwsaPgv, \LvOneRunKmuaPgv\ and \LvOneRunBkkaPgv~cm/s against recorded \LvOneRunPwsaPgvRec, \LvOneRunKmuaPgvRec\ and \LvOneRunBkkaPgvRec~cm/s. At PTNA, where the Love mode was fixed, the transverse ratio is \LvOneRunPtnaT, which measures the error of fixing the mode beforehand with the column and the impulse response of the low-damping run. The single run thus shows in one calculation what the separate runs showed: the transverse motion of the city is reproduced with ratios of about 1.2--1.8, and the radial motion is 4--5 times too low.

\section{Intermediate models of the guided Love wave}
\label{sec:s11}

These are the steps between the Love mode over the starting structure and the proposed model of the main paper, kept here for completeness; the main paper compares them in its ablation (Section~6).

\begin{figure}[!tbp]
\centering
\includegraphics[width=\linewidth]{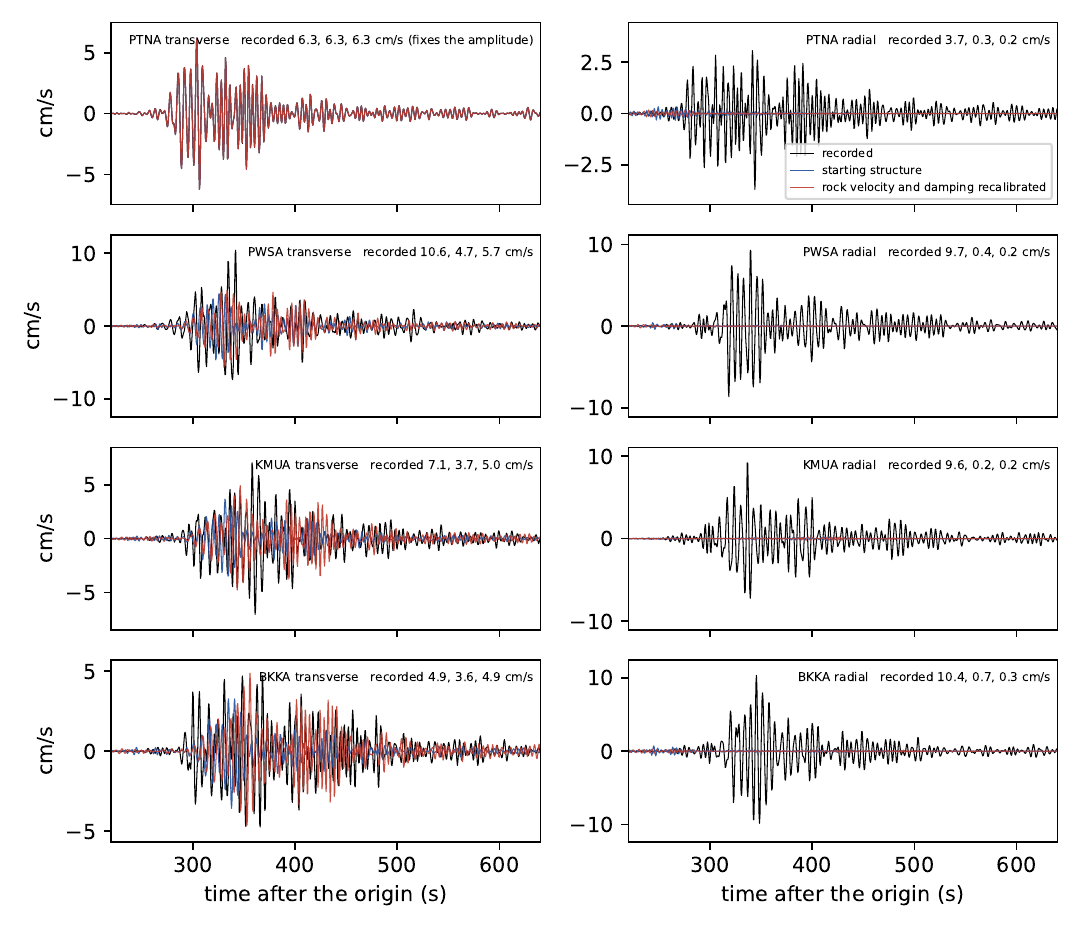}
\caption{Recorded velocity at 0.1--0.3~Hz (black) and the velocity of the 1~km model driven by the guided Love mode, with the starting structure (blue) and with the rock velocity and the damping recalibrated (red). The transverse record of PTNA fixes the amplitude of the mode, and the other panels are predictions.}
\label{fig:lovemode}
\end{figure}

The mode was entered on a model from 19~km north of PTNA to the coast, 70 by 96~km on a 1~km mesh with 362,881 elements, whose 24 layers were merged to nine with a change of 0.1\,\% in the Love phase velocity at 3--8~s and which carries the mode down to a period of about 3.3~s. Its amplitude was fixed so that the model returns the transverse record of PTNA at PTNA, and PWSA, KMUA and BKKA, 28--44~km downstream, are predictions. With the starting structure, the recorded transverse spectra of the city at 3.5--9~s are \LvModeScale\ times the predicted ones, against \LvThreeHorMeanScale\ for the plane wave, but the envelope arrives \LvModeLagMin--\LvModeLagMax~s early (Fig.~\ref{fig:lovemode}). Lowering the velocity of the rock under the sediments from 1,316 to 1,053~m/s, within the range of \citet{pananont2025}, with the damping at a quarter of the published values, brings the ratio to \LvModeCalScale\ and the arrival to within 5~s, with peak transverse velocities of \LvModeCalPwsaPgvT, \LvModeCalKmuaPgvT\ and \LvModeCalBkkaPgvT~cm/s against recorded \LvModeRecPwsaPgvT, \LvModeRecKmuaPgvT\ and \LvModeRecBkkaPgvT~cm/s. The arrival fixes the group velocity of the mode near 6~s, whereas the damping stops at its bound. The model has no radial motion, at most \LvModeCalBkkaPgvR~cm/s against recorded radial peaks of \LvModeRecPwsaPgvR--\LvModeRecBkkaPgvR~cm/s.

\begin{figure}[!tbp]
\centering
\includegraphics[width=\linewidth]{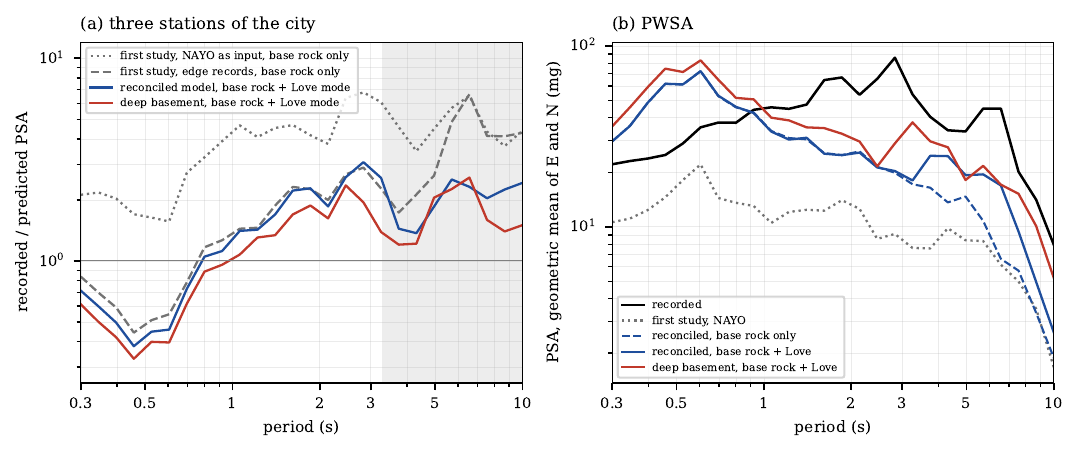}
\caption{(a) Recorded over predicted spectral acceleration (geometric mean of the horizontal components) at PWSA, KMUA and BKKA for the base-rock wave of the starting structure with NAYO and with the edge records as input, and for the base-rock wave plus the guided Love mode in the reconciled model and in the model with the deep basement of main paper, Section~5.4. The shaded band is that of the Love mode. (b) Recorded and predicted spectra at PWSA.}
\label{fig:lovecombined}
\end{figure}

The model is linear, so the base-rock wave and the Love mode add into one prediction from 0.3 to 10~s, with both inputs as recorded (Fig.~\ref{fig:lovecombined}). The base-rock wave is that of main paper, Section~3, driven by the edge records, and the Love mode is fixed on what it leaves of the transverse record of PTNA. The two dampings are reconciled by depth, twice the published values in the top 100~m, where the columns need it below 1~s, and a quarter of the published values below, where the Love mode needs it, a choice that changes the Love prediction by about a tenth. With NAYO as the input the columns of the starting structure leave the recorded spectra of the city \LvCmbFirstNayoBaseAll\ times the predicted ones, with the edge records \LvCmbFirstEdgeBaseAll, and with the reconciled model and the Love mode \LvCmbRecEdgeLoveAll. The averages hide errors of opposite sign, because the prediction is too high below 1~s, where the recorded spectra are \LvCmbRecEdgeLoveShort\ times the predicted ones and the edge records carry the response of their class C ground, and too low by \LvCmbRecEdgeLoveMid\ at 1--3~s, which the Love mode of the 1~km mesh does not reach, and by \LvCmbRecEdgeLoveLong\ at 3--10~s, where the radial motion is missing.

One three-dimensional run with the Love mode and the base-rock wave, east and north, entering together confirms the sum. The solver was extended so that several incident waves add on the box, which a verification case reproduces within 0.1--1.1\,\%, and the single run, driven by the record of NGPA, gives on average \LvOneRunSepMin--\LvOneRunSepMax\ of the sum of the separate runs at 1.5--10~s, with a transverse motion in the city within \LvOneRunBkkaT--\LvOneRunPwsaT\ of the records and a radial motion \LvOneRunKmuaR--\LvOneRunBkkaR\ times too low (Section~S10, Fig.~S10).

\section{Calibration of the proposed model}
\label{sec:s12}

Seven parameters describe the ground of the proposed model, each within the bounds of Table~3 of the main paper: the shear wave velocity $V_r$ of the rock under the sediments, the depth $z_b$ and the velocity $V_b$ of the basement, a multiplier $c_t$ on the published velocities of the upper 100~m and $c_d$ on those from 100~m to the rock, and multipliers $f_t$ and $f_d$ on the published damping ratios above and below 100~m. The layers of the published profile keep their thicknesses under each station, the rock fills the space between the base of the sediments and $z_b$, and the basement is a half-space. The rock carries a damping ratio of $0.005 f_d$, as does the basement in the mode tables, whereas the basement under the columns is elastic, and the Poisson's ratio of both is 0.3.

The fast forward model predicts the two horizontal components at PTNA, PWSA, KMUA and BKKA for a trial set $\mathbf{p}$. The base-rock wave is the east and north record of KCBA or NGPA, divided by the surface-to-outcrop transfer of 30~m of 360~m/s over the rock to take it down to rock, delayed by its travel at 3,500~m/s to each station, and multiplied by the exact SH transfer of the column under the station (Thomson--Haskell propagators with complex moduli $G(1 + 2i\xi)$ over the elastic basement). The Love wave is the transverse record of PTNA less the base-rock prediction there, in 0.08--0.34~Hz, carried to each station by $\exp(-i k_L \ell)$, with $\ell$ the distance along the back azimuth of 330$^\circ$ and $k_L(\omega)$ the complex wavenumber of the fundamental Love mode of the reference column, from finite elements in depth with the Rayleigh damping of the layers. The Rayleigh wave is the vertical record of PTNA in the same band, carried by $\exp(-i k_R \ell - \omega \xi_R \ell / U_R)$ with the wavenumber $k_R$, group velocity $U_R$ and damping ratio $\xi_R$ of the fundamental Rayleigh mode of the reference column, and its radial motion at each station is that vertical motion times $i\,e_s(\omega)$, with $e_s$ the signed surface ellipticity of the column of the station. The three parts are added in east and north, the 5\,\%-damped spectra $S$ are computed at 22 periods from 0.3 to 10~s, and the predictions for the two edge records are averaged in the logarithm. One prediction takes about 3~s on one core.

The misfit joins the spectra of the three city stations with the arrival of the transverse wave train,
\begin{equation}
J(\mathbf{p}) = \left[ \frac{1}{66} \sum_{s} \sum_{T} \left( \ln \frac{S_\mathrm{rec}(s, T)}{S_\mathrm{pred}(s, T; \mathbf{p})} \right)^2 + \frac{1}{3} \sum_{s} \left( \frac{\tau_s(\mathbf{p})}{15~\mathrm{s}} \right)^2 \right]^{1/2},
\end{equation}
where $S$ is the geometric mean of the two horizontal components, the sums run over PWSA, KMUA and BKKA and the 22 periods, and $\tau_s$ is the lag of the envelope of the recorded transverse velocity at 0.1--0.3~Hz after the predicted one, from the cross-correlation of their Hilbert envelopes within $\pm$80~s. A lag of 15~s weighs as much as a logarithmic residual of one. The lag term is needed because the spectra alone allow a Love mode far faster than the speed measured across the city: without it the group velocity of the Love-only fit rose to \NfFreeUsix~km/s at 6~s. A version that also weighted the lag of the radial wave train slowed the Rayleigh mode to 0.49~km/s and removed its peak of ellipticity, with a larger spectral misfit, and was not used.

The minimum was found by differential evolution (SciPy), with 10 members per parameter, 70 in all, over 60 generations, a tolerance of $10^{-5}$ and no local polishing, starting from the fit with the Love wave alone; the about 4,300 forward predictions took less than an hour on 36 cores. The fitted set is $V_r = $~\RyVr~m/s, $z_b = $~\RyZb~m, $V_b = $~\RyVb~m/s, $c_t = $~\RyCtop, $c_d = $~\RyCdeep, $f_t = $~\RyFtop\ and $f_d = $~\RyFdeep, with $J$ dominated by a spectral misfit of \RyRms\ and no parameter at a bound. Three fits that each left out one city station, with 40 generations each, predict the station left out with a misfit of \RyLooKmua\ (KMUA), \RyLooBkka\ (BKKA) and \RyLooPwsa\ (PWSA), against \RyLooInMin--\RyLooInMax\ for the stations they include, and their basement lies at \RyLooZbMin--\RyLooZbMax~m.

The three-dimensional model was then rebuilt with the fitted set and the two mode tables of its reference column, and run three times on an A100 graphics card with a time step of 0.1~s: the base-rock wave from NGPA through the compliant base for 620~s, and the Love and Rayleigh modes with unit pulses by domain reduction for 320~s each. The strengths of the two modes were solved at each frequency from what the base-rock run leaves of the transverse and the vertical records of PTNA, and the three runs were added. The three-dimensional spectra at 1.5--10~s are \RyThreeFastMin--\RyThreeFastMax\ times those of the fast model for the same input, lowest at PWSA, where the sharp ellipticity of the one-dimensional column is smoothed in three dimensions, so the fast model slightly overestimates the long-period motion there.

\section{Main shock and aftershocks}
\label{sec:s13}

\begin{figure}[!tbp]
\centering
\includegraphics[width=\linewidth]{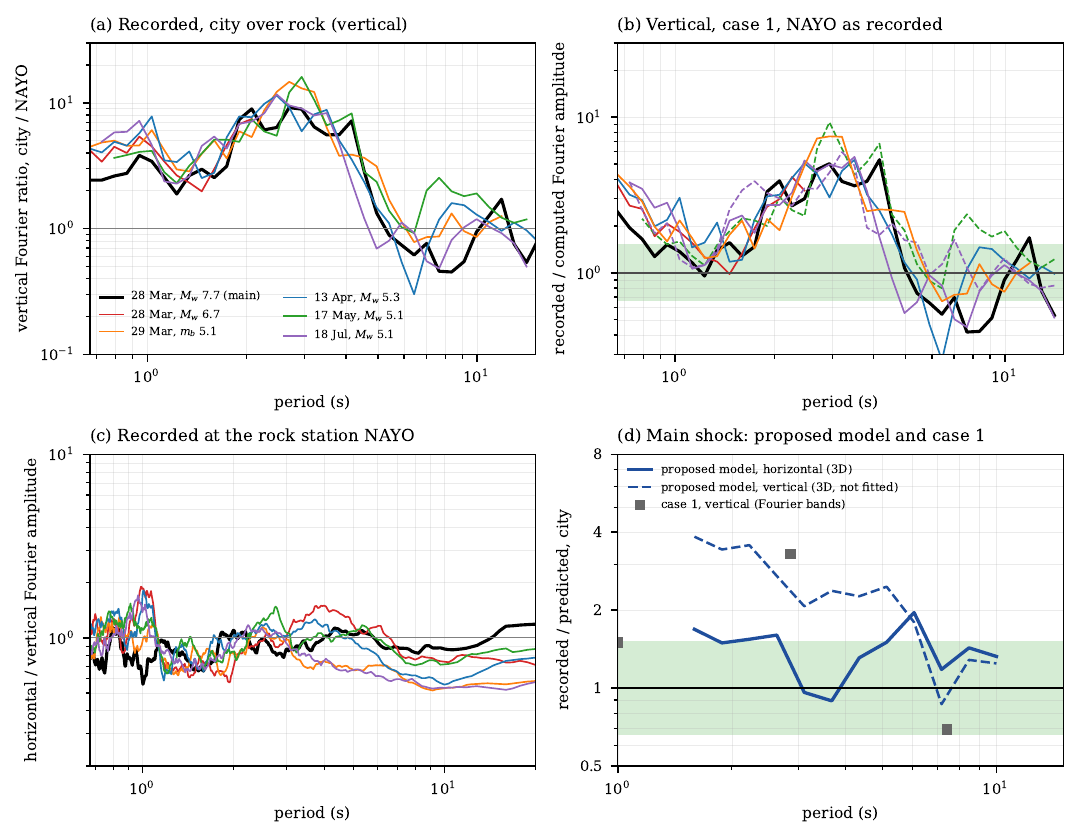}
\caption{Main shock against the five aftershocks, with every input as recorded: (a) recorded ratio of the vertical Fourier amplitude of the city geophone (S150A; R8EF0 for one event) to that of NAYO; (b) recorded over computed vertical Fourier amplitude for case~1, the starting structure driven from below by the NAYO record of each event (dashed: R8EF0); (c) ratio of the horizontal to the vertical Fourier amplitude at NAYO; (d) the main shock in the city: recorded over predicted PSA of the proposed model in three dimensions, horizontal and vertical (input NGPA), and recorded over computed vertical Fourier amplitude of case~1 by band. The green band marks ratios between 0.67 and 1.5.}
\label{fig:mainas}
\end{figure}

The aftershocks compare the main shock with smaller events of the same source and path (Fig.~\ref{fig:mainas}). They were recorded in the city only on vertical geophones, and no record of them at the edge stations or at PTNA is open, so the proposed model, whose input and guided-wave strengths come from those stations, cannot be run for them, and the comparison uses the records and the wave from below of case~1. The vertical motion of the city over that of NAYO repeats from event to event (Fig.~\ref{fig:mainas}a), \BkAsRatMidLo--\BkAsRatMidHi\ at 0.2--0.5~Hz in the aftershocks against \BkAsRatMainMid\ in the main shock, and \BkAsRatSpLo--\BkAsRatSpHi\ against \BkAsRatMainSp\ at 0.5--1.5~Hz, so the amplification belongs to the path and the basin rather than to the size of the source. At the rock station NAYO the ratio of the horizontal to the vertical motion is nearly the same in all events, \MaHvAsMidLo--\MaHvAsMidHi\ at 0.2--0.5~Hz in the aftershocks against \MaHvMainMid\ in the main shock, and \MaHvAsLpLo--\MaHvAsLpHi\ against \MaHvMainLp\ at 0.07--0.2~Hz (Fig.~\ref{fig:mainas}c), so the waves that reach the region at rock have the same make-up in the large and the small events, and the large horizontal motion of the main shock in the city is made between the rock and the city. Between 0.5 and 1.5~Hz the main shock gives about 0.7 of the aftershock ratio of the city to NAYO, which is the only systematic difference between the events, and since the PANO-to-NAYO ratio is the same in all of them, the rebuilt NAYO record does not cause it.

As Section~4 of the main paper showed, case~1 reproduces the long-period vertical motion of all the events and falls short by a similar amount at 0.2--0.5~Hz in each (Fig.~\ref{fig:mainas}b), so the vertical shortfall of the wave from below is shared by events of magnitude 5.1--7.7 and belongs to the path and the basin. For the main shock the proposed model falls short of the vertical motion of the city by \MaPropZLong\ at 3--10~s, against \MaPropHLong\ for the horizontal motion (Fig.~\ref{fig:mainas}d), because its only vertical motion is that of the Rayleigh wave, while its base-rock wave is SH and carries none. Case~1, whose wave from below is driven by all three components of the rock record, matches the long-period vertical motion of every event, which points to what a fuller version of the proposed model would add: the in-plane and vertical motion of the wave from below, driven by the vertical edge records. Horizontal records of the aftershocks at the edge, at PTNA and in the city would test the proposed model directly, and their absence from the open records is the main limit of this comparison.

\begin{figure}[!tbp]
\centering
\includegraphics[width=\linewidth]{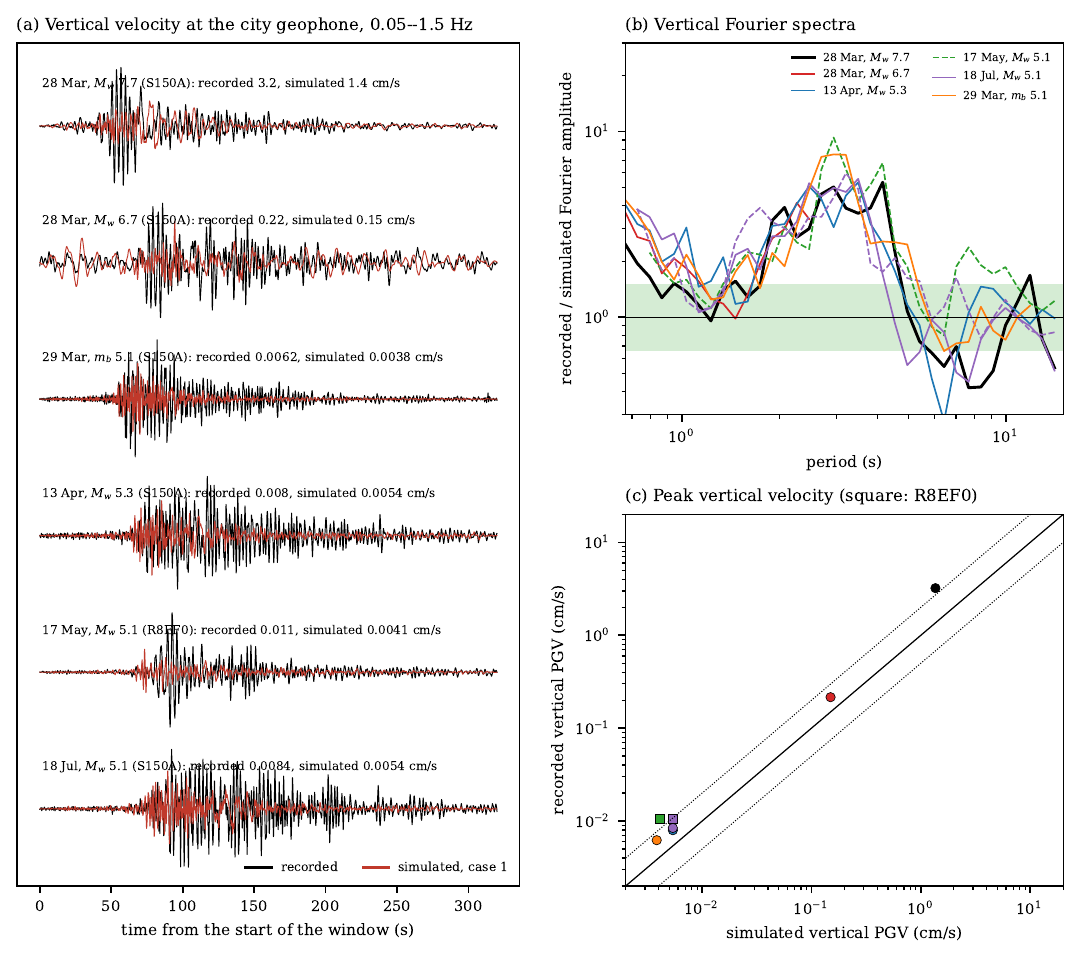}
\caption{Simulation of the main shock and the five aftershocks with case~1, the starting structure driven from below by the NAYO record of each event as recorded, against the vertical records of the city geophones (S150A; R8EF0 where marked): (a) vertical velocity at 0.05--1.5~Hz, each pair divided by the recorded peak, with the recorded and simulated peak velocities; (b) recorded over simulated vertical Fourier amplitude (dashed: R8EF0); (c) recorded against simulated peak vertical velocity, with the lines of equality and of twice and half the simulated value. The green band marks ratios between 0.67 and 1.5.}
\label{fig:assim}
\end{figure}

The aftershocks can also be simulated with case~1, because its only input is the rock record, which NAYO gives for every event (Fig.~\ref{fig:assim}). Driven from below by the NAYO record of each event as recorded, the starting structure reproduces the timing and the form of the vertical velocity at the city geophones but not its level. The recorded peak vertical velocity is \AsPgvLo--\AsPgvHi\ times the simulated one in the aftershocks and \AsPgvMain\ times in the main shock, and the recorded vertical spectral acceleration is \AsPsaMidLo--\AsPsaMidHi\ times the simulated one at 2--4~s, against \AsPsaMidMain\ in the main shock, but only \AsPsaLpLo--\AsPsaLpHi\ times at 5--10~s, against \AsPsaLpMain. The main shock thus lies within the range of the aftershocks at every period: the wave from below explains the long-period vertical motion of all the events about equally and leaves the same vertical shortfall at 2--4~s, near the resonances of the sediments, in events of magnitude 5.1--7.7. These simulations test case~1 and not the proposed model, whose inputs at the edge and at PTNA, and whose horizontal motion in the city, were not recorded openly for the aftershocks.

\end{document}